\documentclass[11pt]{article}
\usepackage[letterpaper,margin=1in]{geometry}
\usepackage[T1]{fontenc}
\usepackage[utf8]{inputenc}
\usepackage{mathpazo}
\usepackage{setspace}
\usepackage{microtype}
\usepackage{amsmath,amssymb,amsthm,mathtools,bm}
\usepackage{booktabs,tabularx,array,longtable}
\usepackage{enumitem}
\usepackage[dvipsnames]{xcolor}
\usepackage{graphicx}
\usepackage{tikz}
\usetikzlibrary{arrows.meta,positioning,calc,backgrounds,fit}
\usepackage{float}
\usepackage{afterpage}
\usepackage[font=small,labelfont=bf]{caption}
\usepackage[numbers,super,sort&compress]{natbib}
\usepackage[mathlines]{lineno}
\usepackage{placeins}
\usepackage[colorlinks=true,linkcolor=MidnightBlue,citecolor=MidnightBlue,urlcolor=MidnightBlue]{hyperref}

\newcommand*\patchAmsMathEnvironmentForLineno[1]{%
  \expandafter\let\csname old#1\expandafter\endcsname\csname #1\endcsname
  \expandafter\let\csname oldend#1\expandafter\endcsname\csname end#1\endcsname
  \renewenvironment{#1}%
     {\linenomath\csname old#1\endcsname}%
     {\csname oldend#1\endcsname\endlinenomath}}
\newcommand*\patchBothAmsMathEnvironmentsForLineno[1]{%
  \patchAmsMathEnvironmentForLineno{#1}%
  \patchAmsMathEnvironmentForLineno{#1*}}
\AtBeginDocument{%
  \patchBothAmsMathEnvironmentsForLineno{equation}%
  \patchBothAmsMathEnvironmentsForLineno{align}%
  \patchBothAmsMathEnvironmentsForLineno{gather}%
  \patchBothAmsMathEnvironmentsForLineno{multline}}

\newcommand{\E}{\operatorname{E}}

\newcommand{\expit}{\operatorname{expit}}
\newcommand{\ind}{\mathbb{I}}
\newcommand{\indep}{\perp\!\!\!\perp}
\newcommand{\cA}{\mathcal{A}}                 
\newcommand{\Aadm}{\cA_{\mathrm{adm}}}        
\newcommand{\aobd}{a_{\mathrm{OBD}}}          
\newcommand{\Dn}{\mathcal{D}_n}               
\newcommand{\piT}{\pi_{T}}
\newcommand{\piR}{\pi_{R}}
\newcommand{\maxT}{\overline{\pi}_{T}}        
\newcommand{\minR}{\underline{\pi}_{R}}       
\newcommand{\GT}{G^{T}}                       
\newcommand{\GS}{G^{S}}                       
\newcommand{\szz}{(0,0)}                      
\newcommand{\szo}{(0,1)}                      
\newcommand{\soo}{(1,1)}                      
\newcommand{\soz}{(1,0)}                      
\newcommand{\om}{\omega}                      
\newcommand{\muS}{\mu_{S}}
\newcommand{\sS}{\sigma_{S}}
\newcommand{\thr}{\chi}                       
\newcommand{\muthr}{\mu_{\chi}}
\newcommand{\sthr}{\sigma_{\chi}}
\newcommand{\rST}{\rho_{ST}}
\newcommand{\rSR}{\rho_{SR}}
\newcommand{\rTR}{\rho_{TR}}
\newcommand{\rTRS}{\rho_{TR\cdot S}}
\newcommand{\rS}{r_{S}}                       
\newcommand{\bRT}{\beta_{RT}}
\newcommand{\tht}{\psi}                       
\newcommand{\sg}{\varsigma}                   
\newcommand{\reg}{\operatorname{reg}}         
\newcommand{\Acons}{\textup{\textsc{Consistency}}}
\newcommand{\Arand}{\textup{\textsc{Randomization}}}
\newcommand{\Amono}{\textup{\textsc{Monotone toxicity}}}
\newcommand{\Arank}{\textup{\textsc{Rank preservation}}}
\newcommand{\Athr}{\textup{\textsc{Exposure-driven toxicity}}}
\newcommand{\Aexr}{\textup{\textsc{Exposure-driven response}}}
\newcommand{\Acop}{\textup{\textsc{Gaussian copula}}}
\newcommand{\Api}{\textup{\textsc{Principal ignorability}}}

\theoremstyle{plain}

\theoremstyle{definition}
\newtheorem{definition}{Definition}
\theoremstyle{remark}

\setlist{itemsep=2pt,topsep=4pt}

\newcolumntype{L}[1]{>{\raggedright\arraybackslash}p{#1}}
\newcolumntype{Y}{>{\raggedright\arraybackslash}X}

\title{\textbf{PS-OBD: Defining Model-free Optimal Biological Dose via Principal Stratification - A Causal, Joint Inference with Bayesian Uncertainty Quantification}}
\author{Biraj Subhra Guha\thanks{[N/A]}}
\date{16 December 2026}

\newcommand{\aL}{a_{L}}                       
\newcommand{\aH}{a_{H}}                       
\newcommand{\VS}{V_{S}}                       
\newcommand{\pT}{p_{T}}
\newcommand{\pR}{p_{R}}

\begin{document}
\maketitle

\begin{abstract}
\noindent Dose-optimization trials randomize patients to several doses. Existing methods select a dose from arm-level summaries and seldom
say how sure the selection is, or whether one dose suits all patients. We define the optimal biological
dose (OBD) as a model-free functional of potential outcomes, built from an elicited utility,
clinical acceptability limits and an indifference margin, and extend it to principal strata defined via exposure and toxicity. A joint causal model for exposure, toxicity and response with a latent
Gaussian patient type estimates them, and the dose decision is written with principal
causal effects. Uncertainty is reported as posterior probabilities of near-optimality, expected regret and
flat-dose loss. In simulations with 30 or 40 patients per dose the method chose no dose when none was acceptable, selected a near-optimal dose in 94--98\% of trials
when two doses were near-optimal, and judged a flat dose inadequate in 78--91\% when the
phenotype mattered, against 3--4\% when it did not. With wide exposure variability it selected the OBD in
78--83\%, against 34--71\% for the published arm-level method U-MET-m. Dose decisions were unchanged under two forms of model misspecification.
\end{abstract}


\section{Introduction}\label{sec:intro}
For cytotoxic agents, early-phase oncology trials used to seek the maximum tolerated dose (MTD). For targeted and
immune therapies, whose efficacy may plateau below the MTD, the aim has become the optimal biological dose
(OBD), and the US Food and Drug Administration's guidance on dosage optimization\citep{fda2024} asks
sponsors to compare several dosages using safety, activity, pharmacokinetic (PK) and pharmacodynamic data,
and to examine relevant covariates. Hence, early phase dose-optimization trials observe on a few dozen patients
per dose the exposure each patient achieved, whether toxicity occurred, whether the tumour responded, and
baseline characteristics.

The majority of designs add each data type as a
separate gate or margin with its own model and treat the dependence between toxicity and efficacy as a
nuisance. Reported selected dose often does not accompany a statement of how sure the selection is. The ``right dose'' 
against which a design is evaluated, specifically in the context of selecting a flat dose, is usually defined inside the work that proposes it. One aim of this work is to address this by computing the ``right dose'' from a model-free definition of OBD, and then tallying our model against it.

As a novel contribution, we first define the estimand of OBD as a functional of the distribution of potential
outcomes under each dose, in the spirit of the estimand framework of the ICH E9(R1)
addendum\citep{ich2019}, and only then we specify a model to estimate it. We use \emph{principal stratification}\citep{frangakis2002} weighted by an elicited utility, i.e. patients are grouped by the exposure and the toxicity they would have at every dose, groups that are fixed before treatment, so that
doses can be compared causally within them. Utilities now play a causal role by making the
trade-off between toxicity and response strata-wise explicit. The joint model is drawn as a directed
acyclic graph (DAG), in which the randomized dose acts on toxicity and response
through exposure, response is penalized via a monotonic toxicity strata specification, and a latent patient type defines the dependence between the three through a Gaussian copula model.

We emphasize a causal treatment for OBD selection due to a well-known difficulty in clinical pharmacology. Within a dose
arm, higher exposure patients differ systematically from lower exposure patients, e.g. because clearance of monoclonal antibodies is related to disease burden, so the observed exposure--response
relation is confounded\citep{nedelman2007,yang2013,dai2020}. \emph{Randomizing the dose removes this confounding
for comparisons between doses but not for comparisons between exposures.} Exposure also varies widely between patients on the same dose. For the oral kinase inhibitor pazopanib,
efficacy was related to a threshold in trough concentration while some adverse events increased over the
whole concentration range\citep{suttle2014}, a setting we return to in Section~\ref{sec:umet}.

\paragraph{Contributions.} We contribute a model-free definition of the OBD, extending it to principal strata defined
jointly by exposure and toxicity, a joint causal model that needs no imputation of potential outcomes,
dose-selection criteria for a flat dose and for dosing by phenotype, and posterior statements of
uncertainty about the selected dose. Section~\ref{sec:novel} gives the details. In Section~\ref{sec:umet}, we perform a head-to-head comparison with the published U-MET method in several settings, specifically in a scenario with wide variability in exposure, demonstrating comparative advantage of our proposed joint modeling when exposure data is available to use.

\paragraph{Outline of the work.} Section~\ref{sec:review} reviews related work, Section~\ref{sec:ps}
defines the strata, the OBD and the joint model, Section~\ref{sec:est} gives the estimation and the selection
criteria, Section~\ref{sec:sim} is the simulation study and Section~\ref{sec:lim} states the limitations.
The appendices give further relevant details.

\section{Review of related dose-selection methods}\label{sec:review}
This section summarizes a few dose selection methods that contextualize our contributions (refer to Appendix~\ref{app:review}). It focuses on works that have or haven't used Principal Strata for dose decisions.

\subsection{Related work}\label{sec:related}
\paragraph{Without principal strata.} The largest family of designs descends from the mis-classification loss Bayes rule based BOIN design\citep{liu2015} and adds one component at a time, such as
efficacy\citep{takeda2018,zhou2019,lin2020boin12}, PK exposure\citep{sun2025}, baseline
covariates\citep{zhao2025} or a randomized comparison of two or three
doses\citep{yang2024,wang2025rose,dangelo2024,chen2026bop}. A second family uses parametric joint models
of toxicity and efficacy\citep{thall2004,yin2006,houede2010}. However, new data types usually enter separately, exposure is rarely used\citep{riviere2026},
the dependence between toxicity and efficacy is assumed away or estimated separately in each
arm\citep{cunanan2014}, and uncertainty about the selected dose is expressed through design-stage
operating characteristics. Above analyses compare arms or condition on observed post-treatment variables, leaving exposure level causality unaddressed. A separate literature uses the randomized dose as an instrument for
the exposure--response relation\citep{wang2012,wang2025a,karlsson2026}.

\paragraph{With principal strata.} Principal stratification\citep{frangakis2002} groups patients by the
values a post-treatment variable would take under each treatment. It has been developed for a continuous
intermediate variable under partial compliance\citep{jin2008,bartolucci2011,schwartz2011} and applied to
discontinuation for adverse events\citep{wangc2023,ballerini2025} and to several dose
levels\citep{elliott2006,wangl2017}. A principal-stratum analysis compares two doses in the \emph{same}
patient population, and it separates a pharmacological plateau from a real gain that is offset by
toxicity. \emph{Our review found no rule that selects among several active dose levels and is described in terms
of principal causal effects} (Appendix~\ref{sec:rev-rules}). Section~\ref{sec:dosesel} gives such a rule we propose.

\subsection{Summary of our contributions and basic model structure}\label{sec:novel}
\begin{enumerate}[label=(\roman*)]
\item \emph{A model-free OBD,} defined on potential outcomes before any model is written, in four tiers.
\item \emph{Strata made of exposure and toxicity between active doses,} with the principal causal effect
of dose on response as a formal estimand.
\item \emph{The exposure phenotype.} Under rank preservation the exposure stratum of a patient is one
number, determined from the observed exposure, and no potential exposure is imputed.
\item \emph{One joint model for both tasks.} Dependence structure correcting confounding of
exposure--outcome relations, supplying joint distribution of toxicity/response, weighted by utility
\item \emph{A selection rule written with principal causal effects,} for a flat dose and for dosing by
phenotype.
\item \emph{Uncertainty about the decision itself,} using a Bayesian framework.
\end{enumerate}
Item (iii) is the perfectly dependent case of models for a pair of continuous potential
compliances\citep{jin2008,bartolucci2011}, the idea is known as rank preservation in structural
models\citep{robins1991} and as rank invariance in econometrics\citep{chernozhukov2005}, and the use of
the phenotype to predict the toxicity stratum is an application of principal scores\citep{jo2009,ding2017}.
The novelty lies in what the strata are made of. Exposure and toxicity are the two things a dose changes
before efficacy is seen, so strata built on them are the groups of patients between which the dose decision
can differ. We demonstrate this through simulations.

\begin{figure}[!htbp]
\centering
\begin{tikzpicture}[x=1cm,y=1cm,
  obs/.style={draw,rounded corners=2pt,minimum width=1.45cm,minimum height=0.8cm,font=\small,fill=white},
  lat/.style={draw,dashed,circle,minimum size=0.95cm,font=\small,inner sep=1pt,fill=white},
  ar/.style={-{Stealth[length=2mm]},semithick},
  cp/.style={{Stealth[length=1.6mm]}-{Stealth[length=1.6mm]},dashed,BrickRed!85!black,semithick}]
\begin{scope}[on background layer]
  \node[draw=MidnightBlue!60,fill=MidnightBlue!6,rounded corners=4pt,minimum width=8.1cm,minimum height=2.3cm]
        at (7,1.35) {};
\end{scope}
\node[obs] (X) at (7,3.9) {$X_i$};
\node[obs] (A) at (0.2,1.6) {$A_i$};
\node[obs] (S) at (4,1.6) {$S_i(a)$};
\node[obs] (T) at (7,1.6) {$T_i(a)$};
\node[obs] (R) at (10,1.6) {$R_i(a)$};
\node[lat] (eta) at (4,-1.2) {$\eta_i$};
\node[lat] (xT) at (7,-1.2) {$\xi_{Ti}$};
\node[lat] (xR) at (10,-1.2) {$\xi_{Ri}$};
\draw[ar] (A)--node[above,font=\scriptsize]{$a=A_i$}(S);
\draw[ar] (S)--(T);
\draw[ar] (T)--(R);
\draw[ar] (S.south east) to[bend right=24] (R.south west);
\draw[ar] (X)--(S); \draw[ar] (X)--(T); \draw[ar] (X)--(R);
\draw[ar] (eta)--(S); \draw[ar] (xT)--(T); \draw[ar] (xR)--(R);
\draw[cp] (eta)--node[below,font=\scriptsize,text=BrickRed!85!black]{$\rST$}(xT);
\draw[cp] (eta) to[bend right=38] node[below,font=\scriptsize,text=BrickRed!85!black]{$\rSR$} (xR);
\node[font=\scriptsize\itshape,text=MidnightBlue!80!black,anchor=west] at (11.65,1.6)
  {\begin{tabular}{@{}l@{}}potential outcomes\\ under dose $a$\end{tabular}};
\node[font=\scriptsize\itshape,anchor=west] at (11.65,3.9) {baseline};
\node[font=\scriptsize\itshape,text=BrickRed!85!black,anchor=west] at (11.65,-1.2)
  {\begin{tabular}{@{}l@{}}latent patient type:\\ fixed before treatment\end{tabular}};
\node[font=\scriptsize\itshape] at (0.2,2.3) {randomized};
\end{tikzpicture}
\caption{Causal structure of the joint model. The randomized dose is $A_i$ and the baseline covariates are $X_i$.
The potential log exposure, toxicity and response under dose $a$ are $S_i(a)$, $T_i(a)$ and $R_i(a)$.
The exposure phenotype, toxicity propensity and response propensity are $\eta_i$, $\xi_{Ti}$ and $\xi_{Ri}$.
Solid arrows are structural effects. There is no arrow from the dose to toxicity or response because the
dose acts through exposure. Dashed
arrows are correlations of the latent type. They are the source of confounding in observed
exposure--outcome relations. Toxicity and response propensities are linked only through the phenotype
(Section~\ref{sec:model}).}\label{fig:dag}
\end{figure}
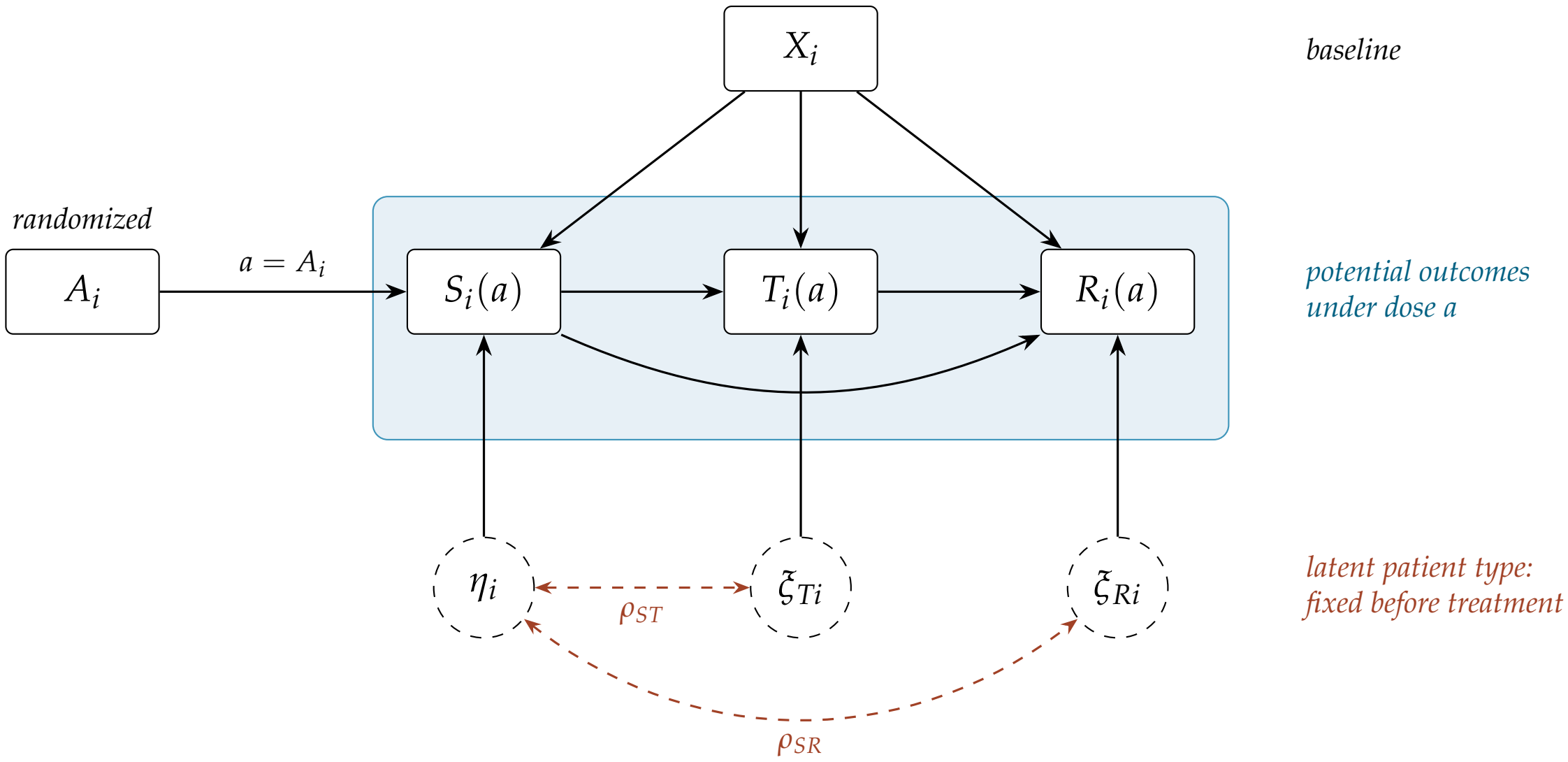

\paragraph{The interdependence and model shape.} Figure~\ref{fig:dag} shows the structure on
which the rest of the paper is built. Three things exist before treatment: baseline covariates, the
randomized dose, and a latent patient type with three components. Dose changes exposure, exposure
changes the chance of toxicity and of response, and toxicity can itself lower the chance of response
because it forces dose reductions and interruptions. The dashed arrows represent two correlations that the randomized dose allows the
trial to estimate. The ``missing'' arrow between the toxicity and response propensities is an important
assumption, which is separately studied in our simulations.

\section{Principal strata, the optimal dose and the joint model}\label{sec:ps}
Sections~\ref{sec:setting} and~\ref{sec:po} set out the data, the potential outcomes, the principal strata
and the principal causal effects. Section~\ref{sec:obd} defines the OBD, Section~\ref{sec:model} gives the
joint model, and Section~\ref{sec:dosesel} explains how the estimated quantities contribute to the choice
of dose.

\subsection{Setting, data and notation}\label{sec:setting}
Patients $i=1,\dots,n$ are randomized to one of $K$ doses $\cA=\{a_1<\dots<a_K\}$. Here $a$ denotes a generic
dose and $A_i\in\cA$ the dose assigned to patient~$i$. ``Dose $a$'' means the starting dose $a$ together
with the protocol's rules for dose modification, that is, a treatment-policy strategy for reductions and
interruptions. For each patient the trial records baseline covariates $X_i$, with distribution $P_X$ in the
target population; the log exposure $S_i$, for example the log area under the concentration curve in
cycle~1; a toxicity indicator $T_i$ (a DLT (Dose-Limiting-Toxicity) or dose-modifying event); and a response indicator
$R_i$. The full data are $\Dn=\{(X_i,A_i,S_i,T_i,R_i)\}_{i=1}^n$. When two doses are compared they are written
$\aL<\aH$, and this format is adopted for a clearer exposition of underlying principles. Table~\ref{tab:notation} in Appendix~\ref{app:notation} lists the notation.

\subsection{Potential outcomes, principal strata and principal causal effects}\label{sec:po}
\paragraph{Potential outcomes.} Each patient has potential values $\{S_i(a),T_i(a),R_i(a)\}$ under every
dose $a\in\cA$. Two assumptions are standard in this setting.
\begin{itemize}
\item \Acons: $(S_i,T_i,R_i)=\{S_i(A_i),T_i(A_i),R_i(A_i)\}$, and a patient's potential values do not depend
on other patients' doses.
\item \Arand: $A_i\indep\{S_i(a),T_i(a),R_i(a)\}_{a\in\cA}\mid X_i$.
\end{itemize}
Write $\piT(a)=\Pr\{T(a)=1\}$ and $\piR(a)=\Pr\{R(a)=1\}$. Under the two assumptions
$\piR(a)=\E(R\mid A=a)$, so the average causal effect of $\aH$ against $\aL$ on response,
$\Delta(\aH,\aL)=\piR(\aH)-\piR(\aL)$, is the difference in response rates between arms.

\paragraph{Principal strata.} Generally, let $M$ be an intermediate variable (or vector). The principal stratum of patient $i$ with respect to $M$ is the collection of its potential values under all doses, $G_i^{M}=\{M_i(a):a\in\cA\}$\citep{frangakis2002}. It is fixed before randomization, so under
\Arand, $G_i^{M}\indep A_i\mid X_i$ and a stratum behaves like a baseline covariate. It is present in the
same proportion in every arm, and doses can be compared within it. It is never fully observed, because for
each patient only the potential value at the assigned dose is seen.

\paragraph{Toxicity strata.} The toxicity stratum is $\GT_i=(T_i(a_1),\dots,T_i(a_K))$. We assume
\begin{itemize}
\item \Amono: $T_i(a_j)\le T_i(a_k)$ for every patient and every pair $a_j<a_k$.
\end{itemize}
The stratum is then the patient's own maximum tolerated dose, and there are $K+1$ strata. For a pair of doses $\aL<\aH$ it reduces to the ordered pair
$(T_i(\aL),T_i(\aH))$, with values $\szz$, $\szo$ and $\soo$ (Table~\ref{tab:strata}). The stratum of a
patient is not observed, but the three proportions $\om_g=\Pr\{(T_i(\aL),T_i(\aH))=g\}$ follow from the
toxicity rates of the two arms, and $\om_{\szo}=\piT(\aH)-\piT(\aL)$ is the excess toxicity of the higher
dose.

\begin{table}[!htbp]
\centering\small\renewcommand{\arraystretch}{1.1}
\caption{Toxicity strata for a pair of doses $\aL<\aH$. The label of a stratum is the ordered pair
$(T_i(\aL),T_i(\aH))$.}\label{tab:strata}
\begin{tabularx}{\textwidth}{@{}lccL{2.9cm}L{4.6cm}Y@{}}
\toprule
Stratum $g$ & $T_i(\aL)$ & $T_i(\aH)$ & Patients & Proportion $\om_g$ & Choosing $\aH$ in place
of $\aL$ changes\\
\midrule
$\szz$ & 0 & 0 & no toxicity at either dose & $\Pr(T=0\mid A=\aH)$ & efficacy only\\
$\szo$ & 0 & 1 & toxicity at $\aH$ only & $\Pr(T=1\mid A=\aH)-\Pr(T=1\mid A=\aL)$ & efficacy, and adds a
toxicity\\
$\soo$ & 1 & 1 & toxicity at both doses & $\Pr(T=1\mid A=\aL)$ & efficacy only. Toxicity occurs either way\\
$\soz$ & 1 & 0 & toxicity at $\aL$ only & $0$, by \Amono & not applicable\\
\bottomrule
\end{tabularx}
\end{table}

\paragraph{Exposure strata.} The exposure stratum is $\GS_i=(S_i(a_1),\dots,S_i(a_K))$, a vector of real
numbers of which only one is ever observed. Write each potential exposure as the mean for the dose and the
patient's covariates plus a standardised deviation that belongs to the patient,
\begin{equation}\label{eq:Sdecomp}
S_i(a)=\muS(a,X_i)+\sS\,\eta_i(a),\qquad a\in\cA,
\end{equation}
where $\eta_i(a)$ has mean zero and unit variance given $X_i$. A model for the strata has to give the joint
distribution of the deviations across doses. Their margins are fixed by \eqref{eq:Sdecomp}, so only their dependence remains, summarized for a pair of doses by the cross-dose correlation
$\rS=\operatorname{corr}\{\eta_i(\aL),\eta_i(\aH)\mid X_i\}$. A parallel-group trial does not identify $\rS$ without further assumptions, because each patient shows
one coordinate. Jin and Rubin\citep{jin2008}, for the analogous pair of potential compliances, specify a
parametric model for the joint distribution of the pair and impute the unobserved member by data
augmentation. So, the dependence then comes from the model and its prior, not from the data, and can be considered parametrically restrictive. Hence, we take the following assumption:
\begin{itemize}
\item \Arank: $\eta_i(a)=\eta_i$ for every dose and every patient, that is, $\rS=1$. Each patient deviates
from the mean exposure by the same amount at every dose.
\end{itemize}
We mention a few consequences of this assumption. Patients with the same covariates keep their order of exposure at every dose.
The shift in exposure between two doses, $S_i(\aH)-S_i(\aL)=\muS(\aH,X_i)-\muS(\aL,X_i)$, is common to them.
The stratum is one number, the \emph{exposure phenotype} $\eta_i$ (high values mean slow clearance) which is computed from the one exposure seen:
\begin{equation}\label{eq:eta}
\eta_i=\frac{S_i-\muS(A_i,X_i)}{\sS},\qquad S_i(a)=S_i+\muS(a,X_i)-\muS(A_i,X_i)\quad\text{for any }a\in\cA .
\end{equation}
The data cannot distinguish $\rS=1$ from any other value. Appendix~\ref{app:rs} gives an example, the
reasons for this choice and the model for $\rS<1$.

\paragraph{Joint strata.} $G_i=(\GS_i,\GT_i)$: the potential values of exposure and of toxicity under all
doses.

\paragraph{Principal causal effects.} The principal causal effect (PCE) of $\aH$ against $\aL$ on response
in toxicity stratum $g$ is
$\Delta_g(\aH,\aL)=\E[R(\aH)-R(\aL)\mid\{T(\aL),T(\aH)\}=g]=\piR(\aH\mid g)-\piR(\aL\mid g)$. In the exposure
stratum with phenotype $e$ it is $\Delta(\aH,\aL\mid e)=\E\{R(\aH)-R(\aL)\mid\eta=e\}$, and in a joint
stratum $\Delta_g(\aH,\aL\mid e)$ conditions on both. A PCE compares two doses in the same set of patients,
so it is a causal effect. This is the principal-stratum strategy of the ICH E9(R1)
addendum\citep{ich2019}. Because strata are fixed before treatment, the overall difference is a weighted
average of the PCEs,
\begin{equation}\label{eq:mix}
\Delta(\aH,\aL)=\om_{\szz}\,\Delta_{\szz}+\om_{\szo}\,\Delta_{\szo}+\om_{\soo}\,\Delta_{\soo}
\qquad\text{and}\qquad \Delta(\aH,\aL)=\E\{\Delta(\aH,\aL\mid\eta)\},
\end{equation}
with the arguments $(\aH,\aL)$ of the PCEs omitted. The components can differ in sign. Appendix~\ref{app:modelnotes} gives a numerical example.

\subsection{The optimal biological dose as an estimand}\label{sec:obd}
We define OBD in steps, a central contribution of our work. (details in Appendix~\ref{app:steps})

\paragraph{Step 1. Toxicity and Response propensity.} Under dose $a$, a patient ends in one of four joint outcomes of
toxicity and response, $(T(a),R(a))=(t,r)$ with $t,r\in\{0,1\}$. For patients with baseline covariates $x$ and these two endpoints, a dose is therefore fully described by four probabilities that sum to one,
\[
\pi_{tr}(a\mid x)=\Pr\{T(a)=t,\ R(a)=r\mid X=x\},
\]
with margins $\piT(a\mid x)=\pi_{10}+\pi_{11}$ and $\piR(a\mid x)=\pi_{01}+\pi_{11}$. Choosing among $K$ doses
means choosing among $K$ such sets of probabilities.

\paragraph{Step 2. Toxicity/Response Trade-off.} Doses cannot in general be ordered by comparing $\pi_{tr}$'s one at a time. A higher dose typically brings more responses and more toxicity, so any choice of dose rests on a judgement of how much toxicity
is worth how much response.

\paragraph{Step 3. Expected Utility Theorem.} The most direct way of creating a trade-off rule is to give each of the
four outcomes a number $u_{tr}$ that measures how desirable it is, and to rank doses by the average of that
number over patients. By the expected-utility theorem\citep{vnm1944}, a coherent way of preferring one dose
to another is equivalent to a choice of $u_{tr}$.

\paragraph{Step 4. Utility scale.} Two of the four numbers can be fixed without loss. We follow the usual convention and set $u_{01}=100$ and $u_{10}=0$. The
clinical judgement lies entirely in the two remaining numbers, $u_{00}$ and $u_{11}$, which are elicited
from clinical expertise:
\begin{center}\small
\begin{tabular}{@{}lcc@{}}
\toprule
 & Response ($r=1$) & No response ($r=0$)\\
\midrule
No toxicity ($t=0$) & $u_{01}=100$ (best, by convention) & $u_{00}$ (elicited)\\
Toxicity ($t=1$) & $u_{11}$ (elicited) & $u_{10}=0$ (worst, by convention)\\
\bottomrule
\end{tabular}
\end{center}
The published examples are $(u_{00},u_{11})=(40,60)$ in BOIN12\citep{lin2020boin12} and $(30,50)$
in U-BOIN\citep{zhou2019}.

\paragraph{Step 5. Standard Mean Utility.} The mean utility of dose $a$ for
patients with covariates $x$, and for the target population, is
\begin{equation}\label{eq:theta}
\theta(a\mid x)=\E\bigl[u_{T(a)R(a)}\mid X=x\bigr]=\sum_{t,r\in\{0,1\}}u_{tr}\,\pi_{tr}(a\mid x),
\qquad \theta(a)=\int\theta(a\mid x)\,dP_X(x).
\end{equation}
Substituting $u_{01}=100$, $u_{10}=0$, $\pi_{00}=1-\piT-\pi_{01}$ and
$\pi_{11}=\piR-\pi_{01}$ (arguments omitted) gives
\begin{equation}\label{eq:util}
\theta(a\mid x)=\underbrace{u_{00}\{1-\piT(a\mid x)\}}_{\text{avoiding toxicity}}
+\underbrace{u_{11}\,\piR(a\mid x)}_{\text{response}}
+\underbrace{(100-u_{00}-u_{11})\,\pi_{01}(a\mid x)}_{\text{both together}} .
\end{equation}
The \emph{joint} distribution of toxicity and response therefore matters for the choice of dose exactly when
$u_{00}+u_{11}\neq100$.

\paragraph{Step 6. Admissibility.} A utility allows a gain in response to compensate for an
increase in toxicity. Clinical practice also imposes limits that no gain compensates. A dose is unacceptable if its probability of toxicity exceeds a ceiling $\maxT$, or if its probability of response falls below a floor $\minR$, whatever its mean utility. Writing $\piT(a)=\int\piT(a\mid x)\,dP_X(x)$ and
likewise $\piR(a)$ for the population margins, the doses that respect both limits form the \emph{admissible
set}.

\paragraph{Step 7. We introduce Indifference Margin for OBD.} When efficacy has plateaued, two
admissible doses can differ in mean utility by an amount of no clinical importance.  We therefore introduce an
\emph{indifference margin} $\varepsilon\ge0$, which is the largest difference in mean utility on the 0--100 scale that is regarded as clinically unimportant. We then choose the lowest dose that is within $\varepsilon$ of the
best.

The margin is elicited with the utilities and fixed before the data are seen. With additive utilities a
margin $\varepsilon$ corresponds to a difference of $\varepsilon/u_{11}$ in response probability at equal
toxicity, which is the form in which clinicians can judge it. A margin of zero selects the dose with the
highest utility, and a larger margin moves the choice towards lower doses.

\begin{definition}[\emph{Admissible set and OBD}]\label{def:obd}
The admissible set is $\Aadm=\{a\in\cA:\piT(a)\le\maxT,\ \piR(a)\ge\minR\}$. For an indifference margin
$\varepsilon\ge0$, the optimal biological dose is the lowest admissible dose whose mean utility
\eqref{eq:theta} is within $\varepsilon$ of the best:
\begin{equation}\label{eq:obd}
\aobd=\min\Bigl\{a\in\Aadm:\ \theta(a)\ \ge\ \max_{a'\in\Aadm}\theta(a')-\varepsilon\Bigr\}.
\end{equation}
If $\Aadm$ is empty there is no OBD. A dose in the set on the right of \eqref{eq:obd} is called
\emph{$\varepsilon$-optimal} and a method selecting it is called \textit{$\varepsilon$-tolerant}.
\end{definition}
Each element in the definition traces to one of the above steps: the mean utility to Steps~3--5, the admissible set to Step~6, and the margin
and the minimum to Step~7. No statistical model was used to build our OBD definition (Appendix~\ref{sec:modeldep}). To analyse and choose OBD causally, we describe the following \emph{estimand tiers} (shortened to E1, E2, etc.) through conditioning on different patient sets:

\begin{description}[leftmargin=0.7cm,style=nextline]
\item[E1. Population OBD.] $\aobd$ of Definition~\ref{def:obd}, the best single dose for the target
population.
\item[E2. Covariate-specific OBD.] $\aobd(x)$, defined by \eqref{eq:obd} with $\theta(a\mid x)$,
$\piT(a\mid x)$ and $\piR(a\mid x)$, the best dose for patients with baseline covariates $x$.
\item[E3. Principal-stratum OBD.] $\aobd(x,e)$, defined by \eqref{eq:obd} with
$\theta(a\mid x,e)=\E[u_{T(a)R(a)}\mid X=x,\eta=e]$ and with admissibility assessed from
$\piT(a\mid x,e)$ and $\piR(a\mid x,e)$, the best dose for patients who share covariates $x$ \emph{and}
exposure phenotype $e$.
\item[E4. Exposure-indexed quantities.] The probabilities of toxicity and response if exposure were set to
a value $s$, and functionals of them, such as the utility of a dose not studied.
\end{description}

The tiers lead to a quantification of \emph{whether a flat dose is adequate}. Tier E3 gives every phenotype its own dose. Write
$\Aadm(x,e)$ for the admissible set of stratum $(x,e)$ and
$\theta^{*}(x,e)=\max_{a'\in\Aadm(x,e)}\theta(a'\mid x,e)$ for the best utility attainable in it. When
$\Aadm(x,e)$ is empty, $\theta^{*}(x,e)$ is set to the utility of the lowest dose. The \emph{adequacy} of a
flat dose is the proportion of patients for whom it is admissible and $\varepsilon$-optimal in their own
stratum, and its \emph{loss} is the mean utility given up by not dosing by stratum:
\begin{equation}\label{eq:adequacy}
\begin{aligned}
&\textbf{Adequacy and loss of a flat dose}\\[4pt]
&G_\varepsilon(a)=\Pr\bigl\{a\in\Aadm(X,\eta),\ \theta(a\mid X,\eta)\ge\theta^{*}(X,\eta)-\varepsilon\bigr\},
\qquad
L(a)=\underbrace{\E\{\theta^{*}(X,\eta)\}}_{\VS}-\theta(a).
\end{aligned}
\end{equation}
$\VS$ is the value of dosing by exposure phenotype. A loss $L(\aobd)$ above $\varepsilon$ says that a
clinically relevant amount of utility is left on the table by a flat dose, and that covariate-based or
exposure-guided individualisation should be considered.

Table~\ref{tab:tiers} summarizes the four tiers and what each requires, with proofs in
Appendix~\ref{sec:modeldep}. Appendix~\ref{sec:robust} lists ways of making the dose selection robust,
among them a model-free analysis of each arm reported beside the model-based one.

\begin{table}[!htbp]
\centering\small
\caption{Estimand tiers and what each requires. The principal causal effects in toxicity strata, which are
used to interpret the dose decision (Section~\ref{sec:dosesel}), need \Amono\ and \Api\ in addition to the
assumptions of tier E3.}\label{tab:tiers}
\begin{tabularx}{\textwidth}{@{}L{3.1cm}L{3.4cm}L{3.6cm}Y@{}}
\toprule
Tier & Conditions on & Assumptions & Identified without a parametric model?\\
\midrule
E1 Population OBD & nothing (standardised over $P_X$) & \Acons, \Arand & Yes, at studied doses\\
E2 Covariate-specific & baseline $X$ & \Acons, \Arand & Yes in principle. Smoothing over $x$ needed in
practice\\
E3 Principal-stratum & baseline $X$ and exposure phenotype $\eta$ & the above and \Arank & Yes in
principle, given the PK model for $\eta$. Smoothing over $e$ needed in practice\\
E4 Exposure-indexed & baseline $X$, exposure set to $s$ & the above, \Athr\ and \Aexr & No with few doses.
Needs a structural form\\
\bottomrule
\end{tabularx}
\end{table}

A head-to-head comparison (Section~\ref{sec:umet}) with published designs is possible only for the flat dose of tier E1 and its
uncertainty, because the aims of this work (defining a causal OBD and the adequacy of a flat dose) are somewhat
different from theirs.

\subsection{The joint model}\label{sec:model}
A model is needed because the toxicity strata are not observed and because a few dozen patients per dose
cannot support separate estimates for every dose and phenotype. Figure~\ref{fig:full} shows the complete
model on one page for review at a glance.

\begin{figure}[p]
\centering\setstretch{1}
\resizebox{\textwidth}{!}{%
\begin{tikzpicture}[x=1cm,y=1cm,
  fr/.style={draw=black!55,rounded corners=2pt},
  tx/.style={align=left,inner sep=0pt,font=\scriptsize,anchor=north west},
  mg/.style={draw=black!45,fill=white,rounded corners=1.5pt},
  lt/.style={draw=black!70,dashed,circle,fill=white,minimum size=0.74cm,inner sep=0pt,font=\scriptsize},
  cp/.style={{Stealth[length=1.5mm]}-{Stealth[length=1.5mm]},dashed,BrickRed!85!black,semithick},
  ar/.style={-{Stealth[length=2.2mm]},thick,black!65},
  sa/.style={-{Stealth[length=1.6mm]},semithick,black!70},
  lab/.style={font=\scriptsize\itshape,text=black!70,align=left}]
\def\yA{0}\def\yAb{-2.9}
\def\yB{-3.4}\def\yBb{-11.1}
\def\yC{-11.6}\def\yCb{-15.35}
\def\yD{-15.85}\def\yDb{-20.55}
\def\yE{-21.05}\def\yEb{-23.5}
\draw[fr,fill=gray!14] (0,\yA) rectangle (4.2,\yAb);
\node[tx,text width=3.95cm] at (0.12,-0.12)
 {{\footnotesize\bfseries 1a. Baseline covariates}\\[3pt]
  $X_i$, observed before treatment.\\[3pt]
  May be conditioned on, used to define subgroups, or averaged over the target population $P_X$.};
\draw[fr,fill=gray!14] (4.45,\yA) rectangle (13.65,\yAb);
\node[tx,text width=8.95cm] at (4.57,-0.12)
 {{\footnotesize\bfseries 1b. Latent patient type} (fixed before treatment, unobserved)\\[3pt]
  $U_i=(\eta_i,\xi_{Ti},\xi_{Ri})^\top\mid X_i\sim N_3(0,\Gamma)$;\ \ $\Gamma$ has correlations
  $\rST$, $\rSR$ and $\rTR=\rST\rSR$.\\[3pt]
  $\eta_i$: exposure phenotype (high $=$ slow clearance);\ \ $\xi_{Ti}$: toxicity propensity;\ \
  $\xi_{Ri}$: response propensity.\\[3pt]
  $\rST,\ \rSR$: unmeasured common causes of exposure and outcome (confounding).\ \
  Given $\eta_i$ the two propensities are independent ($\rTRS=0$).};
\draw[fr,fill=gray!14] (13.9,\yA) rectangle (18.3,\yAb);
\node[tx,text width=4.15cm] at (14.02,-0.12)
 {{\footnotesize\bfseries 1c. Dose}\\[3pt]
  $A_i\in\{a_1<\dots<a_K\}$, randomized, so $A_i\indep U_i\mid X_i$.\\[3pt]
  ``Dose $a$'' means starting dose $a$ with the protocol's dose-modification rules.};
\draw[fr,fill=MidnightBlue!7] (0,\yB) rectangle (10.4,\yBb);
\begin{scope}[shift={(0,\yB)}]
 \node[tx,text width=10.1cm] at (0.12,-0.12)
  {{\footnotesize\bfseries 2. Potential outcomes under any dose $a$: margins tied by a copula}};
 \draw[mg] (0.15,-0.70) rectangle (7.55,-1.95);
 \node[tx,text width=7.2cm] at (0.25,-0.78)
  {\emph{PK margin} (population-PK model, log exposure)\\[2pt]
   $S_i(a)=\underbrace{\alpha_0+\alpha_1\log a+X_i^\top\alpha_X}_{\mu_S(a,X_i)}+\ \sigma_S\,\eta_i$};
 \draw[mg] (0.15,-2.12) rectangle (7.55,-3.37);
 \node[tx,text width=7.2cm] at (0.25,-2.20)
  {\emph{Exposure--safety margin}\\[2pt]
   $T_i(a)=\ind\bigl\{S_i(a)>\thr_i\bigr\}$,\quad $\thr_i=\muthr(X_i)-\sthr\,\xi_{Ti}$\\[2pt]
   $\thr_i$: the patient's toxic exposure threshold};
 \draw[mg] (0.15,-3.54) rectangle (7.55,-5.38);
 \node[tx,text width=7.2cm] at (0.25,-3.62)
  {\emph{Exposure--efficacy margin}\\[2pt]
   $R_i(a)=\ind\bigl[m_R\{S_i(a),X_i\}+\bRT\,T_i(a)+\xi_{Ri}>0\bigr]$,\ \ $\bRT\le0$\\[2pt]
   $m_R(s,x)=\beta_{R0}+\beta_{R1}\,h(s)+x^\top\beta_{RX}$\\[2pt]
   $h(s)=\expit\{\gamma(s-s_{50})\}$, which allows a plateau};
 \node[lt] (c1) at (8.45,-1.325) {$\eta_i$};
 \node[lt] (c2) at (8.45,-2.745) {$\xi_{Ti}$};
 \node[lt] (c3) at (8.45,-4.46) {$\xi_{Ri}$};
 \draw[sa] (c1.west)--(7.55,-1.325);
 \draw[sa] (c2.west)--(7.55,-2.745);
 \draw[sa] (c3.west)--(7.55,-4.46);
 \draw[cp] (c1)--node[right=-1pt,font=\tiny,text=BrickRed!85!black]{$\rST$}(c2);
 \draw[cp] (c1.east) to[bend left=62] node[right=-1pt,font=\tiny,text=BrickRed!85!black]{$\rSR$} (c3.east);
 \node[font=\tiny\bfseries,text=BrickRed!85!black,align=center] at (8.95,-0.70) {Gaussian copula $\Gamma$};
 \node[tx,text width=10.1cm] at (0.12,-5.56)
  {The margins are tied only through the patient-level terms $(\eta_i,\xi_{Ti},\xi_{Ri})$, which follow a
   \textbf{Gaussian copula} with correlation matrix $\Gamma$ (red, dashed). Toxicity and response propensities
   are linked only through the phenotype.\\[3pt]
   The dose acts on toxicity only through exposure, and on response only through exposure and toxicity
   ($\bRT$: efficacy lost when toxicity forces dose modification).
   Given $X_i$, the type $U_i$ fixes $S_i(a)$, $T_i(a)$ and $R_i(a)$ at every dose.};
\end{scope}
\draw[fr,fill=MidnightBlue!7] (10.65,\yB) rectangle (18.3,\yBb);
\begin{scope}[shift={(10.65,\yB)}]
 \node[tx,text width=7.4cm] at (0.12,-0.12)
  {{\footnotesize\bfseries 3. Exposure strata: the phenotype $\eta_i$}};
 \begin{scope}[shift={(1.0,-3.75)}]
  \draw[-{Stealth[length=1.6mm]},black!70] (0,0)--(5.35,0) node[below left=1pt and -2pt,font=\tiny]{log dose};
  \draw[-{Stealth[length=1.6mm]},black!70] (0,0)--(0,3.0) node[above right=-3pt and 0pt,font=\tiny]{log exposure};
  \foreach \x/\l in {0.8/a_1,2.3/a_2,3.8/a_3}{\draw[black!70] (\x,0)--(\x,-0.06) node[below,font=\tiny]{$\l$};
     \draw[black!12] (\x,0)--(\x,2.85);}
  \draw[black!55,dashed] (0.3,0.764)--(4.5,2.360);
  \node[font=\tiny,text=black!65,anchor=west] at (4.52,2.36) {$\mu_S(a,X_i)$};
  \draw[MidnightBlue,thick] (0.3,1.334)--(4.2,2.816);
  \draw[BrickRed,thick] (0.3,0.194)--(4.5,1.790);
  \draw[black!45,densely dotted] (0.8,1.524)--(3.8,1.524);
  \fill[MidnightBlue] (0.8,1.524) circle (1.7pt);
  \draw[MidnightBlue,fill=white] (2.3,2.094) circle (1.7pt);
  \draw[MidnightBlue,fill=white] (3.8,2.664) circle (1.7pt);
  \draw[BrickRed,fill=white] (0.8,0.384) circle (1.7pt);
  \draw[BrickRed,fill=white] (2.3,0.954) circle (1.7pt);
  \fill[BrickRed] (3.8,1.524) circle (1.7pt);
  \draw[{Stealth[length=1.2mm]}-{Stealth[length=1.2mm]},MidnightBlue] (2.95,1.771)--(2.95,2.341)
     node[midway,right=-1pt,font=\tiny,text=MidnightBlue]{$\sigma_S\eta_i$};
  \node[font=\tiny,text=MidnightBlue,anchor=south east] at (2.25,2.2) {patient $i$: $\eta_i>0$};
  \node[font=\tiny,text=BrickRed,anchor=north west] at (1.3,0.50) {patient $j$: $\eta_j<0$};
  \node[font=\tiny,text=black!60,anchor=north west] at (-0.3,-0.34)
     {filled: observed at the assigned dose;\ \ open: potential, not observed};
 \end{scope}
 \node[tx,text width=7.4cm] at (0.12,-4.50)
  {$\bullet$ $\eta_i$ fixes the whole line $a\mapsto S_i(a)$. Patients who share $(X_i,\eta_i)$ form one
   principal stratum.\\[2pt]
   $\bullet$ The label is fixed before treatment and independent of $A_i$, so doses can be compared
   causally within a stratum.\\[2pt]
   $\bullet$ It is recovered from the one exposure observed:
   $\eta_i=\{S_i-\mu_S(A_i,X_i)\}/\sigma_S$.\\[2pt]
   $\bullet$ Doses must not be compared at equal observed exposure. The two filled points have the same
   exposure but lie in different strata.};
\end{scope}
\draw[fr,fill=white] (0,\yC) rectangle (18.3,\yCb);
\node[tx,text width=18.05cm] at ($(0,\yC)+(0.12,-0.12)$)
 {{\footnotesize\bfseries 4. Observed data and likelihood}\\[3pt]
  Observed for patient $i$:\ $X_i$, $A_i$ and $(S_i,T_i,R_i)=\{S_i(A_i),T_i(A_i),R_i(A_i)\}$, the potential
  outcomes at the assigned dose only.\\[5pt]
  $L_i(\tht)=\dfrac{1}{\sS}\,\phi(e_i)\ \Phi\bigl(\sg_{Ti}h_{Ti}\bigr)\,\Phi\bigl(\sg_{Ri}h_{Ri}\bigr)$,\qquad
  $e_i=\dfrac{S_i-\muS(A_i,X_i)}{\sS}$,\qquad
  $h_{Ti}=\dfrac{m_T(S_i,X_i)+\rST\,e_i}{\sqrt{1-\rST^2}}$,\qquad
  $h_{Ri}=\dfrac{m_R(S_i,X_i)+\bRT T_i+\rSR\,e_i}{\sqrt{1-\rSR^2}}$,\\[5pt]
  with $m_T(s,x)=\{s-\muthr(x)\}/\sthr$ and signs $\sg_{Ti}=2T_i-1$, $\sg_{Ri}=2R_i-1$. The terms $\rST e_i$
  and $\rSR e_i$ remove confounding from the exposure--toxicity and exposure--response relations. They are
  identified because the randomized dose shifts exposure, which requires at least two doses.\\[3pt]
  Priors: weakly informative, with the two correlations shrunk towards zero. Output: posterior draws
  $\tht^{(m)}$ from an adaptive Metropolis sampler.};
\draw[fr,fill=white] (0,\yD) rectangle (12.3,\yDb);
\node[tx,text width=12.05cm] at ($(0,\yD)+(0.12,-0.12)$)
 {{\footnotesize\bfseries 5. Estimands, computed from each posterior draw}\ \ ($u_{tr}$: utility of outcome $(t,r)$)\\[4pt]
  \textbf{(i) Within an exposure stratum} $(x,e)$, with $h_T,h_R$ as in box 4 at $s=\mu_S(a,x)+\sigma_Se$, $\eta=e$, $T=t$:\\[1pt]
  \quad$\pi_{tr}(a\mid x,e)=\Phi(\sg_th_T)\,\Phi(\sg_rh_R)$,\qquad
  $\theta(a\mid x,e)=\sum_{t,r}u_{tr}\,\pi_{tr}(a\mid x,e)$\\[1pt]
  \quad$\Rightarrow$ \textbf{E3: principal-stratum OBD} $\aobd(x,e)$.\ \
  \emph{Needs also rank preservation.}\\[4pt]
  \textbf{(ii) Averaged over strata:}\ \ $\theta(a\mid x)=\int\theta(a\mid x,e)\,\phi(e)\,de$\ \
  $\Rightarrow$ \textbf{E2: covariate-specific OBD} $\aobd(x)$.\\[4pt]
  \textbf{(iii) Averaged over patients:}\ \ $\theta(a)=\int\theta(a\mid x)\,dP_X(x)$\ \
  $\Rightarrow$ \textbf{E1: population OBD} $\aobd$.\\[1pt]
  \quad\emph{E1 and E2 need randomization only, at the doses studied.}\\[4pt]
  \textbf{(iv) Exposure set to $s$:}\ \ toxicity with probability $\Phi\{m_T(s,x)\}$ and response, absent
  toxicity, with probability $\Phi\{m_R(s,x)\}$\\[1pt]
  \quad$\Rightarrow$ \textbf{E4: doses and populations not studied}.\ \
  \emph{Needs also the exposure-driven assumptions.}};
\draw[fr,fill=white] (12.55,\yD) rectangle (18.3,\yDb);
\begin{scope}[shift={(12.55,\yD)}]
 \node[tx,text width=5.5cm] at (0.12,-0.12) {{\footnotesize\bfseries Stratum-specific utility} (schematic)};
 \begin{scope}[shift={(0.95,-3.05)},yscale=0.78]
  \draw[-{Stealth[length=1.6mm]},black!70] (0,0)--(4.1,0) node[below left=1pt and -2pt,font=\tiny]{dose $a$};
  \draw[-{Stealth[length=1.6mm]},black!70] (0,0)--(0,2.85) node[above right=-3pt and 0pt,font=\tiny]{$\theta(a\mid x,e)$};
  \draw[BrickRed,thick,domain=0.2:3.8,samples=40,smooth] plot (\x,{0.45+1.0*exp(-(\x-2.9)*(\x-2.9)/1.6)});
  \draw[black,thick,domain=0.2:3.8,samples=40,smooth] plot (\x,{0.7+1.25*exp(-(\x-2.0)*(\x-2.0)/1.4)});
  \draw[MidnightBlue,thick,domain=0.2:3.8,samples=40,smooth] plot (\x,{1.05+1.45*exp(-(\x-1.15)*(\x-1.15)/1.3)});
  \fill[BrickRed] (2.9,1.45) circle (1.7pt);
  \fill[black] (2.0,1.95) circle (1.7pt);
  \fill[MidnightBlue] (1.15,2.5) circle (1.7pt);
  \draw[black!60,dashed] (2.0,0)--(2.0,2.7);
  \node[font=\tiny,anchor=north] at (2.0,-0.02) {$\aobd$};
  \node[font=\tiny,text=MidnightBlue,anchor=west] at (1.55,2.62) {slow clearance};
  \node[font=\tiny,text=BrickRed,anchor=north west] at (2.6,0.42) {fast clearance};
 \end{scope}
 \node[tx,text width=5.5cm] at (0.12,-3.46)
  {Each stratum has its own best dose (dots). The population OBD is one flat dose (dashed).
   $G_\varepsilon$ (box 6): share of patients it serves well.};
\end{scope}
\draw[fr,fill=OliveGreen!10] (0,\yE) rectangle (18.3,\yEb);
\node[tx,text width=18.05cm] at ($(0,\yE)+(0.12,-0.12)$)
 {{\footnotesize\bfseries 6. Decision and its uncertainty}\\[3pt]
  Admissible doses: $\piT(a)\le\maxT$ and $\piR(a)\ge\minR$.\ \ \textbf{OBD}: the lowest admissible dose with
  $\theta(a)\ge\max_{a'}\theta(a')-\varepsilon$, that is, within $\varepsilon$ of the best.\\[3pt]
  $q_k(\varepsilon)$ $=$ proportion of posterior draws in which $a_k$ is admissible and within $\varepsilon$ of
  the best.\ \ Select $\hat a=\min\{a_k:\ q_k(\varepsilon)\ge c\}$. If no dose qualifies, no OBD is declared.\\[3pt]
  Flat-dose adequacy $G_\varepsilon(\hat a)$ $=$ proportion of patients for whom $\hat a$ is within
  $\varepsilon$ of the best dose for their own phenotype;\ \ loss $L(\hat a)$ $=$ mean utility given up by not
  dosing by phenotype. A flat dose is judged inadequate if $\Pr\{L(\hat a)>\varepsilon\mid\Dn\}\ge c$.};
\draw[ar] (2.1,\yAb)--(2.1,\yB);
\draw[ar] (9.05,\yAb)--(9.05,\yB) node[midway,right=2pt,lab]{$X_i$ and $U_i$ fix every potential outcome};
\draw[ar] (16.1,\yAb)--(16.1,\yB);
\draw[ar] (5.2,\yBb)--(5.2,\yC) node[midway,right=2pt,lab]{only the assigned dose is seen};
\draw[ar] (14.5,\yBb)--(14.5,\yC) node[midway,right=2pt,lab]{$\eta_i$ recovered from $S_i$};
\draw[ar] (6.15,\yCb)--(6.15,\yD) node[midway,right=2pt,lab]{posterior draws $\tht^{(m)}$};
\draw[ar] (6.15,\yDb)--(6.15,\yE) node[midway,right=2pt,lab]{for every dose $a_k$ and every draw};
\end{tikzpicture}}
\caption{The full model on one page, read from top to bottom. Grey: fixed before treatment. Blue: the three
margins, the copula that ties them, and the exposure strata. White: inference and estimands. Green: the
decision. Symbols are as in Table~\ref{tab:notation}, and $\phi$ and $\Phi$ are the standard normal density and distribution function.}\label{fig:full}
\end{figure}

As is usual for principal-stratification models\citep{jin2008}, the model has two parts:
\begin{equation}\label{eq:factor}
p\{G_i,R_i(a_1),\dots,R_i(a_K)\mid X_i\}=\underbrace{p(G_i\mid X_i)}_{\text{model for the strata}}\times
\underbrace{p\{R_i(a_1),\dots,R_i(a_K)\mid G_i,X_i\}}_{\text{model for response given the stratum}} .
\end{equation}
The dose appears in neither part, because it is randomized and only selects which potential outcomes are seen. Each patient has a \emph{latent type} with
three components that are not observed, the exposure phenotype $\eta_i$, a toxicity propensity $\xi_{Ti}$
and a response propensity $\xi_{Ri}$, with
\begin{equation}\label{eq:type}
U_i=(\eta_i,\xi_{Ti},\xi_{Ri})^\top\mid X_i\ \sim\ N_3(0,\Gamma),\qquad
\Gamma=\begin{pmatrix}1&\rST&\rSR\\ \rST&1&\rTR\\ \rSR&\rTR&1\end{pmatrix},\qquad A_i\indep U_i\mid X_i .
\end{equation}
Given $X_i$, the type fixes every potential outcome of the patient at every dose.

\paragraph{Structural equations.} There is one equation for each solid arrow of Figure~\ref{fig:dag}. For
every dose $a\in\cA$ and every patient,
\begin{align}
\text{exposure:}&& S_i(a)&=\muS(a,X_i)+\sS\,\eta_i, &\muS(a,x)&=\alpha_0+\alpha_1\log a+x^\top\alpha_X,
\label{eq:mS}\\
\text{toxicity:}&& T_i(a)&=\ind\{S_i(a)>\thr_i\}, &\thr_i&=\muthr(X_i)-\sthr\,\xi_{Ti}, \label{eq:mT}\\
\text{response:}&& R_i(a)&=\ind\bigl[m_R\{S_i(a),X_i\}+\bRT\,T_i(a)+\xi_{Ri}>0\bigr],
 &m_R(s,x)&=\beta_{R0}+\beta_{R1}\,h(s)+x^\top\beta_{RX},\label{eq:mR}
\end{align}
with $h(s)=\expit\{\gamma(s-s_{50})\}$, $\muthr(x)$ linear in $x$, and $\alpha_1>0$, $\sS>0$, $\sthr>0$,
$\beta_{R1}\ge0$, $\gamma>0$, $\bRT\le0$. Collect the parameters in
$\tht=(\alpha_0,\alpha_1,\alpha_X,\sS,\muthr,\sthr,\rST,\beta_{R0},\beta_{R1},\beta_{RX},\gamma,s_{50},\bRT,\rSR)$.
Equation \eqref{eq:mS} is \Arank\ with a population-PK mean. Equation \eqref{eq:mT} says that a patient
has toxicity at a dose when the exposure produced by that dose exceeds the patient's own threshold
$\thr_i$, which does not depend on the dose. We name this assumption \Athr. An equivalent form is
$T_i(a)=\ind[m_T\{S_i(a),X_i\}+\xi_{Ti}>0]$ with $m_T(s,x)=\{s-\muthr(x)\}/\sthr$, and because $\alpha_1>0$,
\Amono\ holds automatically. Equation \eqref{eq:mR} lets the dose affect response in two ways only, through
exposure, with a sigmoid curve $h$ that allows a plateau, and through toxicity, which lowers the response
index by $\bRT$. We name this assumption \Aexr.

The components of $U_i$ have a Gaussian copula with correlation matrix $\Gamma$, and we name the
distributional assumption \eqref{eq:type} \Acop. The correlations $\rST$ and $\rSR$ of the exposure
phenotype with the toxicity and response propensities represent confounding of the observed
exposure--toxicity and exposure--response relations, for example when clearance is related to disease
burden. If $\rST=\rSR=0$, exposure is as good as randomized within a dose arm. Otherwise only the
between-arm variation in exposure, which is randomized, separates the effect of exposure from the
difference between kinds of patient. Residual correlation between the propensities that is unexplained by exposure phenotype defines the partial correlation $\rTRS=(\rTR-\rST\rSR)/\sqrt{(1-\rST^2)(1-\rSR^2)}$.

\paragraph{\Api: $\rTRS=0$.} We set
\[
\rTRS=0,\qquad\text{equivalently}\qquad \rTR=\rST\,\rSR\quad\text{and}\quad
\xi_{Ti}\indep\xi_{Ri}\mid(\eta_i,X_i).
\]
Given the phenotype and covariates, a patient's toxicity propensity then carries no information about the
response propensity. This is \Api\ for the toxicity strata\citep{jo2009,ding2017}, conditional on the
phenotype. We adopt it as the data cannot estimate $\rTRS$\citep{cunanan2014}, it removes the
bivariate normal integral from the likelihood, and because it leaves $\rST$ and $\rSR$, which the
randomized dose does identify, as the only dependence parameters to be learned. A non-zero $\rTRS$ is a
case of model misspecification, and is treated as such in Section~\ref{sec:misspec}.
Appendix~\ref{app:alt} gives the model for $\rTRS\ne0$.

\paragraph{The strata in closed form.} Fix covariates $x$ and a phenotype $e$, and write
$s_k(e)=\muS(a_k,x)+\sS e$ for the exposure of that phenotype at dose $a_k$. The probability
of toxicity at dose $a_k$ for phenotype $e$, and the probability of response given the toxicity value $t$ at
that dose, are
\begin{align}
\pT(k,e)&=\Pr\{T(a_k)=1\mid x,\eta=e\}=\Phi\!\left[\frac{m_T\{s_k(e),x\}+\rST\,e}{\sqrt{1-\rST^2}}\right],
\label{eq:pT}\\
\pR(k,e,t)&=\Pr\{R(a_k)=1\mid x,\eta=e,T(a_k)=t\}
=\Phi\!\left[\frac{m_R\{s_k(e),x\}+\bRT\,t+\rSR\,e}{\sqrt{1-\rSR^2}}\right],\label{eq:pR}
\end{align}
for $t\in\{0,1\}$. For a pair $a_j<a_k$, the toxicity strata of patients with phenotype $e$ have
proportions
\begin{equation}\label{eq:omega-e}
\om_{\szz}(e)=1-\pT(k,e),\qquad \om_{\szo}(e)=\pT(k,e)-\pT(j,e),\qquad \om_{\soo}(e)=\pT(j,e),
\end{equation}
and the proportions of Table~\ref{tab:strata} are their averages $\om_g=\E\{\om_g(\eta)\}$ over
$\eta\sim N(0,1)$ and $P_X$.

\paragraph{Response given the stratum and the PCEs.} Under \Api\ the response at a dose depends on the
toxicity stratum only through the toxicity value at that dose. The PCEs of $a_k$ against $a_j$ within a
phenotype, and overall, are therefore
\begin{equation}\label{eq:pce-model}
\begin{aligned}
\Delta_{\szz}(e)&=\pR(k,e,0)-\pR(j,e,0), &\Delta_{\szo}(e)&=\pR(k,e,1)-\pR(j,e,0),\\
\Delta_{\soo}(e)&=\pR(k,e,1)-\pR(j,e,1), &\Delta_g&=\frac{\E\{\om_g(\eta)\,\Delta_g(\eta)\}}{\E\{\om_g(\eta)\}},
\end{aligned}
\end{equation}
with the arguments $(a_k,a_j)$ omitted. Here $\Delta_{\szz}\ge0$ is the pharmacological gain,
$\Delta_{\szo}$ sets the gain through $h$ against the loss $\bRT$ and can have either sign, and
$\Delta_{\soo}\ge0$.

\paragraph{Cell probabilities and utilities.} The four joint outcome probabilities of dose $a_k$ for
phenotype $e$, and its margins and mean utility, are
\begin{equation}\label{eq:cells}
\begin{gathered}
\pi_{tr}(a_k\mid x,e)=\pT^{\,t}(1-\pT)^{1-t}\,\pR(k,e,t)^{r}\{1-\pR(k,e,t)\}^{1-r},\qquad
\theta(a_k\mid x,e)=\sum_{t,r}u_{tr}\,\pi_{tr}(a_k\mid x,e),\\
\piT(a_k\mid x,e)=\pT(k,e),\qquad \piR(a_k\mid x,e)=\{1-\pT(k,e)\}\,\pR(k,e,0)+\pT(k,e)\,\pR(k,e,1),
\end{gathered}
\end{equation}
with $\pT=\pT(k,e)$ in the first expression. Averaging over $\eta\sim N(0,1)$ gives the covariate-specific
quantities of tier E2, and averaging also over $P_X$ gives those of tier E1. The quantities of tier E4 follow from \eqref{eq:pT}--\eqref{eq:cells} with $s_k(e)$ replaced by the exposure in question.
No potential outcome is imputed, as every estimand is a closed-form function of $\tht$
(Appendix~\ref{app:da}). Table~\ref{tab:model} collects the model. Appendix~\ref{app:model} gives further
remarks, stating assumption-decision relationship (Table~\ref{tab:assump}).

\begin{table}[!htbp]
\centering\small\renewcommand{\arraystretch}{1.1}
\caption{Components, named assumptions and unknowns of the joint model.}\label{tab:model}
\begin{tabularx}{\textwidth}{@{}L{2.4cm}L{4.9cm}L{4.1cm}Y@{}}
\toprule
Component & Specification & Named assumption & Unknowns\\
\midrule
Assignment & $A_i\indep U_i\mid X_i$ & \Arand & none\\
Latent type & $U_i\mid X_i\sim N_3(0,\Gamma)$, equation~\eqref{eq:type}, with $\rTR=\rST\rSR$ & \Acop, \Api
& $\rST,\rSR$ ($\rTRS$ fixed at $0$)\\
Exposure & equation~\eqref{eq:mS}, the case $\rS=1$ of Appendix~\ref{app:rs} & \Arank &
$\alpha_0,\alpha_1,\alpha_X,\sS$ ($\rS$ fixed at $1$)\\
Toxicity & equation~\eqref{eq:mT} & \Athr. With \Arank\ and $\alpha_1>0$ it implies \Amono &
$\muthr(\cdot),\sthr$\\
Response & equation~\eqref{eq:mR} & \Aexr & $\beta_{R0},\beta_{R1},\beta_{RX},\gamma,s_{50},\bRT$\\
Observed data & values at the assigned dose & \Acons & none\\
\bottomrule
\end{tabularx}
\end{table}

\subsection{How the strata and the utility enter the dose decision}\label{sec:dosesel}
A dosing rule $d$ assigns a dose $d(x,e)\in\cA$ to each kind of patient. Its value is the
mean utility it produces in the target population,
\begin{equation}\label{eq:value}
V(d)=\E\bigl[\theta\{d(X,\eta)\mid X,\eta\}\bigr].
\end{equation}
A flat rule gives every patient the same dose $a$ and has value $\theta(a)$. The rule that gives each
stratum its own best admissible dose has value $\VS$ of \eqref{eq:adequacy}. The dosing rule utilizes this strata-specific value, which Appendix~\ref{app:dosesel} discusses in greater detail:

\paragraph{Decision step 1: Which flat dose.} The flat dose is the population OBD of Definition~\ref{def:obd}. To
see what drives it, compare two doses $\aL<\aH$. By \eqref{eq:util},
\begin{equation}\label{eq:util-diff}
\begin{aligned}
\theta(\aH)-\theta(\aL)={}&u_{11}\,\Delta(\aH,\aL)-u_{00}\,\om_{\szo}\\
&+(100-u_{00}-u_{11})\bigl\{\om_{\szz}\,\Delta_{\szz}-\om_{\szo}\,\piR(\aL\mid\szo)\bigr\}.
\end{aligned}
\end{equation}
The first term is the efficacy gained, the second is the tolerability lost, and the third is the change in
the proportion of patients who respond without toxicity. When the utilities are additive,
$u_{00}+u_{11}=100$, the third term vanishes and the higher dose is better by more than the margin exactly
when
\begin{equation}\label{eq:rule-pair}
\Delta(\aH,\aL)\ >\ \frac{u_{00}}{u_{11}}\,\om_{\szo}+\frac{\varepsilon}{u_{11}} .
\end{equation}
The efficacy difference must exceed the excess toxicity, converted at the rate $u_{00}/u_{11}$ that the
utilities set, plus the margin.

\paragraph{Decision step 2: Does the choice depend on the exposure phenotype?} Equations
\eqref{eq:util-diff} and \eqref{eq:rule-pair} hold within every exposure stratum. With additive utilities,
for patients of phenotype $e$ the higher dose is better by more than the margin when
\begin{equation}\label{eq:rule-e}
\Delta(\aH,\aL\mid e)\ >\ \frac{u_{00}}{u_{11}}\,\om_{\szo}(e)+\frac{\varepsilon}{u_{11}} .
\end{equation}
Both sides change with $e$. For a patient who clears the drug quickly the higher dose adds much response
and little toxicity, and for a patient who clears the drug slowly the reverse holds. The best dose can
therefore differ between phenotypes, and the stratum-specific
OBD $\aobd(x,e)$ of tier E3 records it. Whether the difference matters is measured by the adequacy
$G_\varepsilon$ and the loss $L$ of the flat dose in \eqref{eq:adequacy}. If $L(\aobd)>\varepsilon$, a flat dose is not recommended without qualification, and the analysis reports the rule
$e\mapsto\aobd(x,e)$ and the utility it would recover. Because the phenotype is observed only after
dosing, acting on such a rule needs a baseline covariate that predicts clearance, a test dose, or
adjustment after the first exposure measurement.

\paragraph{A strategy for dosing by phenotype.} The phenotype is observed only after dosing, so the rule
$e\mapsto\aobd(x,e)$ cannot be applied at baseline. It can be applied in three ways. The first is
exposure-guided adjustment. Every patient starts on the flat dose $\hat a$, the exposure is measured in
the first cycle, the phenotype is computed from \eqref{eq:eta}, and the dose is moved up or down from the
next cycle according to the cut-points of the estimated rule \eqref{eq:qke}. These cut-points are reported
as multiples of the typical exposure for the dose, so the adjustment needs only the measured exposure
and works like therapeutic drug monitoring. The second is a baseline covariate that predicts clearance,
which replaces the phenotype by the covariate-specific OBD of tier E2 and allows the starting dose itself
to differ between patients (Appendix~\ref{sec:covex}). The third is a test dose, which gives the phenotype
before treatment starts. In each case the rule is an estimate from a small trial. We recommend acting on
it only at phenotypes where $q_k(\varepsilon\mid e)$ is well above the cut-off, and treating it as a
hypothesis to be confirmed in a later trial.

\paragraph{Decision step 3: Plateau or offset.} A small overall difference $\Delta(\aH,\aL)$ is
compatible with two situations, which \eqref{eq:mix} separates. In a \emph{plateau}, the higher dose adds
little even among patients who tolerate both doses, so $\Delta_{\szz}$ is small. In an \emph{offset} there is a real gain among those patients ($\Delta_{\szz}>0$) that is cancelled by a loss among the patients to whom the higher dose adds a toxicity ($\Delta_{\szo}<0$). The flat-dose decision is the same in both, but what should
be done next is not. Decision step~3 does not change
the dose selected in Decision steps~1 and~2. It reads the PCEs \eqref{eq:pce-model} to explain it.

\begin{figure}[!htbp]
\centering
\begin{tikzpicture}[x=0.92cm,y=0.86cm,font=\small]
\fill[OliveGreen!14] (0,1.55)--(6.2,4.03)--(6.2,4.4)--(0,4.4)--cycle;
\fill[Goldenrod!22] (0,0.45)--(6.2,2.93)--(6.2,4.03)--(0,1.55)--cycle;
\fill[BrickRed!13] (0,0)--(6.2,0)--(6.2,2.93)--(0,0.45)--cycle;
\draw[-{Stealth[length=2mm]}] (0,0)--(6.5,0) node[right,align=left,font=\footnotesize]{exposure phenotype $\eta_i$\\(slow clearance $\rightarrow$)};
\draw[-{Stealth[length=2mm]}] (0,0)--(0,4.65) node[above,font=\footnotesize]{toxic exposure threshold $\thr_i$};
\draw[thick] (0,1.55)--(6.2,4.03) node[right,font=\footnotesize]{$\thr_i=S_i(\aH)$};
\draw[thick] (0,0.45)--(6.2,2.93) node[right,font=\footnotesize]{$\thr_i=S_i(\aL)$};
\node[font=\small\bfseries] at (1.3,3.45) {$\szz$};
\node[font=\small\bfseries] at (2.1,1.9) {$\szo$};
\node[font=\small\bfseries] at (4.3,0.75) {$\soo$};
\draw[densely dashed,black!60] (2.75,3.5) ellipse (1.6 and 0.62);
\node[font=\scriptsize,text=black!65] at (2.75,4.25) {most patients};
\fill (5.0,3.2) circle (1.8pt); \node[font=\scriptsize,anchor=west,align=left] at (5.07,3.13) {P};
\fill (2.75,2.3) circle (1.8pt); \node[font=\scriptsize,anchor=west] at (2.82,2.3) {Q};
\end{tikzpicture}
\caption{The plane of the two pre-treatment traits, for fixed covariates and a pair of doses $\aL<\aH$.
Each point is a joint stratum. The three regions are the toxicity strata $\szz$, $\szo$ and $\soo$.
Patients P and Q are both in $\szo$, P because of high exposure with an ordinary threshold and Q because of a
low threshold with ordinary exposure.}\label{fig:plane}
\end{figure}
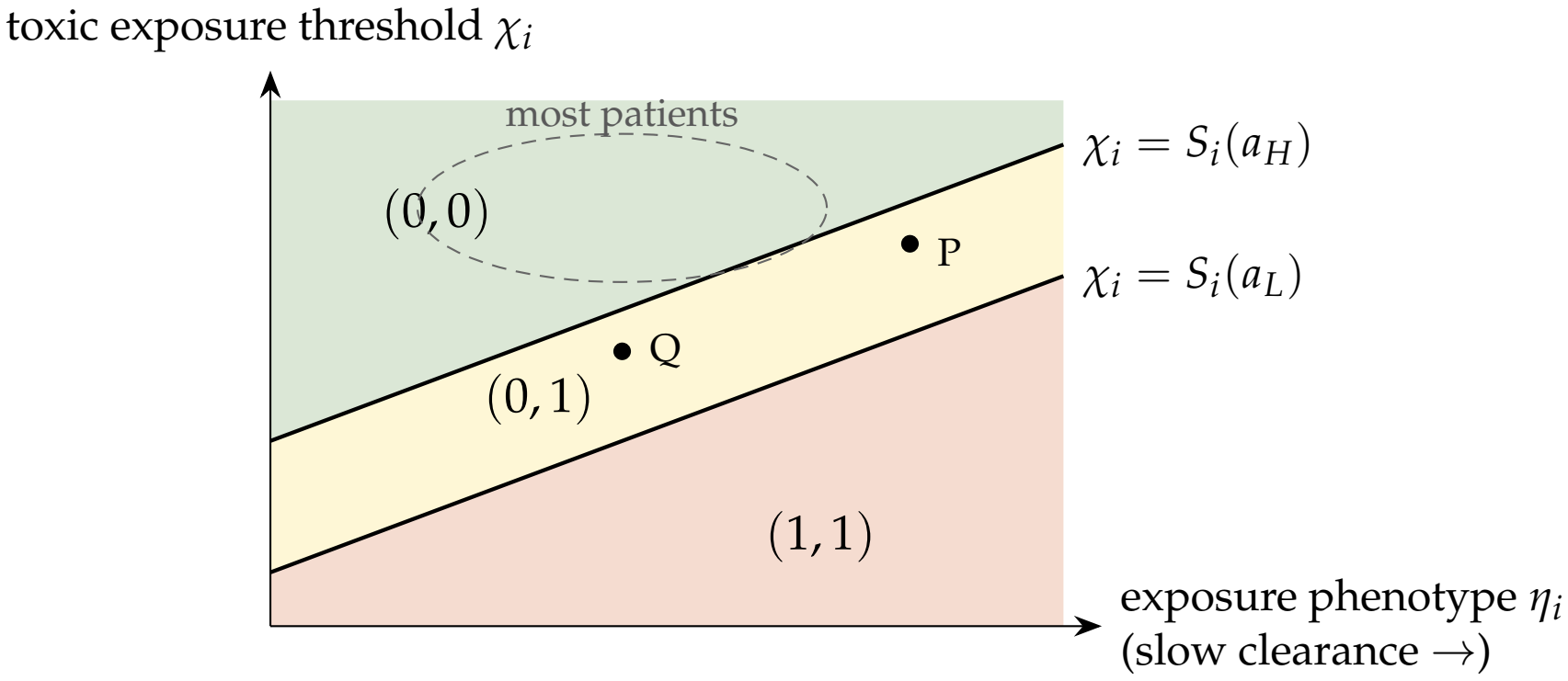

The joint stratum is a point in the plane of two pre-treatment traits (Figure~\ref{fig:plane}), and
membership of $\szo$ has two different origins. Patient P is there because of pharmacokinetics, and a dose adjusted for
exposure would move P into $\szz$. Patient Q is there because of a low threshold, and no pharmacokinetic
adjustment helps. The toxicity stratum of a patient is never known, so a rule cannot assign doses by it.
The exposure phenotype can be measured in every treated patient, and it predicts the toxicity stratum
through \eqref{eq:omega-e}.

\section{Estimation}\label{sec:est}

\subsection{Model distributions and observed-data likelihood}\label{sec:lik}
For patient $i$ the data are $(X_i,A_i,S_i,T_i,R_i)$, where the last three are the potential
values at the assigned dose under \Acons\ assumption. Let
\[
e_i=\frac{S_i-\muS(A_i,X_i)}{\sS}
\]
be the phenotype recovered through \eqref{eq:eta}. It is a function of the data and the PK parameters. The
model of Section~\ref{sec:model} implies three conditional distributions.
\begin{enumerate}
\item \emph{Exposure.} By \eqref{eq:mS} and \eqref{eq:type}, $S_i\mid A_i,X_i\sim N\{\muS(A_i,X_i),\sS^2\}$.
\item \emph{Toxicity given exposure.} Given $\eta_i=e_i$, $\xi_{Ti}\sim N(\rST e_i,1-\rST^2)$, so by
\eqref{eq:mT}, we get the toxicity probit model and the corresponding Gaussian mean (probit index) determining the toxicity cutoff:
\[
T_i\mid S_i,A_i,X_i\sim\operatorname{Bernoulli}\{\Phi(h_{Ti})\},\qquad
h_{Ti}=\frac{m_T(S_i,X_i)+\rST\,e_i}{\sqrt{1-\rST^2}},\qquad m_T(s,x)=\frac{s-\muthr(x)}{\sthr}.
\]
\item \emph{Response given toxicity and exposure.} Given $\eta_i=e_i$, $\xi_{Ri}\sim N(\rSR e_i,1-\rSR^2)$,
and by \Api\ it is independent of $\xi_{Ti}$ and hence of $T_i$. \eqref{eq:mR} now gives the response probit model and the corresponding probit index determining response cutoff:
\[
R_i\mid T_i,S_i,A_i,X_i\sim\operatorname{Bernoulli}\{\Phi(h_{Ri})\},\qquad
h_{Ri}=\frac{m_R(S_i,X_i)+\bRT\,T_i+\rSR\,e_i}{\sqrt{1-\rSR^2}} .
\]
\end{enumerate}
With the signs $\sg_{Ti}=2T_i-1$ and $\sg_{Ri}=2R_i-1$, the contribution of patient $i$ and the likelihood
are
\begin{equation}\label{eq:lik}
L_i(\tht)=\frac{1}{\sS}\,\phi(e_i)\;\Phi(\sg_{Ti}h_{Ti})\;\Phi(\sg_{Ri}h_{Ri}),\qquad
L(\tht)=\prod_{i=1}^{n}L_i(\tht),
\end{equation}
where $\phi$ and $\Phi$ are the standard normal density and distribution function respectively. Appendix~\ref{app:likremarks} shows how the
randomized dose identifies the confounding correlations when at least two doses are studied, although only
weakly in a small trial.

\subsection{Prior distributions}\label{sec:prior}
We use a weakly informative prior. It keeps the model in the pharmacologically plausible region, where a
small trial would otherwise leave it undetermined, without pointing to a particular dose.
Table~\ref{tab:prior-par} gives the distributions used in Section~\ref{sec:sim}, for doses coded as
multiples of the lowest dose and no covariates. The components are independent. With covariates, the
coefficients $\alpha_X$, $\beta_{RX}$ and those of $\muthr(\cdot)$ receive independent normal priors centred
at zero on standardised covariates.

\begin{table}[!htbp]
\centering\small\renewcommand{\arraystretch}{1.12}
\caption{Prior distributions. The normal distribution with mean $m$ and standard deviation $s$ is written $N(m,s^2)$ and the half-normal $N^{+}$. $\bar\ell$ is the mean of the log doses and $\ell_K$ the log of the highest dose.}\label{tab:prior-par}
\begin{tabularx}{\textwidth}{@{}L{2.6cm}L{4.1cm}Y@{}}
\toprule
Parameter & Prior & Reason\\
\midrule
\multicolumn{3}{@{}l}{\emph{Exposure}}\\
$\alpha_0$ & $N(0,1^2)$ & level of log exposure at the lowest dose. In practice centred on the estimate
from the escalation stage\\
$\alpha_1$ & $N(1,0.2^2)$ & dose-proportional kinetics expected, departures allowed\\
$\log\sS$ & $N(\log0.4,\,0.5^2)$ & between-patient standard deviation of log exposure between about $0.15$ and $1.1$\\
\multicolumn{3}{@{}l}{\emph{Toxicity}}\\
$\muthr$ & $N(\ell_K,\,0.75^2)$ & half of patients expected to have toxicity near the typical exposure of
the highest dose, with a prior standard deviation of about one dose doubling\\
$\log\sthr$ & $N(\log0.5,\,0.5^2)$ & at the prior median, toxicity rises from 10\% to 90\% over a 3.6-fold range of
exposure\\
$\rST$ & $(\rST+1)/2\sim\operatorname{Beta}(4,4)$ & mean $0$, standard deviation $1/3$. Shrinkage prior favoring no confounding and allows either sign\\
\multicolumn{3}{@{}l}{\emph{Response}}\\
$\beta_{R0}$ & $N(-1,1^2)$ & leads to response probability at negligible exposure centred at $0.16$\\
$\beta_{R1}$ & $N^{+}(0,2^2)$ & non-negative effect of exposure. No effect is the prior mode\\
$\log\gamma$ & $N(\log2.5,\,0.5^2)$ & steepness of the exposure--response curve\\
$s_{50}$ & $N(\bar\ell,\,0.7^2)$ & half-maximal effect near the centre of the exposures studied\\
$-\bRT$ & $N^{+}(0,1^2)$ & toxicity does not raise the chance of response. No effect is the prior mode\\
$\rSR$ & $(\rSR+1)/2\sim\operatorname{Beta}(4,4)$ & same as for $\rST$\\
\bottomrule
\end{tabularx}
\end{table}

The priors on the two correlations are centred at zero, a deliberate trade to achieve higher precision by
allowing bias (Appendix~\ref{app:priorremarks}). The same prior is used in every scenario of Section~\ref{sec:sim}. It
is not centred on the data-generating values.

\subsection{Posterior sampling}\label{sec:mcmc}
Our analysis does not use any large-sample approximations. The posterior density is $p(\tht\mid\Dn)\propto p(\tht)\,L(\tht)$, with $L$ from \eqref{eq:lik}. It has no
closed form, and we sample it by an adaptive random-walk Metropolis algorithm\citep{haario2001,roberts2009}
in three blocks that follow the three factors of \eqref{eq:lik}, after mapping the parameters to the real line.
The retained draws are $\tht^{(1)},\dots,\tht^{(M)}$.
In Section~\ref{sec:sim} the burn-in is 4000 iterations, followed by 20\,000 iterations of which every
20th is kept ($M=1000$). Convergence is assessed with several chains by the potential scale reduction
factor\citep{gelman1992} and the effective sample size. Appendix~\ref{app:mcmc} gives the update steps in details.

\subsection{Posterior functionals}\label{sec:postfun}
Every estimand is a closed-form function of $\tht$, and its posterior distribution is obtained by
evaluating that function at each draw. Phenotype-level quantities are computed on a grid $e_1<\dots<e_J$
(161 equally spaced points on $[-4,4]$) with trapezoidal weights $w_j\propto\phi(e_j)$ that sum to one. For draw $m$,
dose $a_k$ and grid point $e_j$:
\begin{enumerate}
\item Compute $\pT^{(m)}(k,e_j)$ and $\pR^{(m)}(k,e_j,t)$, $t=0,1$, from \eqref{eq:pT}--\eqref{eq:pR}.
\item Compute the phenotype-level margins and utility from \eqref{eq:cells}:
\begin{align*}
\piT^{(m)}(a_k\mid e_j)&=\pT^{(m)}(k,e_j),\qquad
\piR^{(m)}(a_k\mid e_j)=\{1-\pT^{(m)}\}\,\pR^{(m)}(k,e_j,0)+\pT^{(m)}\,\pR^{(m)}(k,e_j,1),\\
\theta^{(m)}(a_k\mid e_j)&=\{1-\pT^{(m)}\}\bigl[u_{00}\{1-\pR^{(m)}(k,e_j,0)\}+u_{01}\,\pR^{(m)}(k,e_j,0)\bigr]\\
&\quad+\pT^{(m)}\bigl[u_{10}\{1-\pR^{(m)}(k,e_j,1)\}+u_{11}\,\pR^{(m)}(k,e_j,1)\bigr],
\end{align*}
with $\pT^{(m)}=\pT^{(m)}(k,e_j)$.
\item Average over the phenotype, which gives $\theta^{(m)}(a_k)=\sum_jw_j\,\theta^{(m)}(a_k\mid e_j)$, and likewise
$\piT^{(m)}(a_k)$ and $\piR^{(m)}(a_k)$.
\end{enumerate}
With covariates, steps 1--3 are carried out at each observed $X_i$ and averaged over the target
population. If $P_X$ is the population from which the trial patients were drawn, its uncertainty is
propagated by the Bayesian bootstrap (Section~\ref{sec:uq}). The contrasts needed
for the dose decision are, for each pair $a_j<a_k$ and each draw,
\begin{equation}\label{eq:deltas}
\begin{aligned}
\Delta^{(m)}(a_k,a_j\mid e)&=\piR^{(m)}(a_k\mid e)-\piR^{(m)}(a_j\mid e), &
\om_{\szo}^{(m)}(e)&=\piT^{(m)}(a_k\mid e)-\piT^{(m)}(a_j\mid e),\\
\Delta^{(m)}(a_k,a_j)&=\piR^{(m)}(a_k)-\piR^{(m)}(a_j), &
\om_{\szo}^{(m)}&=\piT^{(m)}(a_k)-\piT^{(m)}(a_j),
\end{aligned}
\end{equation}
together with the utility differences $\theta^{(m)}(a_k\mid e)-\theta^{(m)}(a_j\mid e)$ and
$\theta^{(m)}(a_k)-\theta^{(m)}(a_j)$, which by \eqref{eq:util-diff} equal
$u_{11}\Delta^{(m)}-u_{00}\,\om_{\szo}^{(m)}$ when $u_{00}+u_{11}=100$. The PCEs in toxicity strata are
\begin{equation}\label{eq:pce-post}
\Delta_g^{(m)}(a_k,a_j)=\frac{\sum_jw_j\,\om_g^{(m)}(e_j)\,\Delta_g^{(m)}(e_j)}{\sum_jw_j\,\om_g^{(m)}(e_j)},
\qquad g\in\{\szz,\szo,\soo\},
\end{equation}
with $\om_g^{(m)}(e)$ and $\Delta_g^{(m)}(e)$ from \eqref{eq:omega-e} and \eqref{eq:pce-model}. Posterior
means and equal-tailed 95\% credible intervals of any of these are the means and the 2.5\% and 97.5\%
quantiles of the $M$ values, respectively.

\subsection{Dose-selection criteria}\label{sec:criteria}
The criteria apply Definition~\ref{def:obd} to each posterior draw and summarize the result. A single probability cut-off $c$ is used throughout ($c=0.5$ in Section~\ref{sec:sim}).

\paragraph{Flat dose (estimand tier E1).} For draw $m$, the admissible set is
$\Aadm^{(m)}=\{a_k:\piT^{(m)}(a_k)\le\maxT,\ \piR^{(m)}(a_k)\ge\minR\}$, and
$\theta^{*(m)}=\max_{a\in\Aadm^{(m)}}\theta^{(m)}(a)$ is the best admissible utility. The posterior
probability that dose $a_k$ is admissible and $\varepsilon$-optimal is
\begin{equation}\label{eq:qk}
q_k(\varepsilon)=\frac1M\sum_{m=1}^M\ind\bigl\{a_k\in\Aadm^{(m)},\ \theta^{(m)}(a_k)\ge\theta^{*(m)}-\varepsilon\bigr\},
\end{equation}
and the selected flat dose is the lowest dose that is near-optimal with probability at least $c$:
\begin{equation}\label{eq:rule}
\hat a=\min\{a_k\in\cA:\ q_k(\varepsilon)\ge c\}.
\end{equation}
If no dose qualifies, no OBD is declared. The trial has not identified an acceptable dose and the analysis says so. Since $q_k(\varepsilon)$ is a function of the posterior draws, it can be recomputed for other values of
$\varepsilon$ without refitting the model, and we recommend reporting it for a small range of clinically elicited margins
beside the pre-specified one.

\paragraph{Flat vs not flat.} For each draw, the best utility attainable by phenotype is computed on the
grid, $\theta^{*(m)}(e_j)=\max_{a\in\Aadm^{(m)}(e_j)}\theta^{(m)}(a\mid e_j)$, with
$\Aadm^{(m)}(e_j)$ defined from $\piT^{(m)}(\cdot\mid e_j)$ and $\piR^{(m)}(\cdot\mid e_j)$, and with the
utility of the lowest dose when that set is empty. The adequacy and the loss of the selected flat dose are
\begin{equation}\label{eq:GLpost}
\begin{aligned}
G_\varepsilon^{(m)}(\hat a)&=\sum_jw_j\,\ind\bigl\{\hat a\in\Aadm^{(m)}(e_j),\
\theta^{(m)}(\hat a\mid e_j)\ge\theta^{*(m)}(e_j)-\varepsilon\bigr\},\\
L^{(m)}(\hat a)&=\sum_jw_j\,\theta^{*(m)}(e_j)-\theta^{(m)}(\hat a).
\end{aligned}
\end{equation}
A flat dose is judged \emph{inadequate} when the loss exceeds the indifference margin with posterior probability at
least $c$:
\begin{equation}\label{eq:flatrule}
\Pr\{L(\hat a)>\varepsilon\mid\Dn\}=\frac1M\sum_{m=1}^M\ind\{L^{(m)}(\hat a)>\varepsilon\}\ \ge\ c .
\end{equation}

\paragraph{Principal-stratum OBD (estimand tier E3).} The rule \eqref{eq:qk}--\eqref{eq:rule} is applied within each
phenotype:
\begin{equation}\label{eq:qke}
\begin{aligned}
q_k(\varepsilon\mid e)&=\frac1M\sum_{m=1}^M\ind\bigl\{a_k\in\Aadm^{(m)}(e),\
\theta^{(m)}(a_k\mid e)\ge\theta^{*(m)}(e)-\varepsilon\bigr\},\\
\hat d(e)&=\min\{a_k:\ q_k(\varepsilon\mid e)\ge c\},
\end{aligned}
\end{equation}
and $\hat d(e)=\hat a$ for phenotypes at which no dose qualifies. Because $\theta(a\mid e)$ is continuous
in $e$, the rule $\hat d$ is a step function. It assigns a dose to each interval of the phenotype and is reported as a small table of cut-points. On the scale of the observable, a phenotype $e$ corresponds to an
exposure that is $\exp(\sS e)$ times the typical exposure for the dose.

\paragraph{The criteria in terms of the principal causal effects.} Between two doses $a_j<a_k$, the posterior
probability that the higher dose is better by more than the margin for phenotype $e$ is
$\Pr\{\theta(a_k\mid e)-\theta(a_j\mid e)>\varepsilon\mid\Dn\}$. With additive utilities this is, by
\eqref{eq:rule-e},
\begin{equation}\label{eq:pairpost}
\Pr\Bigl\{\Delta(a_k,a_j\mid e)>\frac{u_{00}}{u_{11}}\,\om_{\szo}(e)+\frac{\varepsilon}{u_{11}}\Bigm|\Dn\Bigr\}
=\frac1M\sum_{m=1}^M\ind\Bigl\{\Delta^{(m)}(a_k,a_j\mid e)>\frac{u_{00}}{u_{11}}\,\om_{\szo}^{(m)}(e)
+\frac{\varepsilon}{u_{11}}\Bigr\},
\end{equation}
and the population version uses $\Delta^{(m)}(a_k,a_j)$ and $\om_{\szo}^{(m)}$. These pairwise
probabilities are reported for adjacent doses beside the rule. They show for each phenotype where
along the dose range the gain in response stops paying for the added toxicity. For Decision step~3 of
Section~\ref{sec:dosesel}, the posterior distributions of $\Delta_{\szz}$ and $\Delta_{\szo}$ from
\eqref{eq:pce-post} are reported for the pair formed by $\hat a$ and the next higher dose. $\Delta_{\szz}$ posterior concentrated near zero indicates a plateu, while a toxicity offset is indicated by $\Delta_{\szz}$ being positive with $\Delta_{\szo}$ negative simultaneously.

\subsection{Uncertainty quantification}\label{sec:uq}
The dose that is selected is a function of the data, and a different sample could have given a different
dose. The analysis therefore reports, beside the selection, how sure it is. The quantities below need no computation beyond that of Section~\ref{sec:postfun}.

Let $\aobd^{(m)}$ be the OBD computed from draw $m$ by \eqref{eq:obd},
with $\aobd^{(m)}=\varnothing$ when $\Aadm^{(m)}$ is empty. Then
\begin{equation}\label{eq:pk}
p_k=\frac1M\sum_{m=1}^M\ind\bigl\{\aobd^{(m)}=a_k\bigr\},\qquad
p_{\varnothing}=\frac1M\sum_{m=1}^M\ind\bigl\{\Aadm^{(m)}=\emptyset\bigr\}
\end{equation}
are the posterior probability that $a_k$ is the OBD and the posterior probability that no dose is
admissible. Note that $\sum_kp_k+p_{\varnothing}=1$. This is the posterior distribution of the estimand E1 itself.

The probability $q_k(\varepsilon)$ of \eqref{eq:qk} answers a
different question from $p_k$, not whether $a_k$ is \emph{the} OBD, but whether choosing it would be
acceptable and would cost less than $\varepsilon$. With two near-equivalent
doses, each may have $p_k$ near one half, which looks like ignorance, while both have $q_k$ near one,
which says correctly that either choice is sound. The selection rule \eqref{eq:rule} is based on $q_k$ for
this reason.

\paragraph{Decision Regret.} The posterior expected regret of dose $a_k$, given that it is
admissible, is
\begin{equation}\label{eq:regret}
\overline{\reg}_k=\frac{\sum_{m}\ind\{a_k\in\Aadm^{(m)}\}\bigl\{\theta^{*(m)}-\theta^{(m)}(a_k)\bigr\}}
               {\sum_{m}\ind\{a_k\in\Aadm^{(m)}\}} ,
\end{equation}
the mean utility expected to be given up, on the 0--100 scale, if $a_k$ is chosen.

\paragraph{Whether one dose suits all patients.} The posterior distributions of $G_\varepsilon(\hat a)$ and
$L(\hat a)$ from \eqref{eq:GLpost} are summarized by their means and 95\% credible intervals, and
$\Pr\{L(\hat a)>\varepsilon\mid\Dn\}$ of \eqref{eq:flatrule} is the posterior probability that a flat dose
gives up more than the indifference margin. For the phenotype rule, $q_k(\varepsilon\mid e)$ of
\eqref{eq:qke} is reported as a function of $e$. Most designs are characterised by operating characteristics computed before the trial, which do not say how probable it is that the selected dose is the right one for the data in hand
(Appendix~\ref{app:uqremarks}). Quantities above address this gap.

\paragraph{Uncertainty about the patient population.} With baseline covariates, the population quantities
depend on the un-modeled covariate distribution $P_X$ as well, so we use the Bayesian bootstrap\citep{rubin1981}. Posterior draw $m$ pairs $\tht^{(m)}$ with weights
$(v_1^{(m)},\dots,v_n^{(m)})\sim\operatorname{Dirichlet}(1,\dots,1)$ on the observed patients, and the
population utility is $\theta^{(m)}(a_k)=\sum_iv_i^{(m)}\,\theta^{(m)}(a_k\mid X_i)$, with $\piT^{(m)}(a_k)$
and $\piR^{(m)}(a_k)$ formed in the same way. The probabilities $p_k$ and $q_k(\varepsilon)$, the regret
and the adequacy and loss of a flat dose are computed from these draws, so they reflect the uncertainty in $P_X$ along with the parameters. When the target population differs from the trial population, its covariate distribution
replaces the weights, and the selected dose can change (Appendix~\ref{sec:covex}).

\subsection{Evaluation criteria}\label{sec:crit}
The method is evaluated on ten criteria, grouped (nick-named C1, C2, etc.) by the question they answer
(Table~\ref{tab:crit}). Let $\hat a$ denote the dose selected by a method in a simulated trial, with $\hat a=\varnothing$ if it
selects none, and let $\cA_\varepsilon=\{a\in\Aadm:\theta(a)\ge\max_{a'\in\Aadm}\theta(a')-\varepsilon\}$ be the
true set of near-optimal doses. Probabilities and expectations are over repeated trials in a scenario. Criteria C1--C5 and C10 apply to every method and are
those on which published designs report. C6--C8 are specific to the questions this paper raises.
Appendix~\ref{app:crit} gives the principles for a fair comparison with other methods, a qualitative
comparison with published designs and the answers in numbers.

\begin{table}[!htbp]
\centering\footnotesize\renewcommand{\arraystretch}{1.15}
\caption{Evaluation criteria C1--C10: the question, the relevant quantities and a one-line answer for the proposed method. Appendix~\ref{sec:c12} gives the answers in numbers.}\label{tab:crit}
\begin{tabularx}{\textwidth}{@{}L{3.1cm}L{5.4cm}Y@{}}
\toprule
Question & Relevant quantities & Answer\\
\midrule
C1. Does it pick the right dose? & Strict and $\varepsilon$-tolerant probabilities of correct selection, $\Pr(\hat a=\aobd)$ and $\Pr(\hat a\in\cA_\varepsilon)$. & We nearly always pick a near-optimal dose, but between two near-equivalent doses, we don't reliably pick the lower at these small sample sizes.\\
C2. How costly are its errors? & Expected regret $\E\{\max_{a\in\Aadm}\theta(a)-\theta(\hat a)\}$ on the utility scale. & Our errors are mostly choices between neighbouring near-equivalent doses, so their cost is well below the indifference margin.\\
C3. Does it select unacceptable doses? & $\Pr\{\piT(\hat a)>\maxT\}$ and $\Pr\{\piR(\hat a)<\minR\}$. & Our method never selects an over-toxic dose, and it selects a dose just below the response floor in a small percentage of trials.\\
C4. Does it stop when it should? & $\Pr(\hat a=\varnothing)$ when $\Aadm=\emptyset$, and when $\Aadm\neq\emptyset$. & Yes, our method declares no dose when none is acceptable (100\% empirical specificity/true negative rate) and seldom does so when one is.\\
C5. Are its estimates accurate? & Bias, root mean squared error, and coverage and width of 95\% intervals for $\theta(a_k)$, $\piT(a_k)$ and $\piR(a_k)$. & Our method gives posterior estimates more precise than arm-level estimates and the credible intervals cover close to nominally, at the price of some shrinkage bias from the prior and the parametric sigmoidal exposure-response curve.\\
C6. Is its stated confidence honest? & Calibration of the stated probability $q_k(\varepsilon)$ against the frequency with which $a_k\in\cA_\varepsilon$, and the Brier score. & Our method is conservative. Doses given a probability between $0.1$ and $0.9$ are near-optimal more often than stated.\\
C7. Does it recover the causal exposure--response relation? & Error of the predicted utility at a dose not studied and in a population with shifted pharmacokinetics. & Partially. Such predictions are nearly unbiased with honest but wide intervals, and individual curve parameters are weakly determined.\\
C8. Does it serve patients who differ? & Error in the adequacy $G_\varepsilon(\hat a)$ and the loss $L(\hat a)$, and regret within the strata at the 10th, 50th and 90th percentiles of the phenotype. & Yes, and this is the main purpose of this work. It detects when a flat dose is inadequate and gives a phenotype rule that recovers most of the loss, while understating the size of the loss.\\
C9. Is it robust? & Change in C1--C3 under violations of the model and under alternative priors. & Under the two misspecified mechanisms examined the dose selection is unaffected, while stratum-specific effects, or the stated uncertainty of phenotype-level summaries, become unreliable. Violations of the causal assumptions and other priors have not been examined.\\
C10. Is it efficient? & The smallest number of patients per dose at which $\Pr(\hat a\in\cA_\varepsilon)$ reaches a stated level. & We intended examination of about 30 to 40 patients per dose for causal signal detection. Smaller trials were not studied and are outside the intended use of our proposed method due to model complexity.\\
\bottomrule
\end{tabularx}
\end{table}

\section{Simulation study}\label{sec:sim}

\subsection{Designing the simulations}\label{sec:simdesign}

\paragraph{Aims.} To evaluate the selection of a flat dose, the detection of an inadequate flat dose, the
uncertainty statements, the analysis under a misspecified model, and the criteria C1--C10 of
Section~\ref{sec:crit}. A comparison with the published method U-MET follows in Section~\ref{sec:umet}.

\paragraph{Trials.} $K=4$ doses, coded as $1,2,4,8$ in multiples of the lowest, with $30$ or $40$ patients
randomized to each dose ($120$ or $160$ patients). The model has twelve parameters, so samples of this size
are needed, and the two sizes are analysed separately.

\paragraph{Data-generating mechanisms.} Table~\ref{tab:scen} lists six scenarios, with scenario G introduced in Section~\ref{sec:umet}. Scenario A is the model
of Section~\ref{sec:model} with $\alpha_0=0$, $\alpha_1=1$, $\sS=0.5$, $\muthr=1.9$,
$\sthr=0.45$, $\beta_{R0}=-1.4$, $\beta_{R1}=1.6$, $\gamma=3$, $s_{50}=0.9$, $\bRT=-0.7$ and
$\rST=\rSR=0$, which gives exposure a coefficient of variation of about 50\%. Scenarios B to E each change
one feature of A, as given in the table. In E the data have a residual association $\rTRS=0.4$ between the
toxicity and response propensities, which violates \Api. Scenario F lies outside the model family. We take $15\%$ of patients to be slow clearers whose
log exposure is higher by $0.9$, which gives a two-component normal mixture with the same overall standard
deviation as in A. The toxic threshold has a logistic distribution with the mean and standard deviation of
A. The probability of response is $0.08+0.50\,h(s)$ with $h$ as in A, multiplied by $0.55$ when toxicity
occurs. The causal assumptions \Arank, \Athr, \Aexr\ and \Api\ hold in F, but the latent traits are not
Gaussian, the links are not probit and the effect of toxicity on response is not additive on the probit
scale. The prior of Table~\ref{tab:prior-par} defining our weakly informative prior is used throughout for all simulation runs and is not centred on the
data-generating values.

\paragraph{Estimands and decision constants.} Utilities $(u_{00},u_{11})=(40,60)$, limits $\maxT=0.33$ and
$\minR=0.20$, margin $\varepsilon=3$ and cut-off $c=0.5$ are used, so that the pairwise criterion
\eqref{eq:rule-pair} is $\Delta>\tfrac23\,\om_{\szo}+0.05$. True values (Table~\ref{tab:scen}) were computed by numerical integration and confirmed by simulating the potential outcomes of $100\,000$ patients
per scenario at all four doses, with a largest difference in mean utility of $0.3$ points. In scenario F, they come from the PK-driven non-Gaussian generating mechanism itself and do not involve the fitted model, hence robustifying our numerical analysis.

\begin{table}[!htbp]
\centering\footnotesize\renewcommand{\arraystretch}{1.12}
\caption{Scenarios and true values. Upper part: the scenario, how it differs from scenario A, the OBD, the
near-optimal doses (admissible and within $\varepsilon=3$ of the best), the stratum OBD at the 10th, 50th
and 90th percentiles of the exposure phenotype (of its true distribution in scenario F), and the adequacy $G_\varepsilon$ and loss $L$ of the OBD as a
flat dose. Lower part: mean utility and probabilities of toxicity and response at each dose.}\label{tab:scen}
\setlength{\tabcolsep}{5pt}
\begin{tabular}{@{}lllccccc@{}}
\toprule
 & Scenario & Differs from A & OBD & Near-optimal & Stratum OBD & $G_\varepsilon$ & $L$\\
\midrule
A & Phenotype matters & reference & $a_2$ & $a_2$, $a_3$ & $a_4$, $a_3$, $a_2$ & 0.35 & 6.9\\
B & Flat dose adequate & $\sS=0.15$ & $a_3$ & $a_3$ & $a_3$, $a_3$, $a_2$ & 0.97 & 0.2\\
C & Phenotype matters, confounded & $\rST=0.3$, $\rSR=0.4$ & $a_2$ & $a_2$, $a_3$ & $a_4$, $a_3$, $a_2$ & 0.32 & 6.2\\
D & No acceptable dose & $\beta_{R1}=0.3$ & -- & -- & --, --, -- & -- & --\\
E & Principal ignorability violated & $\rTRS=0.4$ in the data & $a_2$ & $a_2$, $a_3$ & $a_4$, $a_3$, $a_2$ & 0.35 & 6.8\\
F & Mechanism outside the model & see text & $a_2$ & $a_2$, $a_3$ & $a_4$, $a_3$, $a_2$ & 0.30 & 8.2\\
\bottomrule
\end{tabular}

\medskip
\setlength{\tabcolsep}{5.5pt}
\begin{tabular}{@{}lcccccccccccc@{}}
\toprule
 & \multicolumn{4}{c}{Mean utility $\theta(a_k)$} & \multicolumn{4}{c}{Toxicity $\piT(a_k)$} &
\multicolumn{4}{c}{Response $\piR(a_k)$}\\
\cmidrule(lr){2-5}\cmidrule(lr){6-9}\cmidrule(l){10-13}
 & $a_1$ & $a_2$ & $a_3$ & $a_4$ & $a_1$ & $a_2$ & $a_3$ & $a_4$ & $a_1$ & $a_2$ & $a_3$ & $a_4$\\
\midrule
A & 47.1 & 52.3 & 52.9 & 38.4 & 0.00 & 0.04 & 0.22 & 0.61 & 0.12 & 0.23 & 0.36 & 0.38\\
B & 45.9 & 52.1 & 59.6 & 37.3 & 0.00 & 0.01 & 0.14 & 0.65 & 0.10 & 0.21 & 0.42 & 0.39\\
C & 47.8 & 52.7 & 52.2 & 39.0 & 0.01 & 0.06 & 0.25 & 0.59 & 0.13 & 0.25 & 0.37 & 0.38\\
D & 45.1 & 44.4 & 37.0 & 20.1 & 0.00 & 0.04 & 0.22 & 0.61 & 0.09 & 0.10 & 0.10 & 0.07\\
E & 47.1 & 52.2 & 52.6 & 37.9 & 0.00 & 0.04 & 0.22 & 0.61 & 0.12 & 0.23 & 0.36 & 0.37\\
F & 48.2 & 53.8 & 55.4 & 40.2 & 0.00 & 0.04 & 0.21 & 0.59 & 0.14 & 0.26 & 0.40 & 0.40\\
\bottomrule
\end{tabular}
\end{table}

\paragraph{Methods.} (1)~The proposed analysis. (2)~An arm-level reference with the analysis model of
U-BOIN\citep{zhou2019}, labelled ``Arm-level (U-BOIN)'' in the tables. The four joint outcome probabilities
of each arm receive a Dirichlet prior with parameter $0.25$ for each outcome (a prior sample size of one), and the selection rule
\eqref{eq:qk}--\eqref{eq:rule} is applied to its posterior draws. U-BOIN itself is a two-stage adaptive
design that selects the admissible dose with the highest posterior mean utility. By Proposition~\ref{prop:modelfree} the reference targets the same E1 without structural assumptions. (3)~In scenarios A and C, the proposed model with
$\rST=\rSR=0$ fixed.

\paragraph{Performance measures and replication.} Each cell has $1000$ simulated trials, so the Monte Carlo standard error of a proportion is at most $1.6$
percentage points. Each fit used $4000$ burn-in iterations and $20\,000$ further iterations, of which every
20th was kept, and acceptance rates averaged $0.30$ in every block. Computations were done in R (version
4.6.0) with one global seed and took under two hours on 11 physical cores (11 parallel R processes) on authors' AMD Ryzen 7900X CPU.

\subsection{A synthetic oncology trial}\label{sec:example}
We first analyse one data set from scenario A, a randomized trial of an oral targeted agent with $40$
patients on each of four doses. Exposure is the log area under the concentration curve in cycle~1,
toxicity is a dose-modifying adverse event in the first two cycles, and response is an objective tumour
response. Among the realisations with seeds 1 to 20 we took the one whose arm-level counts of toxicity and
response were closest to their expected values, without using any model output. Four chains of $50\,000$
iterations after $5000$ burn-in gave a potential scale reduction factor below $1.002$ and an effective
sample size above $2900$ for every parameter.

\begin{table}[!htbp]
\centering\footnotesize\setlength{\tabcolsep}{4pt}\renewcommand{\arraystretch}{1.15}
\caption{Synthetic trial: data and flat-dose analysis. Tox., Resp.: patients with toxicity and with
response. $\theta$: posterior mean utility (95\% credible interval). $p_k$, $q_k$, $\overline{\reg}_k$:
equations \eqref{eq:pk}, \eqref{eq:qk} and \eqref{eq:regret}. The regret of $a_4$ is not shown because
$a_4$ was admissible in almost no posterior draw. Arm-level (U-BOIN): posterior mean utility (95\% credible
interval) and $q_k$ from the reference analysis without exposure, which uses the analysis model of U-BOIN
and is the model-free anchor of Appendix~\ref{sec:robust}. The last column is the true value.}\label{tab:exflat}
\setlength{\tabcolsep}{3.2pt}
\begin{tabular}{@{}lccccccccccccc@{}}
\toprule
 & & & & \multicolumn{6}{c}{Proposed} & \multicolumn{2}{c}{Arm-level (U-BOIN)} & True\\
\cmidrule(lr){5-10}\cmidrule(lr){11-12}\cmidrule(l){13-13}
Dose & $n$ & Tox. & Resp. & $\theta$ & $\piT$ & $\piR$ & $p_k$ & $q_k$ & $\overline{\reg}_k$ & $\theta$ & $q_k$ & $\theta$\\
\midrule
$a_1$ & 40 & 0 & 3 & 45.9 (42.7, 50.5) & 0.00 & 0.10 & 0.00 & 0.00 & 4.6 & 44.7 (40.8, 50.7) & 0.01 & 47.1\\
$a_2$ & 40 & 1 & 8 & 51.7 (47.0, 56.7) & 0.03 & 0.22 & 0.33 & 0.33 & 3.2 & 51.0 (45.0, 58.6) & 0.27 & 52.3\\
$a_3$ & 40 & 6 & 15 & 55.0 (47.8, 62.4) & 0.20 & 0.38 & 0.67 & 0.99 & 0.1 & 56.3 (45.8, 66.9) & 0.91 & 52.9\\
$a_4$ & 40 & 25 & 16 & 42.1 (32.2, 52.6) & 0.56 & 0.41 & 0.00 & 0.00 & -- & 39.3 (27.6, 51.6) & 0.00 & 38.4\\
\bottomrule
\end{tabular}
\end{table}

\paragraph{Flat dose.} In Table~\ref{tab:exflat} the posterior is split between $a_2$ and $a_3$ as the
OBD, but $a_3$ is near-optimal with probability $0.99$, so the rule \eqref{eq:rule} selects $\hat a=a_3$.
The true OBD is $a_2$, and $a_3$ is also truly near-optimal. Table~\ref{tab:exdelta} shows why the two are
close. From $a_2$ to $a_3$ the response gain just meets the requirement $\Delta>\tfrac23(0.16)+0.05=0.16$
of \eqref{eq:rule-pair}, whereas from $a_3$ to $a_4$ the utility falls by $12.8$ points.

\paragraph{The model-free anchor.} The arm-level estimates of the mean utility (Table~\ref{tab:exflat})
need no structural assumption. They differ from the model-based estimates by at most $1.3$ points at the
three lower doses and by $2.9$ points at $a_4$, and the reference selects the same dose with less
assurance. The model-based credible intervals are $15$ to $31\%$ narrower. The conclusion about the flat dose therefore does not rest on the structural assumptions of the model in this data set.

\begin{table}[!htbp]
\centering\footnotesize\setlength{\tabcolsep}{4pt}\renewcommand{\arraystretch}{1.12}
\caption{Synthetic trial: the contrasts between adjacent doses that drive the decision, for all patients
and at three exposure phenotypes. $\Delta$: gain in response probability. $\om_{\szo}$: excess toxicity.
Utility difference $=60\Delta-40\,\om_{\szo}$. Posterior means (95\% credible intervals). $\Pr(>\varepsilon)$:
posterior probability \eqref{eq:pairpost} that the higher dose is better by more than $\varepsilon=3$. The
last three columns are the true values.}\label{tab:exdelta}
\begin{tabular}{@{}lccccccc@{}}
\toprule
 & & & & & \multicolumn{3}{c}{True}\\
\cmidrule(l){6-8}
Pair & $\Delta$ & $\om_{\szo}$ & Utility difference & $\Pr(>\varepsilon)$ & $\Delta$ & $\om_{\szo}$ & Diff.\\
\midrule
\multicolumn{8}{@{}l}{\emph{All patients}}\\
$a_1\to a_2$ & 0.12 (0.06, 0.17) & 0.03 (0.01, 0.06) & 5.8 (2.3, 9.5) & 0.94 & 0.11 & 0.03 & 5.2\\
$a_2\to a_3$ & 0.16 (0.09, 0.24) & 0.16 (0.11, 0.22) & 3.3 ($-$2.2, 9.0) & 0.53 & 0.14 & 0.19 & 0.6\\
$a_3\to a_4$ & 0.03 ($-$0.07, 0.13) & 0.36 (0.26, 0.48) & $-$12.8 ($-$21.7, $-$4.3) & 0.00 & 0.01 & 0.38 & $-$14.5\\
\addlinespace\multicolumn{8}{@{}l}{\emph{Phenotype $e=-1.3$ (10th percentile): rule $a_4$, true stratum OBD $a_4$}}\\
$a_1\to a_2$ & 0.01 (0.00, 0.04) & 0.00 (0.00, 0.00) & 0.6 (0.0, 2.3) & 0.01 & 0.02 & 0.00 & 1.0\\
$a_2\to a_3$ & 0.08 (0.01, 0.18) & 0.01 (0.00, 0.04) & 4.3 (0.3, 10.7) & 0.64 & 0.11 & 0.01 & 6.7\\
$a_3\to a_4$ & 0.26 (0.11, 0.45) & 0.15 (0.04, 0.31) & 9.9 ($-$2.3, 23.0) & 0.86 & 0.22 & 0.14 & 7.5\\
\addlinespace\multicolumn{8}{@{}l}{\emph{Phenotype $e=0.0$ (median): rule $a_3$, true stratum OBD $a_3$}}\\
$a_1\to a_2$ & 0.09 (0.02, 0.18) & 0.01 (0.00, 0.03) & 4.9 (0.7, 10.6) & 0.75 & 0.10 & 0.00 & 6.0\\
$a_2\to a_3$ & 0.29 (0.15, 0.48) & 0.11 (0.04, 0.19) & 13.2 (3.3, 24.8) & 0.98 & 0.23 & 0.12 & 8.8\\
$a_3\to a_4$ & $-$0.02 ($-$0.18, 0.14) & 0.47 (0.31, 0.64) & $-$19.8 ($-$34.1, $-$6.4) & 0.00 & $-$0.04 & 0.53 & $-$23.7\\
\addlinespace\multicolumn{8}{@{}l}{\emph{Phenotype $e=1.3$ (90th percentile): rule $a_2$, true stratum OBD $a_2$}}\\
$a_1\to a_2$ & 0.31 (0.15, 0.50) & 0.09 (0.01, 0.21) & 14.8 (3.2, 27.6) & 0.98 & 0.23 & 0.10 & 9.8\\
$a_2\to a_3$ & 0.00 ($-$0.16, 0.17) & 0.43 (0.28, 0.58) & $-$17.2 ($-$30.8, $-$3.9) & 0.00 & $-$0.03 & 0.51 & $-$22.1\\
$a_3\to a_4$ & $-$0.11 ($-$0.23, 0.01) & 0.39 (0.24, 0.55) & $-$22.3 ($-$34.4, $-$11.1) & 0.00 & $-$0.08 & 0.35 & $-$18.6\\
\bottomrule
\end{tabular}
\end{table}

\paragraph{A flat dose should not be recommended.} Table~\ref{tab:exsum} collects the phenotype-level
results. For nearly half of the patients $a_3$ is not within the margin of their own best dose, and
$\Pr\{L(a_3)>\varepsilon\mid\Dn\}=0.90$, so a flat dose is judged inadequate by \eqref{eq:flatrule}. No
other flat dose does better.

\begin{figure}[!htbp]
\centering
\includegraphics[width=0.98\textwidth]{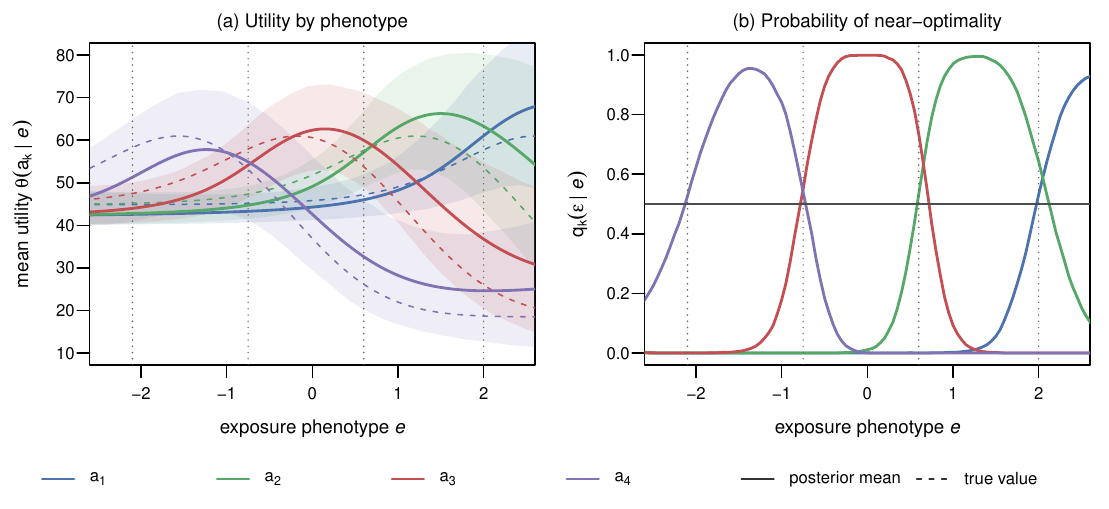}
\caption{Synthetic trial. (a) Mean utility of each dose as a function of the exposure phenotype: posterior
mean (solid), 95\% credible band (shaded) and true value (dashed). (b) Posterior probability
$q_k(\varepsilon\mid e)$ that each dose is admissible and near-optimal for phenotype $e$. The horizontal
line is the cut-off $c=0.5$. Dotted vertical lines are the cut-points of the estimated rule.}\label{fig:example}
\end{figure}

\paragraph{The exposure phenotype decides.} Table~\ref{tab:exdelta} and Figure~\ref{fig:example} show the
criterion \eqref{eq:rule-e} across phenotypes. The estimated rule \eqref{eq:qke} gives $a_4$ to the fastest
clearers and lower doses as clearance slows, with the cut-points of Table~\ref{tab:exsum}, and it agrees
with the true stratum OBD at the three phenotypes of Table~\ref{tab:exdelta}. Under the true model its mean
utility is close to that of the best possible rule and well above that of the flat dose, with a lower
probability of toxicity.

\begin{table}[!htbp]
\centering\footnotesize\renewcommand{\arraystretch}{1.12}
\caption{Synthetic trial: phenotype-level and stratum-level results for the selected flat dose $a_3$.
Estimates are posterior means (95\% credible intervals). The rule gives $a_4$ below the first cut-point and
$a_1$ above the last.}\label{tab:exsum}
\begin{tabularx}{\textwidth}{@{}Yll@{}}
\toprule
Quantity & Estimate & True value\\
\midrule
\multicolumn{3}{@{}l}{\emph{Is one dose enough?}}\\
Adequacy $G_\varepsilon(a_3)$ & $0.54$ ($0.40$, $0.69$) & $0.58$\\
Loss $L(a_3)$, in utility points & $5.5$ ($1.8$, $9.6$) & $6.3$\\
$\Pr\{L(a_3)>\varepsilon\mid\Dn\}$ & $0.90$ & --\\
Posterior mean loss of the flat dose $a_2$ (larger for $a_1$ and $a_4$) & $8.8$ & --\\
\addlinespace\multicolumn{3}{@{}l}{\emph{Phenotype rule \eqref{eq:qke}}}\\
Cut-points in the phenotype $e$ between $a_4$, $a_3$, $a_2$ and $a_1$ & $-0.75$, $0.6$, $2.0$ & $-1.05$, $0.35$, $1.75$\\
The same as multiples of the typical exposure for the dose (posterior mean $\sS=0.51$) & $0.68$, $1.36$, $2.8$ & --\\
Phenotype below which no dose qualifies ($2\%$ of patients, who are given $\hat a$) & $e=-2.1$ & --\\
Probability that $a_4$ is near-optimal at the 10th percentile of the phenotype & $0.95$ & --\\
Mean utility under the true model: estimated rule, flat dose $a_3$, best possible rule & -- & $58.9$, $52.9$, $59.2$\\
Toxicity probability under the true model: estimated rule, flat dose $a_3$ & -- & $0.12$, $0.22$\\
\addlinespace\multicolumn{3}{@{}l}{\emph{Toxicity strata for the pair $(a_3,a_4)$}}\\
Proportions of $\szz$, $\szo$ and $\soo$ & $0.44$, $0.37$, $0.20$ & --\\
Principal causal effect $\Delta_{\szz}$ & $0.22$ ($0.11$, $0.34$) & --\\
Principal causal effect $\Delta_{\szo}$ & $-0.22$ ($-0.40$, $-0.02$) & --\\
\bottomrule
\end{tabularx}
\end{table}

\paragraph{Role of the principal causal effects.} For the pair $(a_3,a_4)$ the higher dose raises the
response probability among patients who would tolerate both doses and lowers it among those to whom it adds
a toxicity (Table~\ref{tab:exsum}). The overall difference of $0.03$ is therefore an offset and not a
plateau (Decision step~3 of Section~\ref{sec:dosesel}), which is not visible in the arm-level response rates of
$15/40$ and $16/40$.

\subsection{Selection of a flat dose}\label{sec:simsel}
Table~\ref{tab:sel} gives the distribution of the selected dose. In scenarios A, C and E the proposed
analysis selects the OBD and a near-optimal dose more often than the arm-level reference and declares no
dose less often. In scenario B the two perform alike, and in scenario D the proposed analysis declares no
dose in nearly every trial. The difference comes from the structure across doses, which narrows the
credible intervals for $\theta(a_k)$ by about $15$ to $35\%$ (Table~\ref{tab:est} in
Appendix~\ref{app:sim}). Appendix~\ref{app:sim} compares the bias and the root mean squared error of the two sets of estimates. Neither analysis separates $a_2$ from $a_3$ reliably, because their true utilities differ by only $0.6$
points. The expected regret is at most $1.6$ points in every cell, well below the margin of $3$.  The proposed analysis never selected a dose above the toxicity
ceiling, whereas the arm-level reference did so in three trials.

Fixing the two correlations at zero is correct in scenario A and incorrect in scenario C, where it lowers
strict correct selection from $75.4\%$ to $44.1\%$. The confounded within-arm relation favours $a_3$, whose
toxicity probability is $0.25$ against $0.06$ for $a_2$. The credible intervals from the restricted model
cover the true $\theta(a_k)$ in $91$ to $96\%$ of trials, against $94$ to $97\%$ when the correlations are
estimated.

The selected dose violates a limit in at most $4.5\%$ of trials for the proposed analysis (always
$a_1$, which lies below the response floor), and in scenario D the arm-level reference selects an
unacceptable dose in $5.9$ to $11.0\%$ of trials against at most $0.1\%$ for our method.

\begin{table}[!htbp]
\centering\footnotesize\setlength{\tabcolsep}{4.5pt}\renewcommand{\arraystretch}{1.05}
\caption{Selection of a flat dose: percentage of 1000 trials in which no dose (``None'') or each dose was
selected. Strict: the OBD (or ``None'' in scenario D). $\varepsilon$-Tolerant: a near-optimal dose. Regret: true utility
given up, averaged over trials that selected a dose. Unaccepted: percentage of trials selecting a dose that
violates a limit. Nearly all such selections were of a dose below the response floor. Arm-level (U-BOIN): the reference analysis with the U-BOIN model (Section~\ref{sec:simdesign}).}\label{tab:sel}
\begin{tabular}{@{}lllrrrrrrrrr@{}}
\toprule
 & $n$ & Analysis & None & $a_1$ & $a_2$ & $a_3$ & $a_4$ & Strict & $\varepsilon$-Tolerant & Regret & Unaccepted\\
\midrule
A & 30 & Proposed & 1.7 & 2.7 & 58.2 & 37.4 & 0.0 & 58.2 & 95.6 & 0.54 & 2.7\\
 &  & Arm-level (U-BOIN) & 10.1 & 3.0 & 41.0 & 45.9 & 0.0 & 41.0 & 86.9 & 0.49 & 3.0\\
 &  & $\rST=\rSR=0$ & 1.5 & 1.9 & 61.0 & 35.6 & 0.0 & 61.0 & 96.6 & 0.51 & 1.9\\
 & 40 & Proposed & 0.6 & 1.4 & 65.2 & 32.8 & 0.0 & 65.2 & 98.0 & 0.51 & 1.4\\
 &  & Arm-level (U-BOIN) & 6.5 & 1.8 & 40.8 & 50.8 & 0.1 & 40.8 & 91.6 & 0.41 & 1.9\\
 &  & $\rST=\rSR=0$ & 0.7 & 1.1 & 68.7 & 29.5 & 0.0 & 68.7 & 98.2 & 0.51 & 1.1\\
\addlinespace
B & 30 & Proposed & 0.2 & 0.0 & 21.5 & 78.3 & 0.0 & 78.3 & 78.3 & 1.61 & 0.0\\
 &  & Arm-level (U-BOIN) & 1.4 & 0.5 & 19.8 & 78.3 & 0.0 & 78.3 & 78.3 & 1.57 & 0.5\\
 & 40 & Proposed & 0.0 & 0.0 & 18.6 & 81.4 & 0.0 & 81.4 & 81.4 & 1.39 & 0.0\\
 &  & Arm-level (U-BOIN) & 0.5 & 0.2 & 15.4 & 83.9 & 0.0 & 83.9 & 83.9 & 1.18 & 0.2\\
\addlinespace
C & 30 & Proposed & 1.5 & 4.5 & 72.8 & 21.2 & 0.0 & 72.8 & 94.0 & 0.34 & 4.5\\
 &  & Arm-level (U-BOIN) & 11.3 & 6.1 & 48.2 & 34.3 & 0.1 & 48.2 & 82.5 & 0.56 & 6.2\\
 &  & $\rST=\rSR=0$ & 1.8 & 0.0 & 44.5 & 53.7 & 0.0 & 44.5 & 98.2 & 0.30 & 0.0\\
 & 40 & Proposed & 0.7 & 3.3 & 75.4 & 20.6 & 0.0 & 75.4 & 96.0 & 0.27 & 3.3\\
 &  & Arm-level (U-BOIN) & 8.1 & 4.1 & 50.7 & 37.0 & 0.1 & 50.7 & 87.7 & 0.45 & 4.2\\
 &  & $\rST=\rSR=0$ & 0.4 & 0.1 & 44.1 & 55.4 & 0.0 & 44.1 & 99.5 & 0.31 & 0.1\\
\addlinespace
D & 30 & Proposed & 99.9 & 0.0 & 0.1 & 0.0 & 0.0 & 99.9 & 99.9 & -- & 0.1\\
 &  & Arm-level (U-BOIN) & 89.0 & 3.0 & 4.7 & 3.3 & 0.0 & 89.0 & 89.0 & -- & 11.0\\
 & 40 & Proposed & 100.0 & 0.0 & 0.0 & 0.0 & 0.0 & 100.0 & 100.0 & -- & 0.0\\
 &  & Arm-level (U-BOIN) & 94.1 & 1.2 & 3.9 & 0.8 & 0.0 & 94.1 & 94.1 & -- & 5.9\\
\addlinespace
E & 30 & Proposed & 1.6 & 3.9 & 59.5 & 35.0 & 0.0 & 59.5 & 94.5 & 0.48 & 3.9\\
 &  & Arm-level (U-BOIN) & 10.0 & 3.6 & 40.2 & 46.2 & 0.0 & 40.2 & 86.4 & 0.41 & 3.6\\
 & 40 & Proposed & 0.4 & 2.6 & 62.1 & 34.9 & 0.0 & 62.1 & 97.0 & 0.41 & 2.6\\
 &  & Arm-level (U-BOIN) & 6.9 & 2.7 & 42.4 & 48.0 & 0.0 & 42.4 & 90.4 & 0.36 & 2.7\\
\bottomrule
\end{tabular}
\end{table}

\subsection{Uncertainty quantification}\label{sec:simuq}
\paragraph{Probabilities attached to the flat dose.} Table~\ref{tab:uq} summarizes the quantities of
Section~\ref{sec:uq}. In scenarios A, C and E, where two doses are near-equivalent, the posterior probability $p_k$ of the true OBD is modest while the near-optimality probability $q_k$ of the selected dose is high, as anticipated in Section~\ref{sec:uq}. The posterior expected regret of the selected dose
is of the same order as its true regret, and credible intervals for $\theta(a_k)$ cover the true value in
$92$ to $97\%$ of trials.

\begin{table}[!htbp]
\centering\footnotesize\setlength{\tabcolsep}{5pt}\renewcommand{\arraystretch}{1.08}
\caption{Uncertainty about the flat dose. $\bar q_{\hat a}$: mean of $q_k(\varepsilon)$ at the selected
dose. $\bar p$: mean posterior probability of the true answer ($p_k$ at the OBD, or $p_\varnothing$ in scenario D). Regret: posterior expected regret of the selected dose, and its true regret. Brier: mean
squared difference between $q_k(\varepsilon)$ and the indicator that $a_k$ is truly near-optimal, over
doses and trials. Coverage: range over the four doses of the coverage of 95\% credible intervals for
$\theta(a_k)$. Arm-level (U-BOIN): the reference analysis with the U-BOIN model.}\label{tab:uq}
\begin{tabular}{@{}lccccccccc@{}}
\toprule
 & & & & \multicolumn{2}{c}{Regret} & \multicolumn{2}{c}{Brier score} & \\
\cmidrule(lr){5-6}\cmidrule(lr){7-8}
 & $n$ & $\bar q_{\hat a}$ & $\bar p$ & Posterior & True & Proposed & Arm-level (U-BOIN) & Coverage (\%)\\
\midrule
A & 30 & 0.80 & 0.45 & 0.69 & 0.54 & 0.102 & 0.175 & 93.0--95.3\\
 & 40 & 0.81 & 0.52 & 0.67 & 0.51 & 0.084 & 0.161 & 93.5--97.1\\
B & 30 & 0.89 & 0.69 & 0.53 & 1.61 & 0.043 & 0.055 & 91.8--95.6\\
 & 40 & 0.92 & 0.72 & 0.41 & 1.39 & 0.037 & 0.042 & 92.3--96.5\\
C & 30 & 0.79 & 0.54 & 0.73 & 0.34 & 0.095 & 0.187 & 94.4--96.4\\
 & 40 & 0.82 & 0.61 & 0.63 & 0.27 & 0.080 & 0.166 & 93.6--97.0\\
D & 30 & -- & 0.97 & -- & -- & 0.001 & 0.024 & 94.4--96.9\\
 & 40 & -- & 0.99 & -- & -- & 0.000 & 0.015 & 93.9--96.3\\
E & 30 & 0.79 & 0.46 & 0.70 & 0.48 & 0.102 & 0.174 & 93.9--97.0\\
 & 40 & 0.81 & 0.50 & 0.61 & 0.41 & 0.091 & 0.166 & 94.0--95.9\\
\bottomrule
\end{tabular}
\end{table}

\paragraph{Calibration.} Table~\ref{tab:calib} pools all doses, trials and scenarios and compares the
stated probability $q_k(\varepsilon)$ with the frequency with which the dose is truly near-optimal. The two
agree at the extremes, and in between the stated probabilities are conservative. Doses given a probability
of about $0.6$ are near-optimal in $85$ to $87\%$ of cases. The arm-level reference is less sharp, with a
Brier score about twice as large ($0.110$ against $0.058$ with 40 patients per dose and $0.123$ against
$0.069$ with 30). This is calibration over five fixed scenarios and not over a prior distribution of
scenarios.

\begin{table}[!htbp]
\centering\footnotesize\setlength{\tabcolsep}{4pt}\renewcommand{\arraystretch}{1.08}
\caption{Calibration of $q_k(\varepsilon)$, pooled over scenarios A--E, doses and trials. Count: number of
dose-by-trial pairs with a stated probability in the range. Stated: their mean stated probability.
Observed: proportion of them in which the dose is truly near-optimal. Arm-level (U-BOIN): the reference analysis with the U-BOIN model.}\label{tab:calib}
\begin{tabular}{@{}lrccrccrccrcc@{}}
\toprule
 & \multicolumn{6}{c}{30 patients per dose} & \multicolumn{6}{c}{40 patients per dose}\\
\cmidrule(lr){2-7}\cmidrule(l){8-13}
 & \multicolumn{3}{c}{Proposed} & \multicolumn{3}{c}{Arm-level (U-BOIN)} & \multicolumn{3}{c}{Proposed} &
\multicolumn{3}{c}{Arm-level (U-BOIN)}\\
\cmidrule(lr){2-4}\cmidrule(lr){5-7}\cmidrule(lr){8-10}\cmidrule(l){11-13}
Range & Count & Stated & Obs. & Count & Stated & Obs. & Count & Stated & Obs. & Count & Stated & Obs.\\
\midrule
0.0--0.1 & 10856 & 0.01 & 0.01 & 10686 & 0.02 & 0.05 & 11318 & 0.01 & 0.01 & 10931 & 0.02 & 0.05\\
0.1--0.3 & 1966 & 0.19 & 0.29 & 2996 & 0.19 & 0.42 & 1609 & 0.19 & 0.30 & 2850 & 0.18 & 0.39\\
0.3--0.5 & 1454 & 0.40 & 0.62 & 2057 & 0.39 & 0.67 & 1190 & 0.40 & 0.66 & 1800 & 0.40 & 0.70\\
0.5--0.7 & 1613 & 0.60 & 0.85 & 1781 & 0.60 & 0.81 & 1382 & 0.60 & 0.87 & 1606 & 0.60 & 0.87\\
0.7--0.9 & 2138 & 0.81 & 0.96 & 1555 & 0.80 & 0.94 & 2072 & 0.81 & 0.96 & 1621 & 0.80 & 0.95\\
0.9--1.0 & 1973 & 0.96 & 1.00 & 925 & 0.95 & 0.99 & 2429 & 0.96 & 1.00 & 1192 & 0.96 & 0.99\\
\bottomrule
\end{tabular}
\end{table}

\paragraph{Is one dose enough?} In Table~\ref{tab:flat} the adequacy of the selected dose is estimated
close to its true value in every scenario. The loss of a flat dose is understated in scenarios A and C,
which we attribute to shrinkage of the exposure effect by the prior. The decision \eqref{eq:flatrule} is
nevertheless reliable. A flat dose is judged inadequate in most trials in A and C, where it truly is, and
in $3$ to $4\%$ of trials in B, where the OBD loses only $0.2$ points. Evaluated under the true model, the
estimated phenotype rule recovers most of the possible gain in A and C and changes little in B. In
scenario C it is less often correct at the two extreme phenotypes, and at the 10th percentile no dose
reaches the cut-off in $34\%$ of trials. The restricted model with $\rST=\rSR=0$ is misspecified in this
scenario, yet its rule agrees with the true stratum OBD more often ($89$ to $97\%$) and realises a gain of
$6.2$ points, because the confounding has the same direction as the effect of exposure. Section~\ref{sec:lim} returns to this trade-off.

\begin{table}[!htbp]
\centering\footnotesize\setlength{\tabcolsep}{3.6pt}\renewcommand{\arraystretch}{1.08}
\caption{Is one dose enough? Trials that selected a flat dose $\hat a$. Scenario D is omitted because no
dose was selected. $G_\varepsilon$, $L$: posterior mean, true value for the selected dose, and coverage of
the 95\% credible interval (\%). Inadequate: percentage of trials with
$\Pr\{L(\hat a)>\varepsilon\mid\Dn\}\ge0.5$. Rule correct: percentage of trials in which the estimated rule
equals the true stratum OBD at the 10th, 50th and 90th percentiles of the phenotype. Gain: true mean
utility of the estimated rule minus that of $\hat a$. Toxicity: true probability of toxicity under $\hat a$
and under the rule.}\label{tab:flat}
\begin{tabular}{@{}lcccccccccccc@{}}
\toprule
 & & \multicolumn{3}{c}{$G_\varepsilon(\hat a)$} & \multicolumn{3}{c}{$L(\hat a)$} & Inadequate & Rule
correct & & Toxicity\\
\cmidrule(lr){3-5}\cmidrule(lr){6-8}
 & $n$ & Post. & True & Cov. & Post. & True & Cov. & (\%) & (\%) & Gain & flat, rule\\
\midrule
A & 30 & 0.45 & 0.43 & 96.6 & 5.2 & 6.8 & 94.3 & 83.1 & 77, 83, 84 & 5.5 & 0.11, 0.09\\
 & 40 & 0.44 & 0.42 & 96.5 & 5.4 & 6.8 & 93.9 & 89.0 & 81, 85, 88 & 5.7 & 0.10, 0.09\\
B & 30 & 0.78 & 0.79 & 96.6 & 1.2 & 1.8 & 93.3 & 3.5 & 94, 85, 54 & 0.8 & 0.11, 0.10\\
 & 40 & 0.82 & 0.82 & 97.0 & 1.0 & 1.6 & 93.7 & 3.0 & 97, 87, 58 & 0.6 & 0.11, 0.10\\
C & 30 & 0.35 & 0.34 & 97.1 & 5.1 & 6.6 & 93.6 & 77.6 & 60, 89, 63 & 5.1 & 0.10, 0.08\\
 & 40 & 0.36 & 0.34 & 97.6 & 5.1 & 6.5 & 93.4 & 81.0 & 66, 92, 68 & 5.3 & 0.10, 0.08\\
E & 30 & 0.46 & 0.42 & 97.0 & 4.8 & 6.8 & 91.0 & 79.1 & 70, 74, 78 & 5.3 & 0.10, 0.08\\
 & 40 & 0.46 & 0.42 & 96.0 & 4.8 & 6.8 & 90.0 & 81.8 & 75, 78, 82 & 5.4 & 0.10, 0.08\\
\bottomrule
\end{tabular}
\end{table}

\paragraph{Stratum-specific effects.} The posterior means of the PCEs in toxicity strata for adjacent
doses have biases of at most $0.05$ in scenarios A and C, with interval coverage of $90$ to $100\%$
(Appendix~\ref{app:sim}). In scenario E they are biased by up to $0.13$ and coverage falls as low as $40\%$,
the expected consequence of a violated \Api. The dose decision is little affected, but the decomposition by
toxicity stratum that is used to interpret it is not reliable.

\subsection{Misspecified models}\label{sec:misspec}
In two scenarios the data are generated by a mechanism that the fitted model does not describe.

\paragraph{Residual dependence between toxicity and response (scenario E).} The fitted model sets
$\rTRS=0$ and the data have $\rTRS=0.4$, a case of model misspecification inside the model family
(Tables~\ref{tab:sel}--\ref{tab:flat}). The selection of a flat dose and the detection of an inadequate flat dose are as in scenario A, and the loss of a flat dose is understated more. The decomposition by toxicity stratum, which depends on \Api, is unreliable as reported above.

\paragraph{A mechanism outside the model (scenario F).} In Table~\ref{tab:misF} the proposed analysis
selects a near-optimal dose as often as the arm-level reference and the OBD far more often. Its expected
regret is higher because it selects the OBD $a_2$ more often, and the true utility of $a_2$ is $1.6$ points
below that of $a_3$. A flat dose is truly inadequate, with a true loss of $8.2$ points. With 40 patients
per dose it is judged inadequate in $91.4\%$ of trials, and the estimated phenotype rule recovers $6.8$ of
a possible $8.0$ utility points.

The calibration of the two phenotype-level summaries deteriorates. The adequacy of the selected dose is
overstated and its loss is understated, and their credible intervals cover in $88\%$ and $87\%$ of trials
against $96$ to $98\%$ and $93$ to $94\%$ in the correctly specified scenarios. The phenotype rule is less
often correct at the extreme phenotypes than in scenario A. The principal causal effects in toxicity strata
have biases of at most $0.04$ and interval coverage of $90$ to $98\%$. Predictions of the utility of an
unstudied dose and of a population with shifted pharmacokinetics are biased by $-1.3$ and $-1.5$ points,
with coverage of $94\%$. The decisions were thus unaffected by the misspecification, but the stated
uncertainty about the phenotype-level summaries was too narrow.

\begin{table}[!htbp]
\centering\footnotesize\renewcommand{\arraystretch}{1.08}
\caption{Scenario F, a data-generating mechanism outside the fitted model. 1000 trials per row. Upper part:
selection of a flat dose, as in Table~\ref{tab:sel}. Lower part, proposed analysis: mean near-optimality
probability of the selected dose, Brier scores, range over doses of the coverage of 95\% credible
intervals for $\theta(a_k)$, and the quantities of Table~\ref{tab:flat}, with the rule assessed at the true
10th, 50th and 90th percentiles of the phenotype. Arm-level (U-BOIN): the reference analysis with the U-BOIN model.}\label{tab:misF}
\setlength{\tabcolsep}{5pt}
\begin{tabular}{@{}llrrrrrrrrr@{}}
\toprule
$n$ & Analysis & None & $a_1$ & $a_2$ & $a_3$ & $a_4$ & Strict & $\varepsilon$-Tolerant & Regret & Unaccepted\\
\midrule
30 & Proposed & 0.3 & 3.2 & 74.5 & 22.0 & 0.0 & 74.5 & 96.5 & 1.43 & 3.2\\
 & Arm-level (U-BOIN) & 5.3 & 2.6 & 45.7 & 46.4 & 0.0 & 45.7 & 92.1 & 0.97 & 2.6\\
40 & Proposed & 0.0 & 3.1 & 76.5 & 20.4 & 0.0 & 76.5 & 96.9 & 1.45 & 3.1\\
 & Arm-level (U-BOIN) & 2.2 & 2.4 & 45.7 & 49.7 & 0.0 & 45.7 & 95.4 & 0.93 & 2.4\\
\bottomrule
\end{tabular}

\medskip
\setlength{\tabcolsep}{3.4pt}
\begin{tabular}{@{}cccccccccccccc@{}}
\toprule
 & & \multicolumn{2}{c}{Brier score} & Coverage & \multicolumn{3}{c}{$G_\varepsilon(\hat a)$} &
\multicolumn{3}{c}{$L(\hat a)$} & Inadequate & Rule correct & \\
\cmidrule(lr){3-4}\cmidrule(lr){6-8}\cmidrule(lr){9-11}
$n$ & $\bar q_{\hat a}$ & Proposed & \shortstack{Arm-level\\(U-BOIN)} & of $\theta$ (\%) & Post. & True & Cov. & Post. & True & Cov. &
(\%) & (\%) & Gain\\
\midrule
30 & 0.82 & 0.085 & 0.164 & 92--96 & 0.45 & 0.36 & 90 & 5.4 & 8.0 & 88 & 86.5 & 55, 81, 68 & 6.5\\
40 & 0.84 & 0.070 & 0.147 & 93--97 & 0.45 & 0.35 & 88 & 5.7 & 8.0 & 87 & 91.4 & 58, 86, 72 & 6.8\\
\bottomrule
\end{tabular}
\end{table}

\paragraph{A baseline covariate, and the criteria in numbers.} Appendix~\ref{sec:covex} analyses a
synthetic trial with baseline tumour burden as a covariate. The dose selected differs by tumour burden, and
averaging the same posterior draws over a population with a higher tumour burden changes the selected dose,
which is why the target population has to be stated. Appendix~\ref{sec:c12} answers the criteria C1--C10
in numbers.

\subsection{Comparison with U-MET}\label{sec:umet}
The closest published method for a randomized comparison of doses on a utility is U-MET\citep{dangelo2024}
with its extension to several doses, U-MET-m\citep{dangelo2025}. Both use arm-level counts only. The
comparison is on the choice of a flat dose (estimand tier E1) and on the uncertainty attached to it, which is the
only estimand tier on which the two methods answer the same question (Section~\ref{sec:obd}). It adds a seventh
scenario, G, with an efficacy threshold in exposure and wide variability of exposure between patients.
The comparison follows the principles of Appendix~\ref{sec:fair}, with one estimand for all methods, the
same simulated trials and the comparator both at its published settings and calibrated.
Appendix~\ref{app:umet} gives further details.

\paragraph{Main results.} All figures are percentages of 1000 simulated trials with 40 patients per dose,
and every method analyses the same trials.
\begin{itemize}
\item \emph{Scenario G.} The proposed analysis selects the OBD in $83.0\%$ of
trials. U-MET-m selects it in $42.9\%$ and $64.3\%$ of trials at its two published cut-offs, and in
$70.6\%$ after its cut-off is calibrated to our scenarios.
\item \emph{Under-dosing.} At its published cut-offs U-MET-m selects a dose below every near-optimal dose
in $42$ to $54\%$ of trials (cut-off $0.80$) and in $18$ to $28\%$ (cut-off $0.66$) in scenarios A, C, E, F
and G. The proposed analysis does so in $1$ to $17\%$.
\item \emph{No acceptable dose (scenario D).} The proposed analysis selects no dose in $100\%$ of trials.
U-MET-m selects no dose in $27.2\%$ and an unacceptable dose in $72.8\%$.
\item \emph{Where U-MET-m does as well.} Calibrated U-MET-m selects a near-optimal dose about as
often as the proposed analysis in scenarios A, C, E and F ($92$ to $96\%$ against $96$ to $98\%$) and
slightly more often in scenario B, where exposure carries no information ($84.7\%$ against $81.4\%$).
\item \emph{What U-MET-m cannot report.} It has no statement on whether one dose suits all patients. In
scenario G the proposed analysis correctly judges a flat dose inadequate in $99.1\%$ of trials.
\end{itemize}

\paragraph{U-MET-m in the notation of this paper.} At dose $a_k$ there are $n_k$ patients, of whom
$y_{tr,k}$ have the outcome $(T,R)=(t,r)$. Each patient contributes the utility score $u_{T_iR_i}/100$, and
the scores of an arm are added to give its quasi-events $x_k=\sum_{t,r}u_{tr}\,y_{tr,k}/100$. These are
treated as binomial with a uniform prior, so that
\begin{equation}\label{eq:umetpost}
\theta(a_k)/100\mid\Dn\ \sim\ \operatorname{Beta}(1+x_k,\ 1+n_k-x_k)\qquad\text{independently for each dose.}
\end{equation}
A dose is dropped as toxic if $\Pr\{\piT(a_k)>\maxT\mid\Dn\}>c_T$ and as futile if
$\Pr\{\piR(a_k)<\minR\mid\Dn\}>c_E$, with $c_T=0.95$ and $c_E=0.90$ as in the published simulations. For
doses $a_l<a_h$ the method computes
\begin{equation}\label{eq:Phl}
P_{hl}=\Pr\{\theta(a_h)-\theta(a_l)>0\mid\Dn\}
\end{equation}
from the two posteriors \eqref{eq:umetpost}. Let $d^{*}$ be the admissible dose with the highest posterior
mean utility. It is compared with the lower admissible doses one at a time, starting with the lowest, and
the first lower dose $a_l$ with $P_{d^{*}l}\le C_1$ is selected. If $d^{*}$ beats every lower dose then
$d^{*}$ is selected. The published cut-offs are $C_1=0.80$ and $C_1=0.66$. The calibrated version takes the
cut-off that gives the highest percentage of near-optimal selections averaged over the seven scenarios and
both sample sizes, which is $C_1=0.50$. With additive utilities the event in \eqref{eq:Phl} is the pairwise
criterion \eqref{eq:rule-pair} with $\varepsilon=0$, so both methods test the same population contrast.
They differ in how precisely they estimate it and in the rule they apply to it (Table~\ref{tab:um-differ}).

\begin{table}[!htbp]
\centering\small\renewcommand{\arraystretch}{1.08}
\caption{U-MET-m and the proposed analysis: the differences that matter for the choice of dose.}\label{tab:um-differ}
\begin{tabularx}{\textwidth}{@{}L{2.9cm}L{6.1cm}Y@{}}
\toprule
 & U-MET-m & Proposed analysis\\
\midrule
Data used & counts of toxicity and response in each arm & exposure, toxicity and response of each patient\\
Model across doses & none. Each arm has its own posterior & one model. Doses are linked through exposure\\
Likelihood & working binomial likelihood for the sum of utility scores & full likelihood of exposure, toxicity and response\\
Spread of the utility & fixed at its largest possible value (Appendix~\ref{app:um-quasi}) & estimated from the data\\
Admissible dose & kept unless the data show strongly that it breaks a limit ($c_T=0.95$, $c_E=0.90$) & assessed in every posterior draw, with no extra cut-off\\
Decision & the most desirable dose must beat each lower dose with probability above $C_1$ & lowest dose with $q_k(\varepsilon)\ge0.5$\\
When evidence is weak & the lowest admissible dose is selected & the dose most likely to be near-optimal is selected, or none\\
Margin & none by default & $\varepsilon$ on the utility scale\\
Reported uncertainty & $P_{hl}$ for pairs of doses & $p_k$, $q_k(\varepsilon)$, regret, loss of a flat dose\\
Patients who differ & no statement & adequacy $G_\varepsilon$, loss $L$, rule by exposure phenotype\\
\bottomrule
\end{tabularx}
\end{table}

\paragraph{Why variability in exposure matters.} At a fixed dose the exposure of patients often varies
widely, so that patients on the same dose sit on different parts of the exposure--response curve. For
pazopanib, efficacy was related to a threshold in trough concentration with no appreciable benefit above
it, while some adverse events increased over the whole range of concentrations\citep{suttle2014}. An
arm-level method averages over these patients. It then sees a small gain in response and a clear rise in
toxicity at the next dose and has only the arm sizes to separate the two. An example is the randomized
comparison of trastuzumab deruxtecan at 5.4 and 6.4~mg/kg, with response rates of 49.0\% and 56.0\% and
drug-related interstitial lung disease in 12.9\% and 28.0\% of patients\citep{goto2023}. The joint model uses the
exposure of every patient. The principal strata place each patient on the exposure scale, the doses are
linked through exposure and each arm borrows from the others. The contrast in \eqref{eq:rule-pair} is then
estimated more precisely, and the statements about patients who differ (tiers E2 and E3) become available.
Handling this variability is a core strength of a joint model built on principal strata, and scenario G
represents it.

\paragraph{Scenario G.} Scenario G keeps the four doses and the structure of scenario A. Its response curve
is steeper ($\gamma=5$) with a lower half-maximal exposure ($s_{50}=0.4$), which gives a threshold followed
by a plateau, and exposure varies more between patients ($\sS=0.6$, a coefficient of variation of about
66\%). The other changes are $\muthr=1.8$, $\bRT=-0.8$, $\beta_{R0}=-1.15$ and $\beta_{R1}=1.4$. There is no
confounding and the fitted model is correctly specified. Table~\ref{tab:um-truth} gives the true values,
which were confirmed by simulating 100,000 patients per dose with a largest difference of $0.13$ utility
points. Its 2000 trials took a further 12 minutes on the machine of Section~\ref{sec:simdesign}. Dose $a_2$
is the OBD and the only near-optimal dose. Dose $a_1$ is admissible and under-doses by
about 7 utility points, dose $a_3$ over-doses by about 5 points and dose $a_4$ is too toxic. A flat dose is
inadequate, because the OBD is within the margin of the best dose for only 46\% of patients. The best dose
is $a_3$ for a patient at the 10th percentile of the phenotype (fast clearance), $a_2$ at the median and
$a_1$ at the 90th percentile, and dosing by exposure phenotype would gain $9.0$ utility points.

\begin{table}[!htbp]
\centering\small
\caption{Scenario G: true values at each dose. $G_\varepsilon$ and $L$ are the adequacy and the loss of
the dose when it is given to every patient.}\label{tab:um-truth}
\begin{tabular}{@{}lccccccc@{}}
\toprule
Dose & $\theta(a_k)$ & $\piT(a_k)$ & $\piR(a_k)$ & Admissible & Near-optimal & $G_\varepsilon(a_k)$ & $L(a_k)$\\
\midrule
$a_1$ & 54.2 & 0.008 & 0.242 & yes & no & 0.17 & 16.2\\
$a_2$ & 61.5 & 0.070 & 0.404 & yes & yes & 0.46 & 9.0\\
$a_3$ & 56.4 & 0.291 & 0.467 & yes & no & 0.41 & 14.0\\
$a_4$ & 37.9 & 0.645 & 0.396 & no & no & 0.12 & 32.5\\
\bottomrule
\end{tabular}
\end{table}

\begin{figure}[!htbp]
\centering
\includegraphics[width=0.84\textwidth]{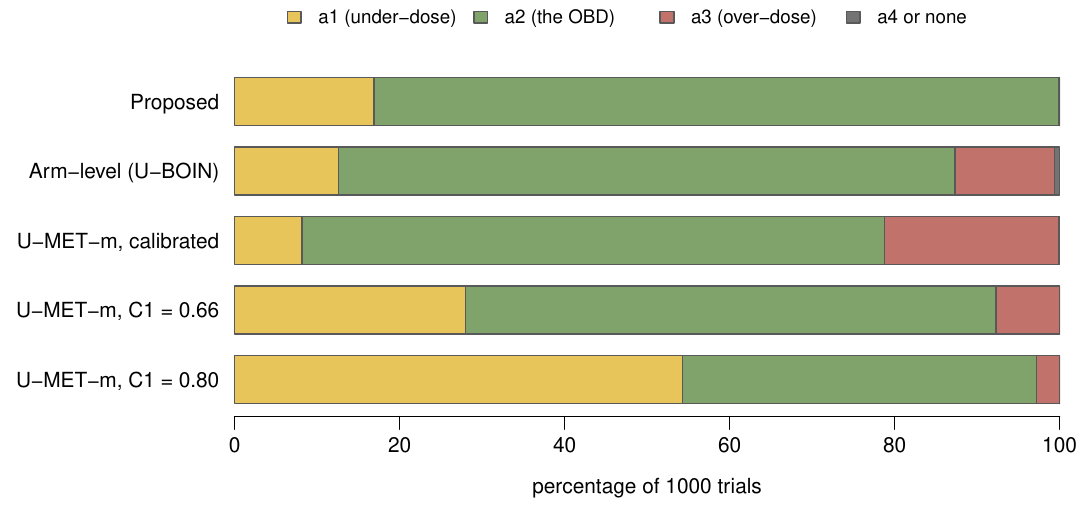}
\caption{Scenario G, 40 patients per dose: the dose selected by each analysis in 1000 trials.}\label{fig:um-bars}
\end{figure}

\paragraph{Selection of a flat dose in scenario G.} Table~\ref{tab:um-sel} and Figure~\ref{fig:um-bars} give
the selected dose. With 40 patients per dose the proposed analysis selects the OBD in $83.0\%$ of trials,
the arm-level reference in $74.7\%$ and U-MET-m in $42.9\%$, $64.3\%$ and $70.6\%$ for its three versions.
The errors of the proposed analysis are almost all selections of $a_1$ ($16.9\%$). At $C_1=0.80$ U-MET-m
selects $a_1$ in $54.3\%$ of trials, and the calibrated version selects the over-dose $a_3$ in $21.1\%$
against $0.1\%$ for the proposed analysis. In Figure~\ref{fig:um-bars} the share of the OBD is largest for
the proposed analysis and the share of the over-dose is absent. The patients of the selected dose have a
true response probability of $0.377$ at a toxicity probability of $0.060$ under the proposed analysis. The
calibrated U-MET-m reaches a response probability of $0.404$ at nearly twice the toxicity ($0.112$). The
expected regret is $1.23$ utility points for the proposed
analysis and $4.08$, $2.42$ and $1.68$ for U-MET-m. With 30 patients per dose the pattern is the same
($77.5\%$ against $34.0\%$, $56.2\%$ and $63.7\%$). Table~\ref{tab:um-grid} varies the cut-off $C_1$. A
high cut-off gives under-dosing and a low cut-off gives over-dosing, so the cut-off moves the errors of
U-MET-m and does not remove them. The best cut-off on the grid selects the OBD in $71.0\%$ of trials with
40 patients per dose. The proposed analysis with 30 patients per dose ($77.5\%$) does better than U-MET-m
at any cut-off with 40.

\begin{table}[!htbp]
\centering\footnotesize\setlength{\tabcolsep}{4.2pt}
\caption{Scenario G: selection of a flat dose in 1000 trials (\%). The OBD is $a_2$. Under: $a_1$ selected.
Over: $a_3$ or $a_4$ selected. Regret: true utility given up, averaged over trials that selected a dose.
Response and Toxicity: true probabilities at the selected dose, averaged over the same trials.}\label{tab:um-sel}
\begin{tabular}{@{}llrrrrrrrrrr@{}}
\toprule
$n$ & Analysis & None & $a_1$ & $a_2$ & $a_3$ & $a_4$ & Under & Over & Regret & Response & Toxicity\\
\midrule
30 & Proposed & 0.0 & 21.9 & 77.5 & 0.6 & 0.0 & 21.9 & 0.6 & 1.62 & 0.369 & 0.058\\
 & Arm-level (U-BOIN) & 1.6 & 13.5 & 68.2 & 16.7 & 0.0 & 13.5 & 16.7 & 1.85 & 0.393 & 0.099\\
 & U-MET-m, $C_1=0.80$ & 0.0 & 63.0 & 34.0 & 3.0 & 0.0 & 63.0 & 3.0 & 4.72 & 0.304 & 0.038\\
 & U-MET-m, $C_1=0.66$ & 0.0 & 31.9 & 56.2 & 11.9 & 0.0 & 31.9 & 11.9 & 2.91 & 0.360 & 0.077\\
 & U-MET-m, calibrated & 0.0 & 10.6 & 63.7 & 25.5 & 0.2 & 10.6 & 25.7 & 2.10 & 0.403 & 0.121\\
\addlinespace
40 & Proposed & 0.0 & 16.9 & 83.0 & 0.1 & 0.0 & 16.9 & 0.1 & 1.23 & 0.377 & 0.060\\
 & Arm-level (U-BOIN) & 0.6 & 12.6 & 74.7 & 12.1 & 0.0 & 12.6 & 12.1 & 1.53 & 0.391 & 0.089\\
 & U-MET-m, $C_1=0.80$ & 0.0 & 54.3 & 42.9 & 2.8 & 0.0 & 54.3 & 2.8 & 4.08 & 0.318 & 0.043\\
 & U-MET-m, $C_1=0.66$ & 0.0 & 28.0 & 64.3 & 7.7 & 0.0 & 28.0 & 7.7 & 2.42 & 0.364 & 0.070\\
 & U-MET-m, calibrated & 0.0 & 8.2 & 70.6 & 21.1 & 0.1 & 8.2 & 21.2 & 1.68 & 0.404 & 0.112\\
\bottomrule
\end{tabular}
\end{table}

\begin{table}[!htbp]
\centering\small
\caption{Scenario G: U-MET-m at different cut-offs $C_1$, without margin, and the proposed analysis (\% of
1000 trials, and expected regret).}\label{tab:um-grid}
\begin{tabular}{@{}lcccccccc@{}}
\toprule
 & \multicolumn{4}{c}{30 patients per dose} & \multicolumn{4}{c}{40 patients per dose}\\
\cmidrule(lr){2-5}\cmidrule(l){6-9}
$C_1$ & OBD & Under & Over & Regret & OBD & Under & Over & Regret\\
\midrule
0.50 & 63.7 & 10.6 & 25.7 & 2.10 & 70.6 & 8.2 & 21.2 & 1.68\\
0.55 & 64.0 & 14.7 & 21.3 & 2.16 & 71.0 & 11.3 & 17.7 & 1.73\\
0.60 & 62.8 & 20.5 & 16.7 & 2.33 & 68.1 & 18.7 & 13.2 & 2.04\\
0.66 & 56.2 & 31.9 & 11.9 & 2.91 & 64.3 & 28.0 & 7.7 & 2.42\\
0.70 & 51.1 & 40.6 & 8.3 & 3.36 & 59.5 & 34.5 & 6.0 & 2.80\\
0.80 & 34.0 & 63.0 & 3.0 & 4.72 & 42.9 & 54.3 & 2.8 & 4.08\\
0.90 & 13.7 & 85.9 & 0.4 & 6.25 & 19.1 & 80.4 & 0.5 & 5.86\\
\midrule
Proposed & 77.5 & 21.9 & 0.6 & 1.62 & 83.0 & 16.9 & 0.1 & 1.23\\
\bottomrule
\end{tabular}
\end{table}

\paragraph{Why the proposed analysis does better.} Table~\ref{tab:um-est} compares the three
estimates of the mean utility. U-MET-m and the arm-level reference have the same point estimates up to
their priors, so their errors are alike. Their intervals are not. The intervals of U-MET-m are 29 points
wide and cover the truth in $98.5$ to $99.9\%$ of trials, because the binomial working likelihood fixes the
spread of the utility score at its largest possible value (Appendix~\ref{app:um-quasi}). In scenario G this
working standard deviation is $1.2$ to $1.9$ times the true one, so that the posterior of a dose with 40
patients is as wide as a correctly specified posterior from 11 to 26 patients. The probability
$P_{hl}$ is then pulled towards one half, a cut-off of $0.80$ is seldom reached and the lower dose is
selected. The proposed analysis has the smallest errors and the narrowest intervals, $11.4$ to $18.8$ points
wide with coverage of 93 to 95\%, because the exposure--response structure lets each arm borrow from the
others.

\paragraph{The same trials, one by one.} The analyses can be compared trial by trial because the trials are
the same. With 40 patients per dose the proposed analysis is right and the calibrated U-MET-m wrong in
$23.7\%$ of trials, and the reverse holds in $11.3\%$. The two-dose rule of U-MET as
published\citep{dangelo2024}, applied to $a_1$ and $a_2$ of scenario G, selects the truly better $a_2$ in
$39.0\%$ of trials, selects $a_1$ in $35.0\%$ and gives no firm decision in $26.0\%$. The proposed analysis
also reports what U-MET-m cannot. It judges a flat dose inadequate in $99.1\%$ of trials, and its estimated
rule by exposure phenotype gains $9.2$ utility points over the selected flat dose
(Appendix~\ref{app:um-more}). On the synthetic trial of Section~\ref{sec:example} U-MET-m selects $a_2$ at
$C_1=0.80$ and $a_3$ at $C_1=0.66$, and its 95\% interval for the utility of $a_3$ is $41.2$ to $70.7$
against $47.8$ to $62.4$ for the proposed analysis (Appendix~\ref{app:um-example}).

\begin{table}[!htbp]
\centering\small
\caption{Scenario G, 40 patients per dose: estimation of the mean utility $\theta(a_k)$. Bias and root mean
squared error (RMSE) of the posterior mean, coverage (\%) and mean width of the 95\% interval, each for
$a_1,a_2,a_3,a_4$.}\label{tab:um-est}
\begin{tabular}{@{}lllll@{}}
\toprule
Analysis & Bias & RMSE & Coverage & Width\\
\midrule
Proposed & 0.9, $-$1.1, $-$0.8, 1.2 & 3.2, 3.0, 3.7, 4.9 & 94.5, 94.0, 93.1, 94.4 & 12.4, 11.4, 13.8, 18.8\\
Arm-level (U-BOIN) & $-$0.1, $-$0.1, $-$0.1, 0.0 & 4.2, 4.8, 5.9, 6.1 & 95.4, 94.8, 94.5, 94.9 & 15.5, 18.9, 22.8, 23.3\\
U-MET-m & $-$0.2, $-$0.4, $-$0.3, 0.3 & 4.0, 4.7, 5.7, 6.0 & 99.9, 99.8, 98.6, 98.5 & 29.5, 28.8, 29.3, 28.6\\
\bottomrule
\end{tabular}
\end{table}

\paragraph{Scenarios A to F.} Table~\ref{tab:um-AF} gives the same comparison in the six scenarios of
Table~\ref{tab:scen}. In scenarios A, C, E and F the lowest dose is not acceptable, and U-MET-m selects it
in $42$ to $52\%$ of trials at $C_1=0.80$ and in $18$ to $26\%$ at $C_1=0.66$, against $1.4$ to $3.3\%$ for
the proposed analysis. The calibrated U-MET-m selects a near-optimal dose in $91.8$ to $96.1\%$ of trials
in these scenarios, against $96.0$ to $98.0\%$, and selects the OBD itself less often ($38.7$ to $47.0\%$
against $62.1$ to $76.5\%$) because it has no preference for the lower of two near-equivalent doses. In
scenario B exposure carries no information, and the calibrated U-MET-m ($84.7\%$) and the arm-level
reference ($83.9\%$) do slightly better than the proposed analysis ($81.4\%$). In scenario D no dose is
acceptable. The proposed analysis selects none in $100\%$ of trials and U-MET-m in $27.2\%$ whatever the
cut-off, because a dose is dropped as futile only when the data show this with probability above $0.90$.
Scenarios E and F violate assumptions of the proposed model and the proposed analysis keeps its advantage
in both.

\begin{table}[!htbp]
\centering\scriptsize\setlength{\tabcolsep}{4.6pt}\renewcommand{\arraystretch}{0.97}
\caption{Scenarios A to F, 40 patients per dose: selection of a flat dose in 1000 trials (\%).
Strict: the OBD, or no dose in scenario D. $\varepsilon$-Tolerant: a near-optimal dose. Unaccepted: a dose that breaks a
limit. The last column is the $\varepsilon$-tolerant measure with 30 patients per dose.}\label{tab:um-AF}
\begin{tabular}{@{}llrrrrrrrrrr@{}}
\toprule
 & Analysis & None & $a_1$ & $a_2$ & $a_3$ & $a_4$ & Strict & $\varepsilon$-Tolerant & Regret & Unaccepted & $\varepsilon$-Tolerant, $n=30$\\
\midrule
A & Proposed & 0.6 & 1.4 & 65.2 & 32.8 & 0.0 & 65.2 & 98.0 & 0.51 & 1.4 & 95.6\\
 & Arm-level (U-BOIN) & 6.5 & 1.8 & 40.8 & 50.8 & 0.1 & 40.8 & 91.6 & 0.41 & 1.9 & 86.9\\
 & U-MET-m, $C_1=0.80$ & 0.0 & 42.3 & 49.3 & 8.4 & 0.0 & 49.3 & 57.7 & 2.80 & 42.3 & 44.8\\
 & U-MET-m, $C_1=0.66$ & 0.0 & 22.1 & 50.8 & 26.9 & 0.2 & 50.8 & 77.7 & 1.65 & 22.3 & 72.4\\
 & U-MET-m, calibrated & 0.0 & 5.7 & 41.9 & 51.9 & 0.5 & 41.9 & 93.8 & 0.68 & 6.2 & 91.4\\
\addlinespace
B & Proposed & 0.0 & 0.0 & 18.6 & 81.4 & 0.0 & 81.4 & 81.4 & 1.39 & 0.0 & 78.3\\
 & Arm-level (U-BOIN) & 0.5 & 0.2 & 15.4 & 83.9 & 0.0 & 83.9 & 83.9 & 1.18 & 0.2 & 78.3\\
 & U-MET-m, $C_1=0.80$ & 0.0 & 15.1 & 47.4 & 37.5 & 0.0 & 37.5 & 37.5 & 5.60 & 15.1 & 33.0\\
 & U-MET-m, $C_1=0.66$ & 0.0 & 4.3 & 29.7 & 66.0 & 0.0 & 66.0 & 66.0 & 2.80 & 4.3 & 59.3\\
 & U-MET-m, calibrated & 0.0 & 0.6 & 14.7 & 84.7 & 0.0 & 84.7 & 84.7 & 1.18 & 0.6 & 80.9\\
\addlinespace
C & Proposed & 0.7 & 3.3 & 75.4 & 20.6 & 0.0 & 75.4 & 96.0 & 0.27 & 3.3 & 94.0\\
 & Arm-level (U-BOIN) & 8.1 & 4.1 & 50.7 & 37.0 & 0.1 & 50.7 & 87.7 & 0.45 & 4.2 & 82.5\\
 & U-MET-m, $C_1=0.80$ & 0.0 & 52.3 & 41.6 & 6.1 & 0.0 & 41.6 & 47.7 & 2.59 & 52.3 & 37.2\\
 & U-MET-m, $C_1=0.66$ & 0.0 & 26.1 & 53.6 & 20.3 & 0.0 & 53.6 & 73.9 & 1.39 & 26.1 & 64.8\\
 & U-MET-m, calibrated & 0.0 & 7.8 & 47.0 & 44.8 & 0.4 & 47.0 & 91.8 & 0.68 & 8.2 & 87.9\\
\addlinespace
D & Proposed & 100.0 & 0.0 & 0.0 & 0.0 & 0.0 & 100.0 & 100.0 & -- & 0.0 & 99.9\\
 & Arm-level (U-BOIN) & 94.1 & 1.2 & 3.9 & 0.8 & 0.0 & 94.1 & 94.1 & -- & 5.9 & 89.0\\
 & U-MET-m, $C_1=0.80$ & 27.2 & 27.1 & 26.9 & 18.4 & 0.4 & 27.2 & 27.2 & -- & 72.8 & 7.7\\
 & U-MET-m, $C_1=0.66$ & 27.2 & 27.0 & 27.0 & 18.4 & 0.4 & 27.2 & 27.2 & -- & 72.8 & 7.7\\
 & U-MET-m, calibrated & 27.2 & 24.4 & 29.5 & 18.5 & 0.4 & 27.2 & 27.2 & -- & 72.8 & 7.7\\
\addlinespace
E & Proposed & 0.4 & 2.6 & 62.1 & 34.9 & 0.0 & 62.1 & 97.0 & 0.41 & 2.6 & 94.5\\
 & Arm-level (U-BOIN) & 6.9 & 2.7 & 42.4 & 48.0 & 0.0 & 42.4 & 90.4 & 0.36 & 2.7 & 86.4\\
 & U-MET-m, $C_1=0.80$ & 0.0 & 42.7 & 47.5 & 9.8 & 0.0 & 47.5 & 57.3 & 2.58 & 42.7 & 46.1\\
 & U-MET-m, $C_1=0.66$ & 0.0 & 24.2 & 50.5 & 25.3 & 0.0 & 50.5 & 75.8 & 1.56 & 24.2 & 70.5\\
 & U-MET-m, calibrated & 0.0 & 6.1 & 43.3 & 50.5 & 0.1 & 43.3 & 93.8 & 0.54 & 6.2 & 91.6\\
\addlinespace
F & Proposed & 0.0 & 3.1 & 76.5 & 20.4 & 0.0 & 76.5 & 96.9 & 1.45 & 3.1 & 96.5\\
 & Arm-level (U-BOIN) & 2.2 & 2.4 & 45.7 & 49.7 & 0.0 & 45.7 & 95.4 & 0.93 & 2.4 & 92.1\\
 & U-MET-m, $C_1=0.80$ & 0.0 & 42.1 & 46.1 & 11.8 & 0.0 & 46.1 & 57.9 & 3.78 & 42.1 & 44.6\\
 & U-MET-m, $C_1=0.66$ & 0.0 & 17.5 & 50.7 & 31.8 & 0.0 & 50.7 & 82.5 & 2.08 & 17.5 & 75.1\\
 & U-MET-m, calibrated & 0.0 & 3.7 & 38.7 & 57.4 & 0.2 & 38.7 & 96.1 & 0.92 & 3.9 & 94.0\\
\bottomrule
\end{tabular}
\end{table}

\paragraph{Reading the results fairly.} U-MET-m asks a narrower question, needs no exposure data and makes
none of the structural assumptions of the joint model, and it is scored here on the estimand of this paper.
Its published cut-offs come from simulations with two doses and other limits, so the calibrated version is
the fair comparator. Against it the advantage of the proposed analysis is large in scenarios D and G and
small elsewhere. The fitted model is correctly specified in scenario G, and the proposed analysis has its
own errors there, since it under-doses in $17$ to $22\%$ of trials and understates the loss of a flat dose
(Appendix~\ref{app:um-more}).

\FloatBarrier

\section{Limitations}\label{sec:lim}
\paragraph{Limitations of general randomized trials.} Three quantities are beyond the reach of any
parallel-group randomized trial, whatever its size, because each patient is seen at one dose. The first is
the cross-dose correlation $\rS$ of a patient's exposure deviations, which decides whether the phenotype
seen at one dose is the phenotype the patient would have at another. The second is the dependence of the
response at one dose on the toxicity the patient would have at another dose, summarized here by $\rTRS$,
which decides how response differs between toxicity strata. The third is the joint distribution of a
patient's own outcomes across doses, for example whether a patient who responds at one dose would respond
at another, and with it the stratum of any individual patient. The first two are fixed by assumption
($\rS=1$, $\rTRS=0$). Nothing in this paper depends on the third.

\paragraph{Assumptions failure.} Appendix~\ref{app:fail} maps named assumptions to situations in which they fail.

\paragraph{Residual toxicity/response dependence.} In the simulation a violation of the assumption $\rTRS=0$ left the dose decision intact and made the stratum-specific effects unreliable. In
larger trials $\rTRS$ can be used as a sensitivity parameter, varied over a range or given a prior, with
the likelihood of Appendix~\ref{app:alt}.

\paragraph{Sample size.} The work aims at deeper modeling, identifying causal signals, so larger
sample sizes than model-assisted designs may be the price. It is meant for randomized dose-optimization
trials with roughly 30--40 patients per dose, not when smaller sample sizes are non-negotiable.

\paragraph{Weakly determined confounding.} At these sample sizes the two confounding correlations are
weakly determined, so the weakly informative prior influences the phenotype rule to some extent. In the confounded scenario, estimating them
protected the flat-dose selection and interval coverage but gave a less precise phenotype rule than
ignoring them.

\paragraph{Scope of the evaluation.} The arm-level reference uses the analysis model of U-BOIN with the
selection rule of this paper, and not the selection rule or the adaptive stage of that design. Two misspecified mechanisms were examined, a residual association between toxicity and response and
non-Gaussian traits with different link functions. Violations of the causal assumptions (\Arank, \Athr,
\Aexr) were not examined. Comparison with published designs other than U-MET-m (Section~\ref{sec:umet})
under the principles of Appendix~\ref{sec:fair}, and a re-analysis of a completed trial, can be a scope of a future work.

\section*{Supplemental material}
Fully reproducible annotated R code; stored output of simulation study; Appendices~\ref{app:obd} to~\ref{app:notation}

\section*{Declaration of conflicting interests}
Authors declare that there is no conflict of interest.

\section*{Funding}
N/A

{\small\setstretch{1.0}
}

\end{document}


\maketitle

\appendix
\renewcommand{\thetable}{A\arabic{table}}
\renewcommand{\theequation}{A\arabic{equation}}
\setcounter{table}{0}\setcounter{equation}{0}

\noindent This file contains Appendices~\ref{app:obd} to~\ref{app:notation} of the main paper. Sections, equations, tables and figures
without the prefix A are those of the main paper, and the list of references at the end is that of the appendices.

\section{The optimal biological dose: details}\label{app:obd}
This appendix supports Section~\ref{sec:obd}. It gives the seven steps in more detail, states which estimand
tiers a randomized trial identifies without a model, and lists ways of making the dose selection robust.

\subsection{Steps 1--7 in detail}\label{app:steps}
The paragraphs below add detail to the steps of Section~\ref{sec:obd}, under the same step names. Steps~1
and~6 are given in full in that section.

\paragraph{Step 2. Toxicity/Response Trade-off.} To select from multiple doses, ordering them is natural. Doses cannot in general be ordered by comparing $\pi_{tr}$'s one at a time. A higher dose typically brings more responses and more toxicity, so it is better
on one margin and worse on the other. Any choice of dose therefore rests on a judgement of how much toxicity
is worth how much response. The question is only whether that judgement is stated or left implicit.

\paragraph{Step 3. Expected Utility Theorem.} The most direct way of creating a trade-off rule is to give each of the
four outcomes a number $u_{tr}$ that measures how desirable it is, and to rank doses by the average of that
number over patients. We invoke the famous expected-utility
theorem\citep{vnm1944}, which states that any ranking of probability distributions over a finite set of outcomes that is
complete, transitive and continuous, and that satisfies the independence axiom, can be written as a ranking
by the expected value of some outcome scores. A coherent way of preferring one dose to another is thus
equivalent to a choice of $u_{tr}$, and the criteria used by existing designs are special cases (Step~5).

\paragraph{Step 4. Utility scale.} A ranking by average utility does not change if every
$u_{tr}$ is multiplied by a positive constant, or if a constant is added to all four, because the
probabilities sum to one. Two of the four numbers can therefore be fixed without loss. We follow the usual
convention and set response without toxicity (the best outcome) to $u_{01}=100$ and toxicity without response (the worst) to $u_{10}=0$. The values $100$ and $0$ carry no information. They mark the ends of the
scale, and any other pair, such as $1$ and $0$, would rank doses identically. The clinical judgement lies
entirely in the two remaining numbers, $u_{00}$ (neither toxicity nor response) and $u_{11}$ (both), each
between $0$ and $100$ (see the table in Step~4 of Section~\ref{sec:obd}).
An intermediate value has a direct meaning. Setting $u_{00}=40$ says that the outcome ``no toxicity and no
response'' lies 40\% of the way from the worst outcome to the best. Equivalently, a clinician would be
indifferent between that outcome for certain and a treatment giving the best outcome with probability
$0.40$ and the worst with probability $0.60$. The two values are elicited from clinicians with questions of
this kind. The published examples are $(u_{00},u_{11})=(40,60)$ in BOIN12\citep{lin2020boin12} and $(30,50)$
in U-BOIN\citep{zhou2019}.

\paragraph{Step 5. Standard Mean Utility.} The mean utility \eqref{eq:theta} lies between $0$ and $100$. In \eqref{eq:util}, a dose earns $u_{00}$ points for each patient spared toxicity, $u_{11}$ points for each responder, and a
further $100-u_{00}-u_{11}$ points for each patient who both responds and is spared toxicity (a deduction
if $u_{00}+u_{11}>100$). Three familiar criteria are special cases.
\begin{itemize}
\item $u_{00}+u_{11}=100$: the last term vanishes and $\theta=u_{00}(1-\piT)+u_{11}\piR$, a linear trade-off
in which one percentage point of toxicity is offset by $u_{00}/u_{11}$ percentage points of response. In this case only the two margins matter.
\item $u_{00}=u_{11}=0$: $\theta=100\,\pi_{01}$, the proportion of patients who respond without toxicity.
\item $u_{00}=0$, $u_{11}=100$: $\theta=100\,\piR$, the response rate alone, with toxicity entering only through
the limit of Step~6.
\end{itemize}
Equation~\eqref{eq:util} also shows when the \emph{joint} distribution of toxicity and response matters for
the choice of dose: through $\pi_{01}(a\mid x)$ exactly when $u_{00}+u_{11}\neq100$. For example, with
$(u_{00},u_{11})=(30,50)$, a dose with $\piT=0.12$, $\piR=0.36$ and $\pi_{01}=0.30$ has
$\theta=30(0.88)+50(0.36)+20(0.30)=50.4$, and a higher dose with $\piT=0.24$, $\piR=0.46$ and
$\pi_{01}=0.34$ has $\theta=52.6$. The higher dose loses $3.6$ points on toxicity, gains $5.0$ on response
and $0.8$ on the joint term, a net gain of $2.2$ points.

\paragraph{Step 7. We introduce Indifference Margin for OBD.} When efficacy has reached a plateau, two
admissible doses can differ in mean utility by an amount of no clinical importance. Taking the strict
maximiser would then let noise-sized differences decide, and would ignore the standing preference for the
lower of two equivalent doses, which exposes patients to less drug. We therefore introduce an
\emph{indifference margin} $\varepsilon\ge0$, which is the largest difference in mean utility on the 0--100 scale that is regarded as clinically unimportant. We then choose the lowest dose that is within $\varepsilon$ of the
best. In the example of Step~5 the two doses differ by $2.2$ points, so the higher dose is chosen with $\varepsilon=2$ and the lower with $\varepsilon=3$.

\paragraph{Definition and estimand tiers.} The inputs of Definition~\ref{def:obd} are the dose set, the target population $P_X$, the two elicited
utilities $(u_{00},u_{11})$, the two limits $(\maxT,\minR)$, the margin $\varepsilon$ and the handling of
dose modifications. Note that we did not use underlying populations in Definition~\ref{def:obd}, only covariate indexing. Tier E2 is
ordinary conditioning on a baseline variable. In tier E3, admissibility is assessed within the stratum because a dose that is acceptable on
average can carry a probability of toxicity far above the ceiling for patients who clear the drug slowly. The quantities of tier E4 include the utility of a dose not studied, of a dose in a population with
different PK (a new formulation, organ impairment, paediatrics), or of a dose individualised to reach a
target exposure.

\subsection{Estimand tiers based model dependance}\label{sec:modeldep}
This subsection states which estimand tiers a randomized trial identifies
without a model, and gives the proofs.

\begin{proposition}[Model-free identification of E1 and E2]\label{prop:modelfree}
Under \Acons\ and \Arand, for every dose $a_k$ assigned with positive probability at $x$,
$\pi_{tr}(a_k\mid x)=\Pr(T=t,R=r\mid A=a_k,X=x)$. Consequently $\theta(a_k\mid x)$, $\theta(a_k)$, the
admissible set and $\aobd$ restricted to the doses studied are identified from the observed-data
distribution without any further assumption and without a parametric model.
\end{proposition}
\begin{proof}
By \Arand, $\Pr\{T(a_k)=t,R(a_k)=r\mid X=x\}=\Pr\{T(a_k)=t,R(a_k)=r\mid A=a_k,X=x\}$, which equals
$\Pr(T=t,R=r\mid A=a_k,X=x)$ by \Acons. The remaining quantities are functionals of these probabilities and
of $P_X$.
\end{proof}
The \emph{definition} of the OBD among studied doses therefore does not depend on a model, and two models
that fit the arm-level joint distributions equally well imply the same E1 and E2 in large samples. A model
is needed for three other purposes: to gain precision in small samples by borrowing across doses, to reach
tiers E3/E4 and to interpolate between or extrapolate beyond the doses studied.

\begin{proposition}[Identification of the principal-stratum estimand]\label{prop:ps}
Under \Acons, \Arand\ and \Arank, with $\muS$ and $\sS$ identified from the regression of $S_i$ on
$(A_i,X_i)$, the exposure phenotype \eqref{eq:eta} satisfies $\eta_i\indep A_i\mid X_i$, and for every
studied dose $\pi_{tr}(a_k\mid x,e)=\Pr(T=t,R=r\mid A=a_k,X=x,\eta=e)$. Hence $\theta(a_k\mid x,e)$,
$\Aadm(x,e)$, $\aobd(x,e)$, $G_\varepsilon(a_k)$ and $L(a_k)$ are identified.
\end{proposition}
\begin{proof}
Under \Arank, $\eta_i=\{S_i(a)-\muS(a,X_i)\}/\sS$ for any $a$, so $\eta_i$ is a function of the potential
exposures and of $X_i$, and \eqref{eq:eta} follows from \Acons. \Arand\ then gives $\eta_i\indep A_i\mid X_i$
and $A_i\indep\{T_i(a),R_i(a)\}\mid(X_i,\eta_i)$, and the result follows as in
Proposition~\ref{prop:modelfree} with $(X_i,\eta_i)$ in place of $X_i$.
\end{proof}
Proposition~\ref{prop:ps} states how exposure should be ``adjusted for''. Conditioning on the observed
exposure $S_i=s$ across dose arms compares different kinds of patient, because at a fixed $s$ the patients
in a higher-dose arm have a lower phenotype (faster clearance). Conditioning on the phenotype compares
like with like. No assumption about how exposure produces toxicity or response is needed at this tier.
Tier E4 is a bit different, as with $K$ doses the data cover only $K$ curves in the plane of exposure and phenotype,
so the probability of an outcome at a set exposure, averaged over all phenotypes, is not identified
non-parametrically\citep{imbens2009}, and a structural form must supply the rest
(Section~\ref{sec:model}). Table~\ref{tab:tiers} of Section~\ref{sec:obd} summarizes the four estimand tiers.

\subsection{Robustness of dose selection}\label{sec:robust}
We consider a few different ways to quantify robustness stemming from Steps 1-7:

\emph{A model-free anchor.} By Proposition~\ref{prop:modelfree} (Appendix~\ref{sec:modeldep}), a saturated
analysis of the arm-level joint distributions estimates E1 without structural assumptions. Reporting it
beside the model-based estimate shows how far the conclusion rests on the model. Hence, this studies the robustness of our modeling setup against a saturated model. The Dirichlet--multinomial analysis of each dose in U-BOIN\citep{zhou2019} is such a saturated analysis, and it is the arm-level reference of Section~\ref{sec:sim}.

\emph{An
explicit target population.} $\theta(a)$ depends on $P_X$, which should be stated and not left as the
trial's empirical distribution by default.

\emph{Indifference margin.} When $\theta(\cdot)$ is flat near its maximum the maximiser is unstable and of
little clinical consequence. Definition~\ref{def:obd} selects the lowest dose within $\varepsilon$ of the
best, in line with the practice of preferring the lower of two near-equivalent
doses\citep{wang2025rose,chen2026bop}. Hence, this quantifies robustness in terms of the dose level itself.

\emph{Robustness across strata.} Reporting
$G_\varepsilon(\aobd)$ and $L(\aobd)$ of \eqref{eq:adequacy} shows whether the population answer hides
strata for which it is poor.

\emph{A family of utilities instead of one.} This helps quantify robustness to use of different utilities. Let the elicited utilities range
over a convex polytope $\mathcal U$ of pairs $(u_{00},u_{11})$, and let
$\reg_u(a)=\max_{a'\in\Aadm}\theta_u(a')-\theta_u(a)$ be the regret of dose $a$ under $u\in\mathcal U$. By
\eqref{eq:util}, $\theta_u(a)$ is affine in $u$, so $\reg_u(a)$ is convex in $u$ and its maximum over
$\mathcal U$ is attained at a vertex. The minimax-regret dose
$\arg\min_{a\in\Aadm}\max_{u\in\operatorname{vert}(\mathcal U)}\reg_u(a)$ is therefore obtained by evaluating
the utility at the vertices only, four when each of $u_{00}$ and $u_{11}$ is given a range.

\section{The joint model and the dose decision: details}\label{app:model}
This appendix adds remarks to Sections~\ref{sec:po}, \ref{sec:model} and~\ref{sec:dosesel}.

\subsection{Remarks on the strata and the joint model}\label{app:modelnotes}
\paragraph{Principal causal effects: an example.} The components of \eqref{eq:mix} can differ in sign. With hypothetical
proportions $(\om_{\szz},\om_{\szo},\om_{\soo})=(0.60,0.25,0.15)$ and response probabilities at
$(\aL,\aH)$ of $(0.30,0.45)$ in $\szz$, $(0.40,0.30)$ in $\szo$ and $(0.20,0.20)$ in $\soo$, the overall
difference is $0.065$, while $\Delta_{\szz}=0.15$ and $\Delta_{\szo}=-0.10$.

\paragraph{The two parts of the model.} The model describes the complete data of a patient through the
baseline covariates and every potential outcome at every dose. In \eqref{eq:factor}, the first part says what kinds of patient there are, and in what proportions. The second says how each kind
responds at each dose. The PCEs can thus be considered contrasts of it. The dose appears in neither part, because it is randomized and only selects which potential outcomes are seen.
The independence of $A_i$ and $U_i$ in \eqref{eq:type} is \Arand\ stated for the latent type.

\paragraph{Structural equations.} The three equations \eqref{eq:mS}--\eqref{eq:mR} are read as follows.
\begin{itemize}
\item \eqref{eq:mS} is \Arank\ with a population-PK mean, and dose-proportional kinetics is the case
$\alpha_1=1$. It is the case $\rS=1$ of the model for the exposure vector in Appendix~\ref{app:rs}.
\item \eqref{eq:mT} says that a patient has toxicity at a dose when the exposure produced by that dose
exceeds the patient's own threshold $\thr_i$, and that the threshold does not depend on the dose. We name this assumption \Athr. It excludes toxicity that depends on the dose other than through the chosen
exposure metric. An equivalent form is $T_i(a)=\ind[m_T\{S_i(a),X_i\}+\xi_{Ti}>0]$ with
$m_T(s,x)=\{s-\muthr(x)\}/\sthr$, which is the usual probit regression of toxicity on exposure with slope
$1/\sthr$. Because $\alpha_1>0$, exposure increases with dose and \Amono\ holds automatically.
\item \eqref{eq:mR} lets the dose affect response in two ways only. More exposure raises the response index
through $h$, a sigmoid curve that allows a plateau. Toxicity lowers it by $\bRT$, which represents the
efficacy lost when toxicity forces a dose reduction, interruption or discontinuation, and setting $\bRT=0$ removes that path. We name this assumption \Aexr, under which the dose acts on response only through $S_i(a)$ and $T_i(a)$.
\end{itemize}

Equations
\eqref{eq:mS}--\eqref{eq:mR} are three marginal models of the kind built separately in practice: a
population-PK model, an exposure--toxicity model and an exposure--response model, which are tied only through $U_i$. Each component of $U_i$ is standard normal, so
$\{\Phi(\eta_i),\Phi(\xi_{Ti}),\Phi(\xi_{Ri})\}$ has uniform margins and a Gaussian copula with correlation
matrix $\Gamma$. We name the distributional assumption \eqref{eq:type} \Acop\ (Section~\ref{sec:misspec} examines the
analysis when the traits are not Gaussian and the links are not probit). Other marginal curves can be
used without changing the copula. For expert curves $F_T(s,x)$ and $F_R(s,x)$, set $m_T=\Phi^{-1}(F_T)$ and
$m_R=\Phi^{-1}(F_R)$. Each of the correlations has a distinct meaning, as follows.
\begin{itemize}
\item $\rST$: exposure phenotype with toxicity propensity. Patients who clear the drug slowly may also
have a lower, or a higher, threshold, which confounds the observed exposure--toxicity relation.
\item $\rSR$: exposure phenotype with response propensity, for example when clearance is related to disease
burden, which confounds the observed exposure--response relation.
\item $\rTR$: toxicity propensity with response propensity. The part of it not explained by the phenotype is
the partial correlation $\rTRS=(\rTR-\rST\rSR)/\sqrt{(1-\rST^2)(1-\rSR^2)}$.
\end{itemize}
If $\rST=\rSR=0$, exposure is as good as randomized within a dose arm. Otherwise the within-arm relation
between exposure and outcome mixes the effect of exposure with the difference between kinds of patient, and
only the between-arm variation in exposure, which is randomized, separates the two.

\paragraph{\Api.} Section~\ref{sec:model} sets $\rTRS=0$. Given the phenotype and covariates, a patient's toxicity propensity then carries no information about the response propensity. Whatever toxicity and response have in common beyond the structural path $\bRT$ is
explained by exposure. This is \Api\ for the toxicity strata\citep{jo2009,ding2017}, conditional on the
phenotype. We adopt it for three reasons. First, the data cannot estimate $\rTRS$. For patients of a given
phenotype and a pair of doses there are six unknown response probabilities, one for each of three strata at
each dose, and the data give four response rates, by arm and observed toxicity status. The correlation $\rTRS$ is the one
number that closes the gap, and a few dozen binary pairs per dose carry almost no information on
it\citep{cunanan2014}. Second, the restriction removes the bivariate normal integral from the likelihood
and from every functional, which matters when the model is fitted thousands of times. Third, it leaves
$\rST$ and $\rSR$, which the randomized dose does identify, as the only dependence parameters to be
learned. $\rTRS$ remains a sensitivity parameter. Appendix~\ref{app:alt} gives the model for $\rTRS\ne0$,
and Section~\ref{sec:sim} includes a scenario in which the assumption is violated. A non-zero $\rTRS$ is
a case of model misspecification, and is treated as such in Section~\ref{sec:misspec}.

\paragraph{The strata in closed form.} For a patient with phenotype $\eta_i=e$, the two standardised propensities $z_{Ti}=(\xi_{Ti}-\rST e)/\sqrt{1-\rST^2}$ and
$z_{Ri}=(\xi_{Ri}-\rSR e)/\sqrt{1-\rSR^2}$ are independent standard normal variables. Equations \eqref{eq:pT} and \eqref{eq:pR} follow.
For a pair $a_j<a_k$, the toxicity stratum of a patient with phenotype $e$ is $\szz$, $\szo$ or $\soo$
according to the interval in which $z_{Ti}$ falls, which gives \eqref{eq:omega-e}. The joint stratum of a patient is thus fixed by two traits that exist before
treatment: how much exposure the patient gets from a dose ($\eta_i$), and how much exposure the patient can
take before toxicity occurs ($\thr_i$).

\paragraph{Response given the stratum, and the PCEs.} Under \Api\ the response at a dose depends on the
toxicity stratum only through the toxicity value at that dose, which is $0$ at both doses in $\szz$, $0$
at $a_j$ and $1$ at $a_k$ in $\szo$, and $1$ at both in $\soo$. This gives the contrasts \eqref{eq:pce-model}. In $\szz$ there is no toxicity at either dose, the higher dose
gives more exposure, and $\Delta_{\szz}\ge0$, which is the pharmacological gain. In $\szo$ the higher dose
gives more exposure but also toxicity, so the gain through $h$ is set against the loss $\bRT$, and
$\Delta_{\szo}$ can have either sign. In $\soo$ toxicity occurs at both doses and only the exposure differs,
so $\Delta_{\soo}\ge0$. The stratum is needed even though the response at each dose depends only on the
toxicity value at that dose, because a PCE compares the two doses in the same patients, and the stratum is
what says which toxicity values go together. The contrast $\Delta_{\szo}$ compares patients with toxicity in
one arm with patients without toxicity in the other. No analysis that conditions on one observed toxicity
status forms it.

\paragraph{Cell probabilities and utilities.} The effect of the dose on
response for phenotype $e$ is $\Delta(a_k,a_j\mid e)=\piR(a_k\mid x,e)-\piR(a_j\mid x,e)
=\sum_g\om_g(e)\,\Delta_g(e)$. For tier E4, toxicity at a set exposure $s$ has probability $\Phi\{m_T(s,x)\}$. The utility of an unstudied dose or of a studied dose in a population with shifted pharmacokinetics is obtained from \eqref{eq:pT}--\eqref{eq:cells} with $s_k(e)$ replaced by the exposure in question.

\subsection{What each named assumption gives the dose decision}\label{app:assump}
Table~\ref{tab:assump} states what each named assumption gives the dose decision.

\begin{table}[!htbp]
\centering\small\renewcommand{\arraystretch}{1.12}
\caption{What each named assumption gives the dose decision. Decision steps~1--3 are those of
Section~\ref{sec:dosesel}.}\label{tab:assump}
\begin{tabularx}{\textwidth}{@{}L{3.3cm}L{5.3cm}Y@{}}
\toprule
Assumption & States & Gives the dose decision\\
\midrule
\Acons & the data of an arm are the potential outcomes under that dose & arm data describe what the dose
does\\
\Arand & the arms contain the same kinds of patient & the utility and the efficacy difference of each
dose from arm-level data (Decision step~1). Strata in equal proportions in all arms\\
\Amono & no patient has toxicity at a lower dose only & three groups of patients for each pair of doses, with proportions $\om_g$ given by the arm toxicity rates and $\om_{\szo}$ equal to the excess toxicity of the higher
dose\\
\Arank & a patient deviates from the mean exposure by the same amount at every dose, so the cross-dose correlation $\rS$ is $1$ & a phenotype for every patient from one exposure. The utility of each dose, the
dose effect $\Delta(\aH,\aL\mid e)$ and the excess toxicity $\om_{\szo}(e)$ by phenotype (Decision step~2)\\
\Athr & toxicity occurs when exposure exceeds the patient's threshold & the reason a patient is in $\szo$, which is high exposure or low threshold (Figure~\ref{fig:plane}). Toxicity at exposures not studied\\
\Aexr & the dose acts on response only through exposure and toxicity & a reading for each PCE, namely exposure gain in $\szz$ and $\soo$ and exposure gain against toxicity loss in $\szo$ (Decision step~3)\\
\Acop & the three patient traits are jointly normal & closed forms for $\om_g(e)$, the PCEs and the
utilities. Named parameters for confounding ($\rST$, $\rSR$)\\
\Api & given the phenotype and the toxicity value at a dose, the toxicity stratum carries no further
information on response at that dose ($\rTRS=0$) & the PCEs in toxicity strata from the data (Decision step~3). A
likelihood without bivariate integrals\\
\bottomrule
\end{tabularx}
\end{table}

\subsection{The dose decision: further remarks}\label{app:dosesel}
The paragraphs below add to the three decision steps of Section~\ref{sec:dosesel}. Every quantity
is a function of $\tht$. Section~\ref{sec:est} replaces $\tht$ by its posterior distribution.

\paragraph{Decision step 1: Which flat dose.} The three terms of \eqref{eq:util-diff} are read as follows. The first term is the efficacy gained, priced at $u_{11}$ per responder. The second is the tolerability lost, where $\om_{\szo}$ is the share of patients to whom the higher dose adds a toxicity, priced at $u_{00}$
each. The third is the change in the proportion of patients who respond without toxicity,
$\pi_{01}(\aH)-\pi_{01}(\aL)$, written with strata. Such patients are gained in $\szz$, where the higher
dose adds responses, and lost in $\szo$, where patients who responded without toxicity at $\aL$ have
toxicity at $\aH$. With additive utilities the condition is \eqref{eq:rule-pair}.
With $(u_{00},u_{11})=(40,60)$ and $\varepsilon=3$ the condition is
$\Delta>\tfrac23\,\om_{\szo}+0.05$. The utility thus supplies the one number that an efficacy-only rule
lacks, the price of a toxicity. The rule among $K$ doses applies \eqref{eq:obd} to all doses at once. The
pairwise form \eqref{eq:rule-pair} for adjacent doses shows where along the dose range the gain in efficacy
stops paying for the added toxicity.

\paragraph{Decision step 2: Does the choice depend on the exposure phenotype?} Equations
\eqref{eq:util-diff} and \eqref{eq:rule-pair} hold within every exposure stratum, with $\Delta(\aH,\aL\mid
e)$, $\om_g(e)$ and the stratum-specific probabilities of \eqref{eq:cells} in place of the population
quantities. Both sides of \eqref{eq:rule-e} change with $e$. A patient who clears the drug quickly has low exposure at every dose. The higher dose moves that patient up the rising part of the exposure--response curve, so $\Delta(\cdot\mid e)$
is large, and adds little toxicity, so $\om_{\szo}(e)$ is small. A patient who clears the drug slowly is
already near the plateau at the lower dose and close to the toxic threshold, so $\Delta(\cdot\mid e)$ is small
and $\om_{\szo}(e)$ is large. If $L(\aobd)\le\varepsilon$, a
flat dose gives up less than the indifference margin and is the right kind of answer.

\paragraph{Decision step 3: Plateau or offset.} In a plateau nothing is gained by going higher. In an offset the higher dose is pharmacologically better and the loss comes from toxicity-driven dose modification. Better management of toxicity or keeping the patients at risk on the lower dose could recover it.

\paragraph{Two kinds of intermediate variable.} Exposure and toxicity are different kinds of intermediate
variable. Exposure lies on the pathway by which the dose acts, and the exposure stratum says how much drug the
patient is exposed to at each dose. Toxicity is an intercurrent event that triggers dose reduction,
interruption or discontinuation, and the toxicity stratum says which doses the patient can stay on. The
two are linked through \Athr, and the joint stratum is a point in the plane of two pre-treatment traits,
the exposure phenotype and the toxic threshold (Figure~\ref{fig:plane}). The toxicity strata are three
regions of that plane. They are a coarsening of the joint strata, not a separate construct.

The stratum $\szo$ contains the patients for whom the choice between two doses matters most for
tolerability, and Figure~\ref{fig:plane} shows that membership has two different origins. Patient P is
there because of pharmacokinetics. A dose adjusted for exposure, or for a covariate that predicts
clearance, would move P into $\szz$. Patient Q is there because of a low threshold, and no pharmacokinetic adjustment helps. Toxicity strata alone cannot separate the two, and they call for different dosing strategies, namely a flat lower dose or the higher dose with exposure-guided adjustment. With $K$ doses the same
reading applies to the patient's own MTD. The joint strata say whether it varies between patients because
of exposure or because of the threshold. When the higher dose is more effective but adds too much
toxicity there are thus two remedies, the lower dose for everyone, or the higher dose for most patients
and the lower one for patients of high phenotype. Decision step~2 evaluates the second, and the size of
$L(\aobd)$ says whether it is worth pursuing.

A decision based on the toxicity strata alone, without the phenotype, would be weaker in a specific way.
The toxicity stratum of a patient is never known, before or after treatment, so it can describe patients but a rule cannot assign doses by it. The exposure phenotype can be measured in every treated patient, and it
predicts the toxicity stratum through \eqref{eq:omega-e}. It is the link between the strata, which explain
the decision, and a rule that can be acted on.

\section{Estimation: details}\label{app:est}
This appendix adds remarks to Section~\ref{sec:est} and writes out the sampling algorithm.

\subsection{Remarks on the likelihood}\label{app:likremarks}
Three remarks on the likelihood \eqref{eq:lik} follow.

\emph{Ignorable assignment.} Under \Arand\ the assignment probabilities do not involve $\tht$, so
\eqref{eq:lik} is the full likelihood. The same holds when assignment depends on earlier patients' data,
as in outcome-adaptive designs\citep{rubin1978}.

\emph{Control functions.} The terms $\rST e_i$ and $\rSR e_i$ enter the two outcome models as regressors.
These are dose-normalised exposure residuals multiplied by a confounding correlation. Two-stage
residual-inclusion estimators use a similar statistical modeling trick\citep{rivers1988,terza2008}, but for us it arises naturally from the
joint distribution and is estimated in one step with the remaining parameters.

\emph{Confounding identification.} Substituting $S_i=\muS(A_i,X_i)+\sS e_i$, the toxicity index is
\[
h_{Ti}=\frac{1}{\sqrt{1-\rST^2}}\left\{\frac{\muS(A_i,X_i)-\muthr(X_i)}{\sthr}
+\Bigl(\frac{\sS}{\sthr}+\rST\Bigr)e_i\right\}.
\]
It has one slope for the variation of exposure \emph{between} arms, which is randomized, and another for
the variation \emph{within} an arm. The first gives the causal effect of exposure, $1/\sthr$, up to the
factor $\sqrt{1-\rST^2}$. The second gives $\sS/\sthr+\rST$ up to the same factor, the effect of exposure
plus the confounding. Given exposure, these are three quantities, with an intercept, for the three unknowns
$(\muthr,\sthr,\rST)$, so the randomized dose identifies the confounding correlation when at least two
doses are studied. The same argument applies to $\rSR$, with the additional requirement that the shape of
$h$ be supported by the spread of doses. In a small trial the between-arm slope rests on a few arm-level
contrasts and is imprecise, so $\rST$ and $\rSR$ are weakly determined, and the prior of Section~\ref{sec:prior}
matters.

\subsection{Remarks on the prior}\label{app:priorremarks}
Two of the choices in Table~\ref{tab:prior-par} deserve comment. First, the priors on $\beta_{R1}$ and $-\bRT$ have their mode at zero. The model therefore reduces to a flat exposure--response curve and to no effect of toxicity on response unless the data say otherwise. Second, the priors on the two correlations are centred at zero with standard deviation $1/3$. This
is a deliberate trade to achieve higher precision by allowing bias. With the correlations free, only the between-arm variation
informs the exposure effects, and a trial of this size estimates them poorly. With the correlations fixed
at zero, the within-arm variation is used in full, which is correct only if there is no confounding. The
prior sits between the two, and Section~\ref{sec:sim} reports what it costs and what it buys. The same
prior is used in every scenario of Section~\ref{sec:sim}. It is not centred on the data-generating values.

\subsection{Posterior sampling: the update steps}\label{app:mcmc}
Parameters are first mapped to the real line with logarithms for $\sS$, $\sthr$, $\beta_{R1}$, $\gamma$ and $-\bRT$ and the inverse hyperbolic tangent
for $\rST$ and $\rSR$. The prior densities are multiplied by the corresponding Jacobians.
The sampler of Section~\ref{sec:mcmc} then proceeds in the following steps.
\begin{enumerate}
\item \emph{Initialise.} Set the exposure parameters to their least-squares estimates from the regression
of $S_i$ on $\log A_i$ (and $X_i$), and the other parameters to fixed central values.
\item \emph{Exposure block} $(\alpha_0,\alpha_1,\alpha_X,\sS)$. Propose from a multivariate normal
distribution centred at the current value. A change in these parameters changes every $e_i$, so all three
factors of \eqref{eq:lik} are recomputed, and the proposal is accepted with the Metropolis probability.
\item \emph{Toxicity block} $(\muthr,\sthr,\rST)$. Propose in the same way. Only the factor
$\prod_i\Phi(\sg_{Ti}h_{Ti})$ and the block's prior change.
\item \emph{Response block} $(\beta_{R0},\beta_{R1},\beta_{RX},\gamma,s_{50},\bRT,\rSR)$. Propose in the same
way. Only the factor $\prod_i\Phi(\sg_{Ri}h_{Ri})$ and the block's prior change.
\item \emph{Adapt, during burn-in only.} The proposal covariance of each block is the running covariance of
that block's draws, multiplied by a scale that is raised or lowered every 50 iterations to bring the
acceptance rate towards $0.30$. After burn-in the proposal is frozen, so the retained draws come from a
fixed Markov kernel.
\item \emph{Retain.} Repeat steps 2--4. After burn-in keep every $l$th value, giving draws
$\tht^{(1)},\dots,\tht^{(M)}$.
\end{enumerate}
The algorithm needs only the univariate normal
distribution function. We chose not to use gradient-based samplers. The block structure above was chosen because it needs no software beyond base R and many trials can be fitted in parallel.

The steps are now written out in symbols, with the step numbers of the list above. Write $\tht=(\tht_S,\tht_T,\tht_R)$ for the three
blocks of parameters,
\[
\tht_S=(\alpha_0,\alpha_1,\alpha_X,\sS),\qquad
\tht_T=(\muthr,\sthr,\rST),\qquad
\tht_R=(\beta_{R0},\beta_{R1},\beta_{RX},\gamma,s_{50},\bRT,\rSR),
\]
where $\muthr$ stands for the intercept and the covariate coefficients of $\muthr(\cdot)$. The sampler works
with $\zeta=g(\tht)=(\zeta_S,\zeta_T,\zeta_R)$, where
\begin{align*}
\zeta_S&=(\alpha_0,\ \alpha_1,\ \alpha_X,\ \log\sS),\qquad
\zeta_T=(\muthr,\ \log\sthr,\ \operatorname{tanh}^{-1}(\rST)),\\
\zeta_R&=(\beta_{R0},\ \log\beta_{R1},\ \beta_{RX},\ \log\gamma,\ s_{50},\ \log(-\bRT),\ \operatorname{tanh}^{-1}(\rSR)).
\end{align*}
The likelihood \eqref{eq:lik} is a product of three factors, $L(\tht)=L^{S}(\tht_S)\,L^{T}(\tht_S,\tht_T)\,L^{R}(\tht_S,\tht_R)$, with
\begin{equation}\label{eq:likblocks}
L^{S}=\prod_{i=1}^{n}\frac{1}{\sS}\,\phi(e_i),\qquad
L^{T}=\prod_{i=1}^{n}\Phi(\sg_{Ti}h_{Ti}),\qquad
L^{R}=\prod_{i=1}^{n}\Phi(\sg_{Ri}h_{Ri}).
\end{equation}
The factors $L^{T}$ and $L^{R}$ depend on $\tht_S$ through the recovered phenotypes $e_i$. The prior of
Table~\ref{tab:prior-par} has independent components, so $p(\tht)=p_S(\tht_S)\,p_T(\tht_T)\,p_R(\tht_R)$. On
the transformed scale the prior density of block $b\in\{S,T,R\}$ is
$\tilde p_b(\zeta_b)=p_b\{g^{-1}(\zeta_b)\}\,J_b(\zeta_b)$, with Jacobians
\[
J_S=\sS,\qquad J_T=\sthr\,(1-\rST^2),\qquad J_R=\beta_{R1}\,\gamma\,(-\bRT)\,(1-\rSR^2).
\]
The target density is therefore
\begin{equation}\label{eq:target}
p(\zeta\mid\Dn)\ \propto\ \tilde p_S(\zeta_S)\,\tilde p_T(\zeta_T)\,\tilde p_R(\zeta_R)\;
L^{S}(\zeta_S)\,L^{T}(\zeta_S,\zeta_T)\,L^{R}(\zeta_S,\zeta_R),
\end{equation}
where each factor of \eqref{eq:likblocks} is evaluated at $\tht=g^{-1}(\zeta)$. The full conditional densities
of the three blocks follow from \eqref{eq:target},
\begin{equation}\label{eq:fullcond}
\begin{aligned}
p(\zeta_S\mid\zeta_T,\zeta_R,\Dn)&\propto\tilde p_S(\zeta_S)\,L^{S}(\zeta_S)\,L^{T}(\zeta_S,\zeta_T)\,L^{R}(\zeta_S,\zeta_R),\\
p(\zeta_T\mid\zeta_S,\zeta_R,\Dn)&\propto\tilde p_T(\zeta_T)\,L^{T}(\zeta_S,\zeta_T),\\
p(\zeta_R\mid\zeta_S,\zeta_T,\Dn)&\propto\tilde p_R(\zeta_R)\,L^{R}(\zeta_S,\zeta_R).
\end{aligned}
\end{equation}
Given the exposure parameters, the toxicity and response blocks are independent a posteriori.

\emph{One iteration (steps 2--4).} Let $\zeta=(\zeta_S,\zeta_T,\zeta_R)$ be the current value, $n_b$ the number of
parameters in block $b = S, T, R$, and $\lambda_b>0$ and $\Sigma_b$ the proposal scale and proposal covariance matrix
of that block. Iteration $\tau$ updates the three blocks in turn.
\begin{enumerate}[start=2]
\item \emph{Exposure block.} Draw $\zeta_S^{*}\sim N_{n_S}(\zeta_S,\lambda_S^2\Sigma_S)$. A change in these
parameters changes every $e_i$, so all three factors of \eqref{eq:likblocks} are recomputed. Set
$\zeta_S\leftarrow\zeta_S^{*}$ with probability $\min(1,\varrho_S)$, where
\begin{equation}\label{eq:accS}
\varrho_S=\frac{\tilde p_S(\zeta_S^{*})\,L^{S}(\zeta_S^{*})\,L^{T}(\zeta_S^{*},\zeta_T)\,L^{R}(\zeta_S^{*},\zeta_R)}
{\tilde p_S(\zeta_S)\,L^{S}(\zeta_S)\,L^{T}(\zeta_S,\zeta_T)\,L^{R}(\zeta_S,\zeta_R)} .
\end{equation}
\item \emph{Toxicity block.} Draw $\zeta_T^{*}\sim N_{n_T}(\zeta_T,\lambda_T^2\Sigma_T)$ and set
$\zeta_T\leftarrow\zeta_T^{*}$ with probability $\min(1,\varrho_T)$, where
\begin{equation}\label{eq:accT}
\varrho_T=\frac{\tilde p_T(\zeta_T^{*})\,L^{T}(\zeta_S,\zeta_T^{*})}{\tilde p_T(\zeta_T)\,L^{T}(\zeta_S,\zeta_T)} .
\end{equation}
\item \emph{Response block.} Draw $\zeta_R^{*}\sim N_{n_R}(\zeta_R,\lambda_R^2\Sigma_R)$ and set
$\zeta_R\leftarrow\zeta_R^{*}$ with probability $\min(1,\varrho_R)$, where
\begin{equation}\label{eq:accR}
\varrho_R=\frac{\tilde p_R(\zeta_R^{*})\,L^{R}(\zeta_S,\zeta_R^{*})}{\tilde p_R(\zeta_R)\,L^{R}(\zeta_S,\zeta_R)} .
\end{equation}
\end{enumerate}
Steps 3 and 4 use the value of $\zeta_S$ left by step 2. The proposals are symmetric, so each ratio is the
ratio of the full conditional density \eqref{eq:fullcond} at the proposed and current values, and each step
leaves \eqref{eq:target} invariant. The ratios are computed on the logarithmic scale with
\[
\log L^{S}=-n\log\sS-\tfrac12\sum_{i=1}^{n}e_i^2+\text{const},\quad
\log L^{T}=\sum_{i=1}^{n}\log\Phi(\sg_{Ti}h_{Ti}),\quad
\log L^{R}=\sum_{i=1}^{n}\log\Phi(\sg_{Ri}h_{Ri}).
\]

\emph{Adaptation (step 5).} The scales start at $\lambda_b=2.38/\sqrt{n_b}$ and each $\Sigma_b$ starts as a diagonal matrix. During the
burn-in of $\tau_0$ iterations the proposal is adapted. Let $\zeta_b^{(\tau)}$ be the value of block $b$ after
iteration $\tau$. Its running mean and covariance are updated by
\begin{equation}\label{eq:adapt}
\begin{aligned}
\bar\zeta_b^{(\tau)}&=\bar\zeta_b^{(\tau-1)}+\frac{\zeta_b^{(\tau)}-\bar\zeta_b^{(\tau-1)}}{\tau+1},\\
\Sigma_b^{(\tau)}&=\Sigma_b^{(\tau-1)}+\frac{\bigl(\zeta_b^{(\tau)}-\bar\zeta_b^{(\tau-1)}\bigr)\bigl(\zeta_b^{(\tau)}-\bar\zeta_b^{(\tau)}\bigr)^{\top}-\Sigma_b^{(\tau-1)}}{\tau+1}.
\end{aligned}
\end{equation}
Every 50 iterations the scale is moved towards an acceptance rate of $0.30$,
\begin{equation}\label{eq:scale}
\log\lambda_b\ \leftarrow\ \log\lambda_b+\bigl(f_b-0.30\bigr)\,\min\Bigl\{1,\ \frac{10}{\sqrt{\tau/50}}\Bigr\},
\end{equation}
where $f_b$ is the proportion of proposals for block $b$ accepted in the last 50 iterations. At the same
iterations, from $\tau=300$ on, the proposal covariance is reset to $\Sigma_b=\Sigma_b^{(\tau)}+10^{-6}I$.
After burn-in $\lambda_b$ and $\Sigma_b$ are frozen, so the retained draws come from a fixed Markov kernel.

\emph{Retained draws (step 6).} After burn-in every $l$th value is kept and transformed back, which gives the
posterior draws
\[
\tht^{(m)}=g^{-1}\bigl(\zeta^{(\tau_0+ml)}\bigr),\qquad m=1,\dots,M .
\]

\subsection{Uncertainty quantification: further remarks}\label{app:uqremarks}
The paragraphs below add to Section~\ref{sec:uq}.

\paragraph{Two probabilities.} The probabilities $p_k$ and $q_k(\varepsilon)$ differ when doses are close.

\paragraph{Decision Regret} A regret measure weights errors by their consequence. Choosing the neighbour of the best dose on a plateau costs little, and
choosing a dose on the falling part of the utility curve costs much. It is reported for every dose, so
that the consequences of overriding the rule, for instance on grounds outside the model, can be read off.

\paragraph{Whether one dose suits all patients.} The loss is a regret too, namely that of the best flat rule
against the best phenotype-specific rule.

\paragraph{Uncertainty about the phenotype rule.} For each phenotype, $q_k(\varepsilon\mid e)$ of
\eqref{eq:qke} is reported as a function of $e$, and the pairwise probabilities \eqref{eq:pairpost} at
selected percentiles of the phenotype. Regions of $e$ in which no dose reaches the cut-off are regions in
which the trial does not support a phenotype-specific recommendation.

With few exceptions, designs for dose finding and dose optimization are characterised by operating characteristics computed before the trial, such as the probability of correct selection
under stated scenarios, type~I error and power. These are properties of the procedure. They do not say how probable it is that the selected dose is the right one for the data in hand, and most designs report
no such statement. The exceptions known to us are the posterior mean utilities of U-BOIN\citep{zhou2019}
and the posterior probability that one of two doses has the higher utility\citep{dangelo2024}. The
quantities of Section~\ref{sec:uq} are our contribution to this landscape: 

(i)~a posterior distribution over which of $K$ doses is the OBD,
including the possibility that none is; (ii)~near-optimality probabilities tied to a clinically stated
margin; (iii)~regret on an interpretable scale; and (iv)~the posterior of the loss of a flat dose, which
turns the question ``is one dose enough?'' into a probability statement. Section~\ref{sec:sim} examines
them numerically: whether the probabilities are calibrated, whether the intervals cover, how they
change with the sample size, and what becomes of them when the fitted model is misspecified.

\section{Evaluation criteria: details}\label{app:crit}
This appendix supports Section~\ref{sec:crit}. It gives the principles on which the method is to be compared
with others, a qualitative comparison with published designs, and the answers to the criteria C1--C10 in
numbers.

\subsection{Principles for a fair comparison}\label{sec:fair}
The method is to be compared with its closest relatives. Published designs are usually evaluated against a
target defined in the same paper, which is natural when a new design is introduced but makes results hard
to compare across papers. The comparison is guided by the following principles.
\begin{enumerate}
\item \emph{One estimand for all methods.} In every scenario the truth is the OBD of
Definition~\ref{def:obd}, computed from the data-generating distribution of the potential outcomes with one
set of utilities, limits and margin. It does not depend on the method being assessed.
\item \emph{Data-generating mechanisms that are not ours.} Scenarios should be generated from the proposed
model and also from mechanisms that violate it: no exposure structure, a residual association between
toxicity and response, imperfect rank preservation, exposure measured with error, a direct effect of dose,
and the working models of the comparators themselves.
\item \emph{Stated information sets.} Methods differ in the data they use. Each comparison states this, and
includes scenarios in which exposure carries no extra information, where the joint model should gain
nothing and must not lose.
\item \emph{Comparators at their published defaults and also calibrated} to the scenario set, so that
differences are not due to tuning.
\item \emph{The comparators' own criteria as well as ours.} The method is also to be evaluated on the
measures each comparator was designed to control, such as global type~I error and generalised
power\citep{yang2024} or correct selection at two anchoring scenarios\citep{wang2025rose}.
\end{enumerate}
The simulation study of Section~\ref{sec:sim} implements principles 1 and 3 in full and principle 2 in
part, through two misspecified mechanisms (a residual association between toxicity and response, and a
mechanism with non-Gaussian traits and different link functions, Section~\ref{sec:misspec}). Its
arm-level reference is the analysis model of U-BOIN\citep{zhou2019}, to which the selection rule of this
paper is applied. Section~\ref{sec:umet} applies principle 4 to U-MET-m, at its published settings and
calibrated. Section~\ref{sec:lim} returns to
what remains to be done.

\subsection{Qualitative comparison}\label{app:qual} Table~\ref{tab:qual} sets the proposal beside representative published methods on five structural
features. Each of these methods was designed for a purpose that it serves well, in most cases simplicity
and transparency of in-trial decisions with very small cohorts. The table records what each provides, not
a ranking.

\begin{table}[!htbp]
\centering\footnotesize
\setlength{\tabcolsep}{3.5pt}\renewcommand{\arraystretch}{1.2}
\caption{Structural features of the proposal and of representative published methods. Data: $T$ toxicity,
$R$ response, $S$ exposure, $X$ baseline covariates, PD pharmacodynamic biomarker. ``n/a'' means not applicable
because exposure is not used.}\label{tab:qual}
\begin{tabularx}{\textwidth}{@{}L{2.7cm}L{1.35cm}L{2.6cm}L{1.9cm}YL{1.9cm}@{}}
\toprule
Method & Data & Toxicity--response dependence & Exposure--response confounding & Statement of uncertainty
about the selected dose & Stratum- or patient-level output\\
\midrule
BOIN-ET\citep{takeda2018} & $T,R$ & independent endpoints & n/a & design-stage operating characteristics & --\\
U-BOIN\citep{zhou2019} & $T,R$ & saturated, per dose & n/a & posterior mean utility & --\\
BOIN12\citep{lin2020boin12} & $T,R$ & through a scalar utility & n/a & rank of a working tail probability & --\\
EffTox\citep{thall2004} & $T,R$ & association parameter & n/a & posterior of the trade-off & --\\
PKBOIN-12\citep{sun2025} & $T,R,S$ & through a scalar utility & exposure used as a gate & as BOIN12 & --\\
DROID\citep{guo2023} & $T,R$, PD & separate margins & n/a & posterior criteria on the biomarker & dose range\\
MERIT\citep{yang2024} & $T,R$ & fixed for calibration & n/a & type~I error and power for the admissible set & --\\
ROSE\citep{wang2025rose} & $R$ & n/a & n/a & correct selection at two anchor scenarios & --\\
U-MET\citep{dangelo2024} & $T,R$ & through a scalar utility & n/a & posterior probability of higher
utility & --\\
Control-function estimators\citep{wang2025a} & one outcome, $S$ & n/a & addressed & estimate of the
dose--response curve & --\\
Complier-effect monitoring\citep{shen2015} & $T,R$, compliance & not examined here & n/a & posterior
probabilities of effects among compliers & compliers\\
Proposed & $T,R,S,X$ & through the exposure phenotype, plus a toxicity-to-response path & addressed, two
correlations & probabilities of optimality and near-optimality, regret, loss of a flat dose & principal strata, rule by phenotype\\
\bottomrule
\end{tabularx}
\end{table}

\subsection{Quantitative criteria}\label{app:quant}
Table~\ref{tab:crit} of Section~\ref{sec:crit} lists the criteria C1--C10. Criteria C1--C5 and C10 apply to every method and are those on which published designs report.
C6--C8 are specific to the questions this paper raises. A method that does not address them is not
penalised numerically but is recorded as not answering the question.

\subsection{Answers to the criteria C1--C10}\label{sec:c12}
The answers are for the proposed analysis with 40 patients per dose unless stated, and values in
parentheses are for the arm-level reference.
\begin{description}[leftmargin=0.7cm,style=nextline,itemsep=2pt]
\item[C1. Does it pick the right dose?] $\varepsilon$-tolerant correct selection rate is $98.0\%$ ($91.6\%$) in A, $81.4\%$
($83.9\%$) in B, $96.0\%$ ($87.7\%$) in C and $97.0\%$ ($90.4\%$) in E. Strict correct selection is $65.2\%$,
$81.4\%$, $75.4\%$ and $62.1\%$. It nearly always picks a near-optimal dose and does not reliably pick the
lower of two.
\item[C2. How costly are its errors?] Expected regret is $0.51$ ($0.41$) in A, $1.39$ ($1.18$) in B, $0.27$
($0.45$) in C and $0.41$ ($0.36$) in E. This is small against the indifference margin of $3$. Lower arm-level regret in some cases is a direct consequence of C1 and the much worse "no-dose-selected" rate of arm-level analysis when true admissible set is non-null (6-10\% vs our 0.4-1.7\% via our method in scenario A). Also, $\varepsilon$-optimality based OBD prevents choosing the more toxic drug, arm-level analyses do not.  
\item[C3. Does it select unacceptable doses?] No dose above the toxicity ceiling was selected in any
trial. A dose below the response floor was selected in at most $3.3\%$ of trials in A, B, C and E, and in
none in D ($5.9\%$).
\item[C4. Does it stop when it should?] It declares no dose in $100\%$ of trials in D ($94.1\%$), and in
at most $0.7\%$ of trials in the other scenarios ($0.5$ to $8.1\%$).
\item[C5. Are its estimates accurate?] The root mean squared error of $\theta(a_k)$ is $1.4$ to $5.5$
points ($2.6$ to $6.2$), with coverage of $92$ to $97\%$. The largest bias is $-2.1$ points at $a_3$ in B,
which we attribute to shrinkage of the response curve.
\item[C6. Is its stated confidence honest?] Our method is conservative. Doses given a probability near $0.6$ are
near-optimal in $87\%$ of cases, and the Brier score is $0.058$ ($0.110$).
\item[C7. Does it recover the causal exposure--response relation?] The utility of an unstudied dose
between $a_3$ and $a_4$, and of $a_3$ in a population with 35\% higher exposure, is predicted with bias of
at most $1.2$ points, root mean squared error of $2.7$ to $4.8$ and interval coverage of $93$ to $95\%$
(Appendix~\ref{app:sim}). Intervals for the response-curve parameters are wide and prior-dominated.
\item[C8. Does it serve patients who differ?] A flat dose is judged inadequate in $89.0\%$ of trials in A
and $3.0\%$ in B. The estimated phenotype rule recovers $5.7$ of a possible $6.8$ utility points in A, but
the loss itself is understated ($5.4$ against $6.8$).
\item[C9. Is it robust?] Under the two misspecified mechanisms (Section~\ref{sec:misspec}), $\varepsilon$-tolerant
correct selection is $97.0\%$ (E) and $96.9\%$ (F), and an inadequate flat dose is detected in $81.8\%$ and
$91.4\%$ of trials. In E the coverage of stratum-specific effects falls as low as $40\%$. In F the
intervals for the adequacy and the loss of a flat dose cover in $87$ to $88\%$ of trials. Violations of the
causal assumptions and other priors were not examined.
\item[C10. Is it efficient?] $\varepsilon$-Tolerant correct selection is already $94$ to $96\%$ with 30 patients per dose
in A, C and E, and rises by $2$ to $3$ points with 40. Detection of an inadequate flat dose rises from
$83.1\%$ to $89.0\%$ in A. Trials smaller than these were not studied.
\end{description}

\section{A trial with a baseline covariate: tumour burden}\label{sec:covex}
We now add a baseline covariate. A single data set shows how the estimands of tiers E1 and E2 are related
by averaging, and what the averaging does to the choice of dose.

\paragraph{Data and model.} The covariate $X$ is baseline tumour burden, the standardised logarithm of the
sum of target-lesion diameters, with $X\sim N(0,1)$ in the trial population. Data for 40 patients per dose
were generated from scenario A with two additions. Each standard deviation of tumour burden lowers the log
exposure by $0.30$ ($\alpha_X=-0.30$, with $\sS=0.40$ so that the total variability of exposure is that of
scenario A) and the response index by $0.20$ ($\beta_{RX}=-0.20$). The toxic threshold does not depend on
$X$. The fitted model has the covariate in all three equations, with $N(0,0.5^2)$ priors on its
coefficients in $\muS$ and $\muthr$ and a $N(0,1^2)$ prior on its coefficient in $m_R$. The data set was
chosen among the realisations with seeds 1 to 20 by the rule of Section~\ref{sec:example}. Four chains of
$200\,000$ iterations, long because one probability below lies close to the cut-off, gave a potential scale
reduction factor below $1.002$ for every parameter. The posterior means (95\% credible intervals) of the
three coefficients are $-0.34$ ($-0.41$ to $-0.27$) for exposure, $0.00$ ($-0.18$ to $0.21$) for the toxic
threshold and $-0.37$ ($-0.63$ to $-0.11$) for response.

\paragraph{From covariate-specific utilities to the flat dose.} For each posterior draw the utility
$\theta(a_k\mid x)$ is computed at the tumour burden of every patient and averaged with Bayesian-bootstrap
weights (Table~\ref{tab:cov}). For patients with a low tumour burden only $a_2$ qualifies, because their
probability of toxicity at $a_3$ is $0.41$ and exceeds the ceiling. For the median patient only $a_3$
qualifies, although both doses are near-optimal in truth. For patients with a high tumour burden no dose
reaches the cut-off, because their posterior mean probability of response at $a_3$ is $0.16$ and below the
floor, whereas the true value is $0.22$ and the true stratum OBD is $a_3$.

The average over the trial population hides these opposite pulls, and the rule selects $a_2$, which is the
true OBD. Averaged over a population with a higher tumour burden, $X\sim N(0.8,1)$, the same posterior
draws select $a_3$, the true OBD of that population, because the response probability of $a_2$ there is
below the floor (true value $0.16$). The target population therefore changes the selected dose with no change in the fitted model, which is why
Appendix~\ref{sec:robust} asks for it to be stated.

\begin{table}[!htbp]
\centering\footnotesize\setlength{\tabcolsep}{2.6pt}\renewcommand{\arraystretch}{1.12}
\caption{Example with baseline tumour burden. The entries are the posterior mean (true value) of the mean utility of each dose and the
near-optimality probability $q_k$. The rows are for patients at the 10th, 50th and 90th percentiles of
tumour burden (low, median, high), for the average over the trial population and for the average over a
population with a higher tumour burden. Selected: lowest dose with
$q_k\ge0.5$ (``--'' means none). The last two rows are analyses of the same data that do not use the
covariate, namely the proposed model without $X$ and the arm-level reference with the U-BOIN model.}\label{tab:cov}
\begin{tabular}{@{}lcccccccccc@{}}
\toprule
 & \multicolumn{4}{c}{Mean utility, posterior mean (true)} & \multicolumn{4}{c}{$q_k$} & & True OBD\\
\cmidrule(lr){2-5}\cmidrule(lr){6-9}
 & $a_1$ & $a_2$ & $a_3$ & $a_4$ & $a_1$ & $a_2$ & $a_3$ & $a_4$ & Sel. & (near-opt.)\\
\midrule
Low burden & 53.4 (53.3) & 65.5 (61.2) & 59.7 (53.3) & 38.4 (33.4) & 0.01 & 0.97 & 0.12 & 0.00 & $a_2$ & $a_2$ ($a_2$)\\
Median burden & 44.5 (46.6) & 50.4 (52.5) & 57.3 (54.9) & 40.1 (38.2) & 0.00 & 0.08 & 1.00 & 0.00 & $a_3$ & $a_2$ ($a_2$, $a_3$)\\
High burden & 41.5 (43.4) & 42.7 (45.7) & 47.5 (50.7) & 43.5 (44.0) & 0.00 & 0.00 & 0.20 & 0.41 & -- & $a_3$ ($a_3$)\\
\addlinespace
Trial population & 46.9 (47.6) & 53.8 (53.0) & 56.4 (53.3) & 40.2 (38.5) & 0.01 & 0.52 & 0.96 & 0.00 & $a_2$ & $a_2$ ($a_2$, $a_3$)\\
Higher-burden population & 43.3 (45.0) & 46.7 (48.8) & 51.2 (51.8) & 41.7 (41.4) & 0.00 & 0.00 & 0.94 & 0.03 & $a_3$ & $a_3$ ($a_3$)\\
\addlinespace
Without the covariate & 46.8 (47.6) & 53.5 (53.0) & 56.1 (53.3) & 40.2 (38.5) & 0.01 & 0.51 & 0.96 & 0.00 & $a_2$ & $a_2$ ($a_2$, $a_3$)\\
Arm-level (U-BOIN) & 46.1 (47.6) & 56.8 (53.0) & 56.3 (53.3) & 38.7 (38.5) & 0.01 & 0.67 & 0.64 & 0.00 & $a_2$ & $a_2$ ($a_2$, $a_3$)\\
\bottomrule
\end{tabular}
\end{table}

\paragraph{Without the covariate.} The model without $X$ selects the same dose, with a near-optimality
probability for $a_2$ of $0.51$ against $0.52$ (Table~\ref{tab:cov}). Both lie close to the cut-off of
$0.5$, so the choice between the two near-optimal doses is not firmly settled by these data. What changes
is the reading of the exposure--response relation. The correlation $\rSR$ has posterior mean $0.18$
($-0.06$ to $0.39$) without the covariate and $0.00$ ($-0.22$ to $0.23$) with it, where the true values are
$0.12$ and $0$. If we leave tumour burden out, it appears as the confounding that $\rSR$ represents, but it
is adjusted for as a baseline variable when it is measured.

\paragraph{The model-free anchor.} The arm-level reference uses neither the covariate nor exposure
(last row of Table~\ref{tab:cov}). Its utility estimates are within $1.5$ points of the model-based
averages at $a_1$, $a_3$ and $a_4$ and $3.0$ points higher at $a_2$, where $12$ of $40$ patients
responded. It also selects $a_2$ without separating $a_2$ from $a_3$, so the flat-dose conclusion is the
same with and without the model.

\paragraph{Dosing by tumour burden.} Unlike the exposure phenotype, tumour burden is known before the first
dose. Let $V_X=\E\{\max_{a\in\Aadm(X)}\theta(a\mid X)\}$ be the value of giving each patient the best
admissible dose for their tumour burden. The posterior mean of the loss of the flat dose against this rule,
$V_X-\theta(\hat a)$, is $4.2$ utility points ($0.0$ to $9.8$), and the posterior probability that it
exceeds $\varepsilon$ is $0.65$. The true value is $2.3$, so with one covariate and 160 patients this loss
is imprecisely estimated and here overstated.

\section{Additional simulation results}\label{app:sim}
Tables~\ref{tab:est}--\ref{tab:c7} give further results of the study of Section~\ref{sec:sim}, each from
1000 trials per cell.

\paragraph{Estimation of the mean utility, and regret.} With 40 patients per dose the arm-level estimates have a bias of at most $0.6$ points in scenarios A to E and a root mean squared error of $2.6$ to $6.2$ points, against a shrinkage bias of up to $2.1$ points and a root mean squared error of $1.4$ to $5.5$ points for the model-based estimates. The expected regret of Section~\ref{sec:simsel} is not zero for a perfect procedure in scenarios A and E, because the OBD is the lower of two
near-optimal doses and not the utility maximiser.

\begin{table}[ht]
\centering\footnotesize\setlength{\tabcolsep}{5pt}\renewcommand{\arraystretch}{1.08}
\caption{Estimation of the mean utility $\theta(a_k)$, 40 patients per dose: bias and root mean squared
error (RMSE) of the posterior mean, and coverage (\%) and mean width of the 95\% credible interval, each
for $a_1,a_2,a_3,a_4$. Arm-level (U-BOIN): the reference analysis with the U-BOIN model.}\label{tab:est}
\begin{tabular}{@{}llllll@{}}
\toprule
 & Analysis & Bias & RMSE & Coverage & Width\\
\midrule
A & Proposed & 1.1, 0.0, $-$1.0, 0.3 & 2.5, 2.4, 3.5, 5.0 & 95, 97, 94, 94 & 9.6, 10.0, 13.2, 19.0\\
 & Arm-level (U-BOIN) & 0.1, $-$0.3, $-$0.1, 0.1 & 3.0, 4.1, 5.3, 6.2 & 95, 94, 95, 93 & 11.6, 15.7, 20.7, 22.7\\
 & $\rST=\rSR=0$ & 1.1, 0.1, $-$1.0, 0.2 & 2.4, 2.3, 3.5, 4.6 & 95, 96, 93, 94 & 8.9, 9.4, 12.9, 17.6\\
B & Proposed & 1.2, 0.5, $-$2.1, 1.0 & 2.6, 2.7, 4.4, 5.5 & 95, 96, 92, 94 & 9.7, 11.1, 15.9, 21.0\\
 & Arm-level (U-BOIN) & 0.1, $-$0.1, $-$0.3, 0.3 & 2.8, 3.7, 5.3, 6.1 & 94, 95, 95, 94 & 10.7, 14.6, 20.6, 23.0\\
C & Proposed & 0.7, $-$0.1, $-$0.6, 0.3 & 2.4, 2.4, 3.3, 4.6 & 96, 97, 94, 94 & 9.7, 10.0, 12.4, 17.7\\
 & Arm-level (U-BOIN) & $-$0.1, $-$0.3, 0.2, $-$0.1 & 3.1, 4.2, 5.0, 5.7 & 95, 94, 94, 93 & 12.1, 15.7, 19.6, 21.0\\
 & $\rST=\rSR=0$ & $-$1.5, $-$1.2, 0.5, 2.4 & 2.3, 2.6, 3.3, 5.1 & 91, 92, 96, 91 & 7.8, 9.2, 12.8, 17.4\\
D & Proposed & $-$0.3, $-$0.3, 0.2, 1.3 & 1.4, 1.6, 2.3, 3.6 & 96, 95, 95, 94 & 6.3, 6.9, 9.5, 13.6\\
 & Arm-level (U-BOIN) & 0.1, 0.2, 0.3, 0.6 & 2.6, 3.1, 3.9, 4.2 & 95, 93, 94, 94 & 10.2, 11.9, 15.7, 16.2\\
E & Proposed & 1.1, $-$0.1, $-$1.2, 1.0 & 2.6, 2.3, 3.3, 4.6 & 94, 96, 94, 96 & 9.5, 9.7, 12.6, 18.1\\
 & Arm-level (U-BOIN) & 0.1, $-$0.2, 0.1, 0.1 & 3.1, 4.1, 5.1, 5.7 & 94, 94, 95, 93 & 11.6, 15.2, 19.5, 21.3\\
\bottomrule
\end{tabular}
\end{table}

\begin{table}[ht]
\centering\footnotesize\setlength{\tabcolsep}{6pt}\renewcommand{\arraystretch}{1.08}
\caption{Recovery of the model parameters, 40 patients per dose: true value, bias of the posterior mean,
and coverage (\%) and mean width of the 95\% credible interval. Coverage near 100\% with a wide interval
marks a parameter whose posterior is dominated by the prior.}\label{tab:par}
\begin{tabular}{@{}lrrrrrrrr@{}}
\toprule
 & \multicolumn{4}{c}{Scenario A} & \multicolumn{4}{c}{Scenario C}\\
\cmidrule(lr){2-5}\cmidrule(l){6-9}
Parameter & True & Bias & Cov. & Width & True & Bias & Cov. & Width\\
\midrule
$\alpha_0$ & 0.00 & 0.00 & 94 & 0.25 & 0.00 & 0.00 & 95 & 0.25\\
$\alpha_1$ & 1.00 & 0.00 & 94 & 0.19 & 1.00 & 0.00 & 96 & 0.19\\
$\sS$ & 0.50 & 0.00 & 95 & 0.11 & 0.50 & 0.00 & 95 & 0.11\\
$\muthr$ & 1.90 & 0.02 & 95 & 0.35 & 1.90 & 0.01 & 96 & 0.35\\
$\sthr$ & 0.45 & 0.02 & 94 & 0.33 & 0.45 & 0.01 & 96 & 0.35\\
$\rST$ & 0.00 & 0.02 & 98 & 0.65 & 0.30 & $-$0.07 & 96 & 0.63\\
$\beta_{R0}$ & $-$1.40 & $-$0.05 & 100 & 1.41 & $-$1.40 & $-$0.12 & 100 & 1.59\\
$\beta_{R1}$ & 1.60 & 0.17 & 99 & 2.18 & 1.60 & 0.25 & 99 & 2.28\\
$\gamma$ & 3.00 & $-$0.12 & 100 & 5.10 & 3.00 & $-$0.11 & 100 & 5.06\\
$s_{50}$ & 0.90 & 0.05 & 100 & 1.40 & 0.90 & 0.04 & 99 & 1.37\\
$\bRT$ & $-$0.70 & 0.00 & 97 & 1.16 & $-$0.70 & 0.02 & 98 & 1.12\\
$\rSR$ & 0.00 & 0.00 & 96 & 0.45 & 0.40 & $-$0.05 & 94 & 0.42\\
\bottomrule
\end{tabular}
\end{table}

\begin{table}[ht]
\centering\footnotesize\setlength{\tabcolsep}{5pt}\renewcommand{\arraystretch}{1.08}
\caption{Principal causal effects on response in the toxicity strata $\szz$, $\szo$, $\soo$ for adjacent
doses, 40 patients per dose: true stratum proportions, true effects, bias of the posterior mean and
coverage (\%) of the 95\% credible interval. In scenario E the fitted model assumes \Api\ and the data
violate it.}\label{tab:pce}
\begin{tabular}{@{}llllll@{}}
\toprule
 & Pair & True $\om_g$ & True $\Delta_g$ & Bias & Coverage\\
\midrule
A & $a_1\to a_2$ & 0.96, 0.03, 0.00 & 0.11, $-$0.03, 0.11 & $-$0.02, $-$0.01, $-$0.01 & 95, 97, 96\\
 & $a_2\to a_3$ & 0.78, 0.19, 0.04 & 0.19, $-$0.10, 0.07 & $-$0.03, 0.01, 0.01 & 90, 96, 99\\
 & $a_3\to a_4$ & 0.39, 0.38, 0.22 & 0.18, $-$0.17, 0.03 & $-$0.01, 0.03, 0.02 & 96, 95, 100\\
C & $a_1\to a_2$ & 0.94, 0.05, 0.01 & 0.12, $-$0.03, 0.17 & $-$0.01, $-$0.02, $-$0.02 & 96, 98, 97\\
 & $a_2\to a_3$ & 0.75, 0.19, 0.06 & 0.18, $-$0.10, 0.09 & $-$0.02, 0.02, 0.02 & 93, 96, 99\\
 & $a_3\to a_4$ & 0.41, 0.34, 0.25 & 0.15, $-$0.18, 0.03 & 0.00, 0.05, 0.03 & 98, 94, 99\\
E & $a_1\to a_2$ & 0.96, 0.03, 0.00 & 0.11, $-$0.04, 0.18 & $-$0.02, 0.06, $-$0.09 & 92, 87, 40\\
 & $a_2\to a_3$ & 0.78, 0.19, 0.04 & 0.19, $-$0.11, 0.10 & $-$0.05, 0.09, $-$0.04 & 80, 74, 90\\
 & $a_3\to a_4$ & 0.39, 0.38, 0.22 & 0.17, $-$0.18, 0.04 & $-$0.05, 0.13, 0.00 & 88, 64, 100\\
\bottomrule
\end{tabular}
\end{table}

\begin{table}[ht]
\centering\footnotesize\setlength{\tabcolsep}{5pt}\renewcommand{\arraystretch}{1.08}
\caption{Criterion C7: prediction of the mean utility of a dose that was not studied (dose $6$, between
$a_3$ and $a_4$) and of $a_3$ in a population whose exposure is 35\% higher. True value, bias and root mean
squared error of the posterior mean, and coverage (\%) of the 95\% credible interval.}\label{tab:c7}
\begin{tabular}{@{}lccccccccc@{}}
\toprule
 & & \multicolumn{4}{c}{Unstudied dose} & \multicolumn{4}{c}{Shifted pharmacokinetics}\\
\cmidrule(lr){3-6}\cmidrule(l){7-10}
 & $n$ & True & Bias & RMSE & Cov. & True & Bias & RMSE & Cov.\\
\midrule
A & 30 & 45.8 & $-$0.4 & 4.9 & 94 & 48.2 & $-$0.6 & 4.6 & 94\\
 & 40 & 45.8 & $-$0.5 & 4.3 & 93 & 48.2 & $-$0.7 & 4.0 & 93\\
B & 30 & 49.2 & $-$0.7 & 5.4 & 94 & 53.0 & $-$1.2 & 5.3 & 93\\
 & 40 & 49.2 & $-$0.6 & 4.8 & 93 & 53.0 & $-$1.2 & 4.7 & 93\\
C & 30 & 45.5 & $-$0.1 & 4.3 & 95 & 47.7 & $-$0.3 & 4.1 & 95\\
 & 40 & 45.5 & $-$0.3 & 4.0 & 93 & 47.7 & $-$0.4 & 3.8 & 93\\
D & 30 & 27.7 & 1.1 & 3.5 & 94 & 30.4 & 0.9 & 3.3 & 93\\
 & 40 & 27.7 & 0.8 & 3.0 & 94 & 30.4 & 0.6 & 2.7 & 94\\
E & 30 & 45.4 & $-$0.1 & 4.3 & 96 & 47.8 & $-$0.5 & 4.1 & 96\\
 & 40 & 45.4 & $-$0.3 & 3.9 & 95 & 47.8 & $-$0.6 & 3.7 & 95\\
\bottomrule
\end{tabular}
\end{table}

\section{Comparison with U-MET-m: details}\label{app:umet}
This appendix supports Section~\ref{sec:umet}. It gives the rules of U-MET and U-MET-m as they were
implemented, the consequence of the working likelihood, the assumptions of the two methods side by side,
the design of the comparison and the results that are not shown in the main text.

\subsection{U-MET, U-MET-m and their implementation}\label{app:um-method}
U-MET compares two randomized doses on a utility that combines toxicity and response\citep{dangelo2024}.
It has three decisions. With $P_{hl}$ of \eqref{eq:Phl} it selects the higher dose if $P_{hl}>C_1$, selects
the lower dose if $P_{hl}<C_2$ and otherwise reports ``consider the high dose''. The published values are
$C_1=1-\alpha_1=0.80$ and $C_2=1-\alpha_2=0.66$. U-MET has no screen for unacceptable doses. Its authors
state that the design ``assumes that the doses being compared are safe and efficacious'' and name a
screening step as future work\citep{dangelo2024}. U-MET also has a frequentist form, which selects the
higher dose when the lower limit of a one-sided normal confidence interval for the difference in mean
utility is above zero. That interval is built from the same binomial variance of the quasi-events.

U-MET-m extends the method to more than two doses and to more than two endpoints\citep{dangelo2025}. It adds
the screen with the cut-offs $c_T$ and $c_E$ and the sequential rule of Section~\ref{sec:umet}, which has no
``consider'' decision. It is run in the published simulations with $C_1=0.80$ and with $C_1=0.66$. In the
terms of U-MET the first value sends a ``consider'' result to the lower dose and the second sends it to the
higher dose. A margin can replace the zero in \eqref{eq:Phl}.

Four points of the implementation are our reading of the published description. The most desirable dose is
taken to be the admissible dose with the highest posterior mean utility. The two probabilities of the
screen use uniform Beta priors. The limits are those of this paper, $\maxT=0.33$ and $\minR=0.20$, in place
of the $0.35$ and $0.22$ of the published simulations. No dose is selected when none is admissible.

\subsection{The working likelihood of U-MET-m}\label{app:um-quasi}
The binomial working likelihood has a consequence that explains much of Section~\ref{sec:umet}. The score
of a patient, $s_i=u_{T_iR_i}/100$, lies between 0 and 1 and has mean $\theta/100$. Its variance satisfies
\[
\Var(s_i)=\E(s_i^2)-(\theta/100)^2\ \le\ (\theta/100)(1-\theta/100),
\]
with equality only when every score is 0 or 1. The binomial likelihood uses the right-hand side. With
utilities of 40 and 60 most scores are $0.4$ or 1, so the true variance is much smaller.
Table~\ref{tab:um-quasi} gives both standard deviations. In scenario G the working value is $1.2$ to $1.9$
times the true one, and the posterior \eqref{eq:umetpost} of a dose with 40 patients is as wide as a
correctly specified posterior from 11 to 26 patients. The probability $P_{hl}$ is pulled towards one half,
a cut-off of $0.80$ is seldom reached and the lower dose is selected.

\begin{table}[!htbp]
\centering\small
\caption{Standard deviation of the utility score of one patient at doses $a_1$ to $a_4$: true value,
value implied by the binomial working likelihood, their ratio, and the number of patients for which a
correctly specified posterior would be as wide as that of U-MET-m with 40 patients.}\label{tab:um-quasi}
\begin{tabular}{@{}lcccc@{}}
\toprule
Scenario & True & Working likelihood & Ratio & Equivalent patients\\
\midrule
A & 0.20, 0.26, 0.35, 0.38 & 0.50, 0.50, 0.50, 0.49 & 2.56, 1.89, 1.43, 1.27 & 6, 11, 20, 25\\
G & 0.26, 0.32, 0.38, 0.39 & 0.50, 0.49, 0.50, 0.48 & 1.92, 1.53, 1.29, 1.23 & 11, 17, 24, 26\\
\bottomrule
\end{tabular}
\end{table}

\subsection{Assumptions compared}\label{app:um-assump}
Table~\ref{tab:um-assump} sets the assumptions side by side. U-MET-m assumes far less. Its conclusions
about the flat dose do not depend on any assumption about exposure, and it needs no pharmacokinetic data.
The proposed analysis buys precision and statements about patients who differ with five further
assumptions.

\begin{table}[!htbp]
\centering\small\renewcommand{\arraystretch}{1.12}
\caption{Assumptions of U-MET-m and of the proposed analysis.}\label{tab:um-assump}
\begin{tabularx}{\textwidth}{@{}L{3.9cm}L{3.3cm}L{3.6cm}Y@{}}
\toprule
Assumption & U-MET-m & Proposed analysis & What it buys\\
\midrule
\Acons, \Arand & needed & needed & the difference between arms is the effect of the dose\\
Doses compared are safe and efficacious & assumed in U-MET. Screened in U-MET-m & not assumed. Screened & a comparison on utility alone\\
Independent arms, no model across doses & assumed & not assumed & nothing to misspecify across doses\\
Binomial working likelihood for the utility & assumed & not used & a closed-form posterior. It overstates the spread\\
\Arank & not used & needed & a phenotype for every patient from one exposure\\
\Athr, \Aexr & not used & needed & doses linked through exposure. Borrowing between arms\\
\Acop & not used & needed & closed forms. Examined in scenario F\\
\Api & not used & needed for effects in toxicity strata only & the reading of a plateau or an offset. Examined in scenario E\\
\Amono & not used & implied by the model & toxicity strata\\
Elicited utilities & needed & needed, the same & the trade-off between toxicity and response\\
Constants set by the user & $\maxT$, $\minR$, $c_T$, $c_E$, $C_1$ & $\maxT$, $\minR$, $\varepsilon$, $c$ & the decision\\
\bottomrule
\end{tabularx}
\end{table}

\subsection{Design of the comparison and motivation of scenario G}\label{app:um-design}
The comparison follows the principles of Appendix~\ref{sec:fair}.
\begin{enumerate}
\item \emph{One estimand.} The truth is the OBD of Definition~\ref{def:obd} with the utilities, limits and
margin of Section~\ref{sec:simdesign}. It is computed from the data-generating mechanism and does not
depend on either method.
\item \emph{The same trials.} Every method analyses the same 1000 simulated trials in each cell. The data
of each trial are generated again from the seed of that trial.
\item \emph{Seven scenarios and two sample sizes.} Scenarios A to F are those of Table~\ref{tab:scen} and
were fixed before U-MET-m was considered. Scenario G is new.
\item \emph{U-MET-m at its published settings and also calibrated.} The published settings are $C_1=0.80$
and $C_1=0.66$ with no margin. They are the two cut-offs of U-MET, where they are chosen by convention
($\alpha_1=0.20$ and $\alpha_2=0.34$) and not by calibration. The calibrated version takes the cut-off and
the margin that give the highest percentage of near-optimal selections, averaged over all 14 cells, on a
grid of ten cut-offs from $0.50$ to $0.95$ and two margins (0 and 3 utility points). The result is
$C_1=0.50$ with no margin. With this cut-off the sequential test almost never stops below $d^{*}$, so the
calibrated rule nearly always returns the admissible dose with the highest posterior mean utility.
\item \emph{The same measures.} These are the criteria C1 to C5 of Table~\ref{tab:crit} with three
additions. Under-dosing is the selection of a dose below every near-optimal dose, over-dosing is the
selection of a dose above every near-optimal dose, and the last two columns of Table~\ref{tab:um-sel} are
the true response and toxicity probabilities of the selected dose.
\end{enumerate}

Scenario G is motivated by oral kinase inhibitors such as pazopanib. In an analysis of pazopanib in renal
cell carcinoma a steady-state trough concentration above a threshold was associated with better efficacy,
with no appreciable further benefit above the threshold, while some adverse events increased over the whole
range of concentrations. The authors concluded that the efficacy threshold overlaps with concentrations at
which toxicity occurs and that monitoring the concentration may optimize exposure\citep{suttle2014}. A
randomized comparison of doses with similar response rates and more toxicity at the higher dose is also
what U-MET was designed for. An example is the trial of trastuzumab deruxtecan at 5.4 and 6.4~mg/kg, with
response rates of 49.0\% and 56.0\% and drug-related interstitial lung disease in 12.9\% and 28.0\% of
patients\citep{goto2023}. In scenario G the response curve rises from 10\% to 90\% of its range over a
2.4-fold range of exposure. The best dose is $a_3$ for a patient at the 10th percentile of the phenotype
(fast clearance), $a_2$ at the median and $a_1$ at the 90th percentile, and dosing by exposure phenotype
would gain $9.0$ utility points over the OBD.

\subsection{Further results in scenario G}\label{app:um-more}
\paragraph{Paired comparison.} The analyses can be compared trial by trial, because the trials are the
same (Table~\ref{tab:um-pair}). With 40 patients per dose the proposed analysis is right and the calibrated
U-MET-m wrong in $23.7\%$ of trials, and the reverse holds in $11.3\%$.

\begin{table}[!htbp]
\centering\small
\caption{Scenario G: paired comparison of the proposed analysis with U-MET-m on the same trials (\% of 1000
trials in which each selects the OBD).}\label{tab:um-pair}
\begin{tabular}{@{}llcccc@{}}
\toprule
$n$ & U-MET-m & Both right & Only proposed right & Only U-MET-m right & Both wrong\\
\midrule
30 & $C_1=0.80$ & 31.1 & 46.4 & 2.9 & 19.6\\
 & $C_1=0.66$ & 48.0 & 29.5 & 8.2 & 14.3\\
 & calibrated & 50.6 & 26.9 & 13.1 & 9.4\\
\addlinespace
40 & $C_1=0.80$ & 40.5 & 42.5 & 2.4 & 14.6\\
 & $C_1=0.66$ & 57.9 & 25.1 & 6.4 & 10.6\\
 & calibrated & 59.3 & 23.7 & 11.3 & 5.7\\
\bottomrule
\end{tabular}
\end{table}

\paragraph{U-MET as published, with three decisions for two doses.} Table~\ref{tab:um-consider} applies
the two-dose rule of U-MET to each pair of adjacent doses in scenario G, with no screen. The dose $a_2$ is
truly $7.3$ utility points better than $a_1$. With 40 patients per dose U-MET selects $a_2$ in $39.0\%$ of
trials, selects $a_1$ in $35.0\%$ and gives no firm decision in $26.0\%$. With 30 patients the figures are
$29.4\%$, $42.6\%$ and $28.0\%$. The proposed analysis selects $a_2$ in $83.0\%$ and $77.5\%$ of the same
trials (Table~\ref{tab:um-sel}). The other two pairs are easy, since the lower dose is truly better and
U-MET selects it in $86$ to $99\%$ of trials. The same pattern holds in scenarios A, C, E and F, where
$a_2$ is $4.9$ to $5.6$ points better than $a_1$ and U-MET selects it in $16$ to $24\%$ of trials. The
authors report the same difficulty with the middle decision in their own simulations\citep{dangelo2024}.

\begin{table}[!htbp]
\centering\small
\caption{Scenario G: the two-dose rule of U-MET on adjacent doses (\% of 1000 trials). Difference: true
mean utility of the higher dose minus that of the lower. Low: $P_{hl}<0.66$. Consider:
$0.66\le P_{hl}\le 0.80$. High: $P_{hl}>0.80$.}\label{tab:um-consider}
\begin{tabular}{@{}llrrrrr@{}}
\toprule
$n$ & Pair & Difference & Mean $P_{hl}$ & Low & Consider & High\\
\midrule
30 & $a_1$ and $a_2$ & $7.3$ & 0.680 & 42.6 & 28.0 & 29.4\\
 & $a_2$ and $a_3$ & $-5.0$ & 0.385 & 85.8 & 9.6 & 4.6\\
 & $a_3$ and $a_4$ & $-18.5$ & 0.131 & 99.1 & 0.9 & 0.0\\
\addlinespace
40 & $a_1$ and $a_2$ & $7.3$ & 0.716 & 35.0 & 26.0 & 39.0\\
 & $a_2$ and $a_3$ & $-5.0$ & 0.350 & 90.3 & 6.4 & 3.3\\
 & $a_3$ and $a_4$ & $-18.5$ & 0.093 & 99.4 & 0.6 & 0.0\\
\bottomrule
\end{tabular}
\end{table}

\paragraph{What only the proposed analysis reports.} U-MET-m selects one dose for all patients and has no
statement on whether one dose is enough. Table~\ref{tab:um-strata} gives the corresponding results of the
proposed analysis in scenario G. A flat dose is judged inadequate in $99.1\%$ of trials with 40 patients
per dose, which is correct. The estimated rule by exposure phenotype gains $9.2$ utility points over the
selected flat dose. Two weaknesses seen in Section~\ref{sec:simuq} show here as well. The loss of a flat
dose is understated ($7.5$ against $10.2$ points, with coverage of $82.8\%$), and the rule is right in only
$55\%$ of trials at the 10th percentile of the phenotype.

\begin{table}[!htbp]
\centering\footnotesize\setlength{\tabcolsep}{4pt}
\caption{Scenario G: is one dose enough? Proposed analysis, trials that selected a flat dose. Adequacy
$G_\varepsilon$ and loss $L$ of the selected dose: posterior mean, true value and coverage of the 95\%
interval (\%). Inadequate: trials with $\Pr\{L(\hat a)>\varepsilon\mid\Dn\}\ge0.5$ (\%). Rule correct: trials
in which the estimated rule equals the true best dose at the 10th, 50th and 90th percentiles of the
phenotype (\%). Gain: true utility of the rule minus that of the flat dose. Toxicity: under the flat dose and
under the rule.}\label{tab:um-strata}
\begin{tabular}{@{}lcccccccccc@{}}
\toprule
 & \multicolumn{3}{c}{$G_\varepsilon(\hat a)$} & \multicolumn{3}{c}{$L(\hat a)$} & & & & \\
\cmidrule(lr){2-4}\cmidrule(lr){5-7}
$n$ & Post. & True & Cov. & Post. & True & Cov. & Inadequate & Rule correct & Gain & Toxicity\\
\midrule
30 & 0.44 & 0.40 & 98.4 & 7.3 & 10.6 & 83.9 & 97.2 & 52, 78, 91 & 9.3 & 0.06 $\to$ 0.05\\
40 & 0.44 & 0.41 & 96.8 & 7.5 & 10.2 & 82.8 & 99.1 & 55, 82, 94 & 9.2 & 0.06 $\to$ 0.05\\
\bottomrule
\end{tabular}
\end{table}

\subsection{The synthetic trial of Section~\ref{sec:example} analysed by U-MET-m}\label{app:um-example}
Table~\ref{tab:um-example} applies U-MET-m to the synthetic trial of Section~\ref{sec:example}, in which
the true OBD is $a_2$ and $a_3$ is also near-optimal. U-MET-m drops $a_1$ as futile and $a_4$ as toxic. The
most desirable dose is $a_3$, and the probability that it is better than $a_2$ is $0.687$. U-MET-m
therefore selects $a_2$ at $C_1=0.80$ and $a_3$ at $C_1=0.66$. The proposed analysis and the arm-level
reference both select $a_3$. The 95\% interval for the utility of $a_3$ is 41.2 to 70.7 under U-MET-m, 45.8
to 66.9 under the arm-level reference and 47.8 to 62.4 under the proposed analysis.

\begin{table}[!htbp]
\centering\small
\caption{U-MET-m on the synthetic trial of Section~\ref{sec:example}. Quasi-events $x_k$, posterior mean
(95\% interval) of the utility, probabilities used to drop a dose, and the probability $P_{3l}$ that $a_3$
has a higher utility than the lower dose $a_l$.}\label{tab:um-example}
\begin{tabular}{@{}lccccccccc@{}}
\toprule
Dose & $n_k$ & Tox. & Resp. & $x_k$ & Utility & $\Pr(\text{toxic})$ & $\Pr(\text{futile})$ & Admissible & $P_{3l}$\\
\midrule
$a_1$ & 40 & 0 & 3 & 17.8 & 44.8 (30.2, 59.8) & 0.000 & 0.976 & no & 0.855\\
$a_2$ & 40 & 1 & 8 & 20.4 & 51.0 (36.0, 65.8) & 0.000 & 0.438 & yes & 0.687\\
$a_3$ & 40 & 6 & 15 & 22.6 & 56.2 (41.2, 70.7) & 0.007 & 0.004 & yes & --\\
$a_4$ & 40 & 25 & 16 & 15.6 & 39.5 (25.5, 54.5) & 1.000 & 0.001 & no & --\\
\bottomrule
\end{tabular}
\end{table}

\subsection{The comparison in the criteria C1--C10}\label{app:um-crit}
Table~\ref{tab:um-link} places the comparison in the criteria of Table~\ref{tab:crit}.

\begin{table}[!htbp]
\centering\small\renewcommand{\arraystretch}{1.12}
\caption{The comparison with U-MET-m in the criteria C1--C10. Figures are for 40 patients per dose.
For U-MET-m the three values are for $C_1=0.80$, $C_1=0.66$ and the calibrated version.}\label{tab:um-link}
\begin{tabularx}{\textwidth}{@{}L{3.6cm}L{4.0cm}Y@{}}
\toprule
Criterion & Quantity & Result\\
\midrule
C1. Right dose & strict correct selection, scenario G & proposed 83.0\%. U-MET-m 42.9\%, 64.3\%, 70.6\%\\
C2. Cost of errors & expected regret, scenario G & proposed 1.23. U-MET-m 4.08, 2.42, 1.68\\
C3. Unacceptable doses & unacceptable dose selected, scenario A & proposed 1.4\%. U-MET-m 42.3\%, 22.3\%, 6.2\%\\
C4. Stops when it should & no dose selected, scenario D & proposed 100\%. U-MET-m 27.2\% in every version\\
C5. Accuracy of estimates & width of the 95\% interval for $\theta(a_k)$, scenario G & proposed 11.4 to 18.8. U-MET-m 28.6 to 29.5, with coverage above 98\%\\
C6. Honest confidence & calibration of $P_{hl}$ & not scored. The intervals of U-MET-m are too wide\\
C7. Exposure--response & prediction outside the design & U-MET-m has no counterpart\\
C8. Patients who differ & flat dose judged inadequate, scenario G & proposed 99.1\%. U-MET-m has no counterpart\\
C9. Robustness & tolerant correct selection, scenarios E and F & proposed 97.0\% and 96.9\%. Calibrated U-MET-m 93.8\% and 96.1\%\\
C10. Efficiency & 30 against 40 patients per dose, scenario G & proposed with 30 patients 77.5\%. Best U-MET-m with 40 patients 71.0\%\\
\bottomrule
\end{tabularx}
\end{table}

\subsection{Reading the results fairly}\label{app:um-fair}
\begin{itemize}
\item \emph{A narrower question and fewer assumptions.} U-MET-m asks whether a higher dose is better than a
lower one. It needs no exposure data and none of the five structural assumptions of
Table~\ref{tab:um-assump}. It is scored here on the estimand of this paper and not on the target of its own
authors.
\item \emph{Published cut-offs.} The values $0.80$ and $0.66$ come from simulations with two doses, other
limits and other utilities. In U-MET they bound a ``consider'' zone, and a team may settle such a result
with other evidence. A team using U-MET-m would calibrate it. The calibrated version is the fair
comparator, and against it the advantage of the proposed analysis is large in scenarios D and G and small
elsewhere.
\item \emph{Scenario D depends on one cut-off.} U-MET-m drops a futile dose only with posterior
probability above $0.90$. A lower value would stop more often and would also drop good doses more often.
This was not explored. U-MET itself has no screen and always selects a dose.
\item \emph{Scenarios G and B.} In scenario G the fitted model is correctly specified and exposure is
informative. In scenario B, where exposure is not informative, the proposed analysis is up to 3 points
behind.
\item \emph{The proposed analysis has its own errors.} In scenario G it under-doses in $17$ to $22\%$ of
trials and understates the loss of a flat dose.
\item \emph{Limits named by the authors of U-MET.} The original paper assumes that the compared doses are
already safe and efficacious, simulates toxicity and response as independent and has two
doses\citep{dangelo2024}.
\item \emph{Implementation.} The sequential rule is our reading of the published
description\citep{dangelo2025}.
\end{itemize}

\section{How the assumptions can fail}\label{app:fail}
This appendix supports Section~\ref{sec:lim}.
\begin{itemize}
\item \Arank\ fails when clearance changes with the dose, as with saturable or target-mediated
disposition, or varies from one occasion to the next, or when exposure is measured with error.
\item \Amono\ fails if some patients tolerate a higher dose but not a lower one, which the model excludes
and which becomes possible when $\rS<1$.
\item \Athr\ fails when toxicity is driven by a feature of exposure other than the chosen metric, such as
peak concentration when the metric is an area under the curve, or by local effects of an oral agent.
\item \Aexr\ fails when the dose reaches the tumour by a route the metric does not capture, such as an
active metabolite or the dosing schedule.
\item \Acop\ fails when a patient trait is far from normal, for example a bimodal clearance due to a
metabolic polymorphism.
\item \Api\ fails when a trait other than exposure drives both toxicity and response, as is suspected for
immune-related adverse events under checkpoint inhibition.
\item \Acons\ and \Arand\ hold by design in a randomized trial, apart from patients lost before the
exposure measurement.
\end{itemize}

\section{Review of related dose-selection methods}\label{app:review}
This appendix gives the review that Section~\ref{sec:review} summarizes. To motivate our contributions in this work, we discuss designs that select a dose with/without principal strata, the decision criteria those analyses have used, and utility-based dose finding. The description is supplemented by carefully curated supporting tables, based on our review of current literature (Tables~\ref{tab:rev-designs}--\ref{tab:prior}).

\subsection{Dose selection without and with principal strata}\label{sec:rev-ps}
\paragraph{Without principal strata.} The largest family descends from the Bayesian optimal interval (BOIN)
design\citep{liu2015}, which compares the observed toxicity rate at the current dose with two boundaries
fixed before the trial, the comparison being an optimal Bayes rule w.r.t a three-group 0-1 loss. Later designs keep this template and change one component at a time
(Table~\ref{tab:rev-designs}). Some add data: follow-up times of pending patients\citep{yuan2018tite},
toxicity grades\citep{mu2019}, historical information\citep{zhou2021}, backfill
patients\citep{zhao2024bf}, efficacy\citep{takeda2018,zhou2019,lin2020boin12,zhou2022}, PK
exposure\citep{sun2025}, a pharmacodynamic biomarker\citep{guo2023}, immune response\citep{qiu2025} and
baseline covariates\citep{zhao2025,zhao2024dod,mu2024}. Others add structure: a utility for the trade-off
between toxicity and efficacy, and, after the FDA guidance, randomized comparison of two or three
doses\citep{yang2024,wang2025rose,dangelo2024,chen2026bop}. Interested readers are referred to a review covering the extensions up to
2022\citep{ananth2022}. A second family uses parametric joint models of toxicity and efficacy, tied by an
association parameter or a copula\citep{thall2004,yin2006,houede2010}, sometimes with
PK\citep{ursino2017,gerard2021,andrillon2025} (Table~\ref{tab:rev-joint}). These methods have made
dose optimization practical, and several of their features have influenced this work, hence it is important to compare their contributions with the aim of this paper. 

New data types usually enter separately, so that uncertainty about
the relation between exposure and outcome does not reach the dose decision. Exposure itself is rarely used,
and a published extensive scoping review of 722 papers on early-phase designs found 23 methods that incorporate
PK\citep{riviere2026}. The dependence between toxicity and efficacy is assumed away or estimated separately in each arm, for the good reason that it is hard to estimate in
small trials\citep{cunanan2014}. To mention a topic we address in both modeling and simulations, baseline covariates are rarely part of the outcome model, and their
formal incorporation has been named an open problem\citep{sverdlov2027}. Uncertainty about the selected
dose is expressed through design-stage operating characteristics, not through a statement that accompanies
the selection. In addition, target doses in existing literature differ from design to design: closest to a toxicity target, highest
efficacy below the MTD, highest utility among admissible doses, or one of two doses according to a margin.
All of these analyses compare arms, or condition on observed post-treatment variables. Although either can have their uses, only comparing of arms without post-treatment stratification leaves the question of dose or exposure level causality unaddressed.

A separate literature addresses the causal reading of exposure--response relations
(Table~\ref{tab:rev-causal}). The randomized dose, or a randomized concentration target, has been used as an
"instrument" with two-stage, instrumental-variable and control-function
estimators\citep{wang2012,wang2014,zhang2025,wang2025a,wang2025b,karlsson2026}, and estimands have been
formalised for dose--exposure--response analyses\citep{bartels2026,braniff2026} and for dose-optimization
trials\citep{mukherjee2025}.

\paragraph{With principal strata.} Principal stratification\citep{frangakis2002} groups patients by the
values a post-treatment variable (also termed \emph{intermediate variable} in literature) would take under each treatment. It has been proposed for drug
development\citep{bornkamp2021}, and developed for a continuous intermediate variable in the setting of
partial compliance, with a parametric model\citep{jin2008}, a copula\citep{bartolucci2011} or a Dirichlet
process mixture\citep{schwartz2011} for the pair of potential compliances, and in general
form\citep{antonelli2023}. Strata have been defined on two or more intermediates
jointly\citep{mattei2007,frumento2012,kim2019,schnell2021}, on reaching a threshold drug
concentration\citep{dai2013}, on discontinuation for adverse events in oncology
trials\citep{wangc2023,ballerini2025}, and across several dose levels in developmental
toxicity\citep{elliott2006} and with ordinal treatments\citep{wangl2017}. 

A causal, principal-stratum
analysis of dose selection can have several benefits over a comparison of arms. It compares two doses in
the \emph{same} patient population, patients who would tolerate both doses for example, so that an efficacy gain is
not blurred by the patients to whom the higher dose adds a toxicity. It separates two reasons why a higher
dose may show little additional efficacy: a pharmacological plateau, or a real gain offset by toxicity-driven
penalty on efficacy. We believe that these call for different dose selection decisions. Principal stratification allows a framework to decide for which patients the choice between doses
matters, and whether that depends on a characteristic that could guide dosing, such as how fast a patient
clears the drug. None of these require conditioning on an observed post-treatment variable,
which would compare different kinds of patient across arms, but the price we pay in modeling includes assumptions about potential
outcomes that are never seen together. Those assumptions have to be stated, and their consequences
examined. We aim to bridge this gap in this work.

Tables~\ref{tab:rev-designs}--\ref{tab:rev-joint} support this subsection. The last column of each
states how the work relates to, or differs from, the aim of this paper and is not an assessment of the work.

{\footnotesize\setlength{\tabcolsep}{4pt}\renewcommand{\arraystretch}{1.2}
\begin{longtable}{@{}>{\raggedright\arraybackslash}p{2.6cm}>{\raggedright\arraybackslash}p{2.7cm}>{\raggedright\arraybackslash}p{5.5cm}>{\raggedright\arraybackslash}p{4.4cm}@{}}
\caption{Data, model and target dose of dose-finding and dose-optimization designs, as defined by their
authors. DLT is dose-limiting toxicity, MTD the maximum tolerated dose and PD pharmacodynamic.}\label{tab:rev-designs}\\
\toprule
Design & Data used & Model and in-trial decision statistic & Dose targeted (authors' definition)\\
\midrule
\endfirsthead
\multicolumn{4}{@{}l}{\emph{Table \thetable\ continued}}\\
\toprule
Design & Data used & Model and in-trial decision statistic & Dose targeted (authors' definition)\\
\midrule
\endhead
\bottomrule
\endfoot
\multicolumn{4}{@{}l}{\emph{Toxicity only}}\\*
BOIN\citep{liu2015} & DLT counts at the current dose & Local binomial. Observed DLT rate against two
pre-computed boundaries & Dose whose DLT probability is closest to the target (MTD)\\
TITE-BOIN\citep{yuan2018tite} & plus follow-up times of pending patients & Same boundaries. DLT rate with
pending outcomes imputed under uniform event times & MTD\\
gBOIN\citep{mu2019} & toxicity grades or a continuous burden score & Exponential-family mean. Sample mean
against generalised boundaries & Dose whose mean toxicity score is closest to the target\\
iBOIN\citep{zhou2021} & plus historical skeleton and prior effective sample size & Informative prior on the
point hypotheses shifts the boundaries & MTD\\
BF-BOIN\citep{zhao2024bf} & plus backfill patients. Response as an activity gate & BOIN with pooling across
adjacent doses when backfill and escalation data conflict & MTD\\[2pt]
\multicolumn{4}{@{}l}{\emph{Toxicity and efficacy, escalation stage}}\\*
BOIN-ET\citep{takeda2018} & DLT and response & Two observed proportions against three boundaries found by
grid search, with the endpoints treated as independent & Dose with highest efficacy at or below the MTD\\
U-BOIN\citep{zhou2019} & joint toxicity--response counts & Dirichlet--multinomial model per dose. Posterior
mean utility & Admissible dose with the highest mean utility\\
BOIN12\citep{lin2020boin12} & the same, collapsed to a utility score & Quasi-binomial working likelihood for
the standardised utility. Rank of a posterior tail probability & Admissible dose at or below the MTD with the
highest utility\\
TITE-BOIN12\citep{zhou2022} & plus follow-up times & As BOIN12, with pending outcomes imputed & As BOIN12\\[2pt]
\multicolumn{4}{@{}l}{\emph{Further data types}}\\*
PKBOIN-12\citep{sun2025} & plus PK exposure & BOIN12 with a normal model for exposure, used as a gate and as a
bound on the selection range & Highest utility between the lowest adequately exposed dose and the MTD\\
DROID\citep{guo2023} & DLT, response, PD biomarker & Separate logistic, $E_{\max}$ and Beta--binomial
models. Posterior probabilities & A therapeutic dose range, then the lowest dose retaining most of the
biomarker effect\\
UFO\citep{qiu2025} & DLT, response, immune response & Conditional-independence factorisation, isotonic estimates and a plug-in utility & Admissible dose at or below the MTD with the highest utility\\[2pt]
\multicolumn{4}{@{}l}{\emph{Randomized comparison of doses}}\\*
MERIT\citep{yang2024} & DLT and response by arm & Arm-level counts against integer boundaries that control a
global type~I error and a generalised power & The set of admissible doses. Final choice on the totality of
evidence\\
ROSE\citep{wang2025rose} & response by arm & Difference in response rates against a boundary chosen for
correct selection & The lower dose if efficacy has plateaued, the higher if it is better by a margin\\
U-MET\citep{dangelo2024} & DLT and response by arm & BOIN12 working posterior per arm. Posterior
probability that one utility exceeds the other & The dose with the higher mean utility\\
BOP2-TE\citep{chen2026bop} & DLT and response by arm, with interim looks & Dirichlet--multinomial model.
Posterior probabilities against cut-offs calibrated to three type~I errors & Lowest dose retaining 80\% of
the efficacy of the highest\\
BARD\citep{zhao2025} & backfill and randomized patients, baseline factors & BF-BOIN, then randomization with
minimisation on baseline factors and a pooled analysis & A response-rate rule, or the highest posterior mean
utility\\
\end{longtable}}

{\footnotesize\setlength{\tabcolsep}{4pt}\renewcommand{\arraystretch}{1.2}
\begin{longtable}{@{}>{\raggedright\arraybackslash}p{3.3cm}>{\raggedright\arraybackslash}p{6.3cm}>{\raggedright\arraybackslash}p{5.6cm}@{}}
\caption{Causal analysis of exposure--response relations and related estimand work.}\label{tab:rev-causal}\\
\toprule
Reference & Setting and approach & Relation to the present proposal\\
\midrule
\endfirsthead
\multicolumn{3}{@{}l}{\emph{Table \thetable\ continued}}\\
\toprule
Reference & Setting and approach & Relation to the present proposal\\
\midrule
\endhead
\bottomrule
\endfoot
\multicolumn{3}{@{}l}{\emph{The confounding problem}}\\*
\citet{nedelman2007} & Diagnostics for confounding of the concentration--effect relation in PK/PD models,
in the potential-outcome framework & Motivates treating exposure as a post-treatment variable\\
\citet{yang2013} & Regulatory exposure--response analyses combined with case--control analysis &
Documents the confounding that $\rST$ and $\rSR$ represent in our model\\
\citet{dai2020} & Review of exposure--response analysis for therapeutic monoclonal antibodies and its
difficulties & As above\\[2pt]
\multicolumn{3}{@{}l}{\emph{Randomized dose as an instrument}}\\*
\citet{wang2012} & Dose as instrumental variable in exposure--safety count models. Two-stage estimators & The
same identifying idea, for one endpoint. A joint outcome and a dose-selection estimand are outside its scope\\
\citet{wang2014} & randomized concentration-controlled trials for causal exposure--response & A design-based
route to the same target\\
\citet{zhang2025} & Instrumental-variable analysis of a randomized dose-comparison trial & One outcome\\
\citet{wang2025a,wang2025b} & Control-function estimation with dose as instrument, and conditions under which exposure data
improve dose--response estimation and dose optimization & Closest to our use of the instrument, with one response. The toxicity--efficacy trade-off and strata are outside its scope\\
\citet{karlsson2026} & Instrumental-variable and control-function models for repeated-measures PK/PD, compared
with models having correlated PK and PD random effects & Correlated random effects are the pharmacometric
analogue of our confounding correlations, for one endpoint\\[2pt]
\multicolumn{3}{@{}l}{\emph{Estimands}}\\*
\citet{bartels2026} & Dose--exposure--response estimands in potential-outcome notation, with conditions for
identifiability & Estimand definitions. Identification by covariate adjustment, not by an instrument\\
\citet{braniff2026} & Causal exposure--response curve under time-varying confounding. Parametric g-formula &
Handles time-varying exposure, which we do not\\
\citet{mukherjee2025} & Estimand attributes and intercurrent-event strategies for dose-optimization trials &
A framework on which we build. A model and estimator are outside its scope\\[2pt]
\multicolumn{3}{@{}l}{\emph{Principal stratification}}\\*
\citet{frangakis2002} and \citet{bornkamp2021} & The framework, and its potential role in drug development & The
framework used in Section~\ref{sec:po}\\
\citet{jin2008} and \citet{bartolucci2011} & Strata defined by the continuous compliance a patient would show
under each arm. The second links the potential compliances by a copula & The nearest structural analogue,
with compliance in place of exposure\\
\citet{antonelli2023} & Continuous treatment and continuous post-treatment variable & General theory under
principal ignorability, not an instrument\\
\end{longtable}}

{\footnotesize\setlength{\tabcolsep}{4pt}\renewcommand{\arraystretch}{1.2}
\begin{longtable}{@{}>{\raggedright\arraybackslash}p{3.1cm}>{\raggedright\arraybackslash}p{2.7cm}>{\raggedright\arraybackslash}p{4.7cm}>{\raggedright\arraybackslash}p{4.7cm}@{}}
\caption{Joint, PK-informed and flexible models used in dose finding.}\label{tab:rev-joint}\\
\toprule
Reference & Outcomes modelled & Dependence or flexibility device & Difference from the present aim\\
\midrule
\endfirsthead
\multicolumn{4}{@{}l}{\emph{Table \thetable\ continued}}\\
\toprule
Reference & Outcomes modelled & Dependence or flexibility device & Difference from the present aim\\
\midrule
\endhead
\bottomrule
\endfoot
\citet{thall2004} & toxicity, efficacy & Parametric dose--outcome models with an association parameter.
Efficacy--toxicity trade-off contours & Indexed by dose, without exposure\\
\citet{yin2006} & toxicity, efficacy & Association through odds ratios & As above\\
\citet{houede2010} & ordinal toxicity and efficacy, two agents & Margins joined by a Gaussian copula, with a utility & As above\\
\citet{cunanan2014} & toxicity, efficacy & Two copula models compared with independence under
misspecification & Shows that the association is hard to estimate in small trials, which motivates our restriction\\
\citet{gerard2021} & two toxicity outcomes with PK/PD & Independent, copula and conditional joint models &
No efficacy\\
\citet{ursino2017} & toxicity with PK & Comparison of PK-based dose-finding methods in small populations &
Targets the MTD\\
\citet{sun2025} & toxicity, efficacy, PK & Exposure as gate and bound around a utility & Exposure used as a gate, not through
an outcome model\\
\citet{guo2023} & toxicity, efficacy, PD biomarker & Separate marginal models & No exposure\\
\citet{andrillon2025} & PK, safety, efficacy, PD & Population-PK model plus exposure--endpoint models
combined through a utility & Closest in architecture. A causal framing is not part of its aims\\
\citet{zhao2024dod} and \citet{mu2024} & toxicity, efficacy, covariates & Regression trees and latent subgroups & Covariate-level doses without exposure\\
\end{longtable}}

\subsection{Decision criteria in earlier principal-stratification work}\label{sec:rev-rules}\label{app:prior}
In this subsection, we briefly describe our understanding of dose decision criteria in currently available causal literature for early phase trials, hoping to contextualize our contributions. (refer to Table~\ref{tab:prior}). 

We describe four categories we could identify. The first is an explicit
monitoring rule on the effect in one stratum. In two-arm early-phase trials with noncompliance, a trial
stops for futility when the posterior probability that the efficacy effect among compliers is below a
clinical bound exceeds a cut-off, and for toxicity under the analogous
criterion\citep{shen2015}. A related phase~II design bases early termination on the posterior
distributions of the complier effects\citep{ren2021}. The decision is go or no-go for one treatment. The second ranks
candidate vaccine regimens, which may differ in dose or schedule, by an overall efficacy predicted for a new
setting from stratum-specific effects\citep{gilbert2016} without a threshold attached. The third names the
principal-stratum strategy for tolerability in dose optimization, proposing in words that the optimum be
read from the dose--response among patients who would tolerate treatment, without an estimand written in
potential outcomes or an estimator\citep{mukherjee2025}. The fourth reports stratum-specific effects by
dose or by amount of drug taken and stops there, with no selection
rule\citep{elliott2006,jin2008,schwartz2011,dai2013}. Our review found no rule that selects among several active
dose levels and is described in terms of principal causal effects. Our section~\ref{sec:dosesel} gives such a rule.

Table~\ref{tab:prior} gives each criterion as its authors state it. Where their symbols clash with the notation of this paper, words are used inside the formulas.

{\footnotesize\renewcommand{\arraystretch}{1.15}
\begin{longtable}{@{}L{2.7cm}L{2.3cm}L{4.7cm}L{5.2cm}@{}}
\caption{Decision criteria in earlier work that uses principal strata.}\label{tab:prior}\\
\toprule
Work and setting & Strata & Quantity the decision rests on & Criterion as stated\\
\midrule
\endfirsthead
\multicolumn{4}{@{}l}{\emph{Table~\thetable, continued}}\\
\toprule
Work and setting & Strata & Quantity the decision rests on & Criterion as stated\\
\midrule
\endhead
\midrule\multicolumn{4}{r@{}}{\emph{continued on the next page}}\\
\endfoot
\bottomrule
\endlastfoot
\multicolumn{4}{@{}l}{\emph{A. An explicit rule on the effect in one stratum}}\\*
Shen, Ning and Yuan\citep{shen2015}. Two-arm randomized early-phase trial, experimental treatment against control,
with noncompliance & compliers and never-takers. The control arm has no access to the treatment
& effects among compliers. These are $\theta_E=p_E(\text{treatment})-p_E(\text{control})$, where $p_E(\cdot)$ is the
probability of efficacy among compliers assigned to that arm, and $\theta_T$, the same contrast for
toxicity & At every interim look after the first cohorts, stop for
futility if $\Pr(\theta_E<\ell_E\mid\text{data})>c_E$, stop for toxicity if
$\Pr(\theta_T>\ell_T\mid\text{data})>c_T$ and otherwise continue to the maximum sample size. The bounds
$\ell_E,\ell_T$ are clinical and the cut-offs $c_E,c_T$ are calibrated by simulation. Two variants use the
toxicity rate of treated compliers in place of $\theta_T$, or a trade-off function $g$ with stop if
$\Pr\{g(\theta_E,\theta_T)<\ell_U\mid\text{data}\}>c_U$. In their example the trial stops if
$\Pr(\theta_E\le0.075\mid\text{data})\ge0.9$, or if the toxicity rate of treated compliers is at least
$0.20$ with posterior probability at least $0.9$. The decision is go or no-go for one treatment, not a
dose\\
Ren, Shen, Zhang and Zhao\citep{ren2021}. Randomized phase II trial with noncompliance & compliers &
effects among compliers on efficacy and on toxicity, estimated with Bayesian additive regression trees &
Early termination is decided from the posterior distributions of the two complier effects. Go or no-go,
not a dose\\[3pt]
\multicolumn{4}{@{}l}{\emph{B. Ranking of candidates by an overall effect rebuilt from stratum-specific effects}}\\*
Gilbert and Huang\citep{gilbert2016}. Candidate vaccine regimens, which may differ in dose or schedule, studied in
phase I/II, with efficacy known from an earlier phase III trial & participants
at risk when the immune response is measured, under both assignments, by their immune response under
vaccination & predicted overall vaccine efficacy of a candidate in the new setting,
one minus the ratio of the risk under vaccine to the risk under placebo by time $t$. It is obtained by averaging risks that
are specific to baseline covariates and immune response over the covariates and immune responses seen with
that candidate & Rank the candidates by predicted efficacy and give priority to the highest. No threshold
is stated\\[3pt]
\multicolumn{4}{@{}l}{\emph{C. Principal stratum named as a strategy for dose optimization, without a formula}}\\*
Mukherjee, Moscovici and Liu\citep{mukherjee2025}. Seamless phase I/II dose optimization in oncology &
patients who would, and who would not, discontinue treatment for toxicity & the utility of each dose, as
in\citep{lin2020boin12}. For the question of what the optimal dose would be if all patients could tolerate the drug, it is the dose--response in efficacy among patients who would not discontinue & The OBD is the admissible dose of
highest utility. Under the principal-stratum strategy the optimum is to be read from the dose--response
curve in the stratum of patients who would tolerate treatment. This is stated in words. No estimand is
written with potential outcomes, and there is no estimator and no threshold. The authors call the
assumptions strong, and prefer a hypothetical strategy when the strata cannot be identified\\[3pt]
\multicolumn{4}{@{}l}{\emph{D. Stratum-specific effects by dose or exposure, with no selection rule}}\\*
Elliott, Joffe and Chen\citep{elliott2006}. Animal developmental toxicity, several dose levels & survival
status of the pup at each dose level & the mean difference in outcome between two dose levels within a
stratum, for example among pups that would survive at every dose & None. The effect is reported and no dose is
chosen\\
Jin and Rubin\citep{jin2008} and Schwartz, Li and Mealli\citep{schwartz2011}. Drug against placebo with partial compliance & the pair of compliances, under placebo and under drug & the mean difference in outcome
between drug and placebo as a surface over the pair of compliances, read as a dose--response in the amount
of drug taken & None\\
Dai et al.\citep{dai2013}. Drug against placebo in prevention trials & participants who would reach a
threshold drug concentration if assigned drug & efficacy in that stratum, one minus the relative risk &
None. The threshold concentration is fixed in advance, not chosen\\
Wang et al.\citep{wangc2023} and Ballerini et al.\citep{ballerini2025}. Treatment against control in oncology & patients
by whether they would discontinue for adverse events & effect on a time-to-event outcome within a stratum &
None\\
Wang, Richardson and Zhou\citep{wangl2017}. Ordinal treatment levels with truncation by death & survival
status under each treatment level & effects among units that would survive at the levels compared & None\\
\end{longtable}}

\subsection{Utility-based dose selection}\label{sec:rev-util}
Utility functions directly help dose finding by making trade-offs between toxicity and efficacy explicit and quantitative, with aid from clinical elicitation. Early phase~I/II designs used trade-off contours in the plane of the two probabilities\citep{thall2004}.
Elicited numerical utilities for joint ordinal outcomes followed, with margins joined by a Gaussian
copula\citep{houede2010}, with adaptive randomization among doses whose posterior mean utility is near
the maximum, subject to acceptability limits\citep{thall2012}, and with decision-theoretic optimization
over two treatment cycles\citep{lee2016}. Model-assisted designs then made utilities routine. U-BOIN uses a
Dirichlet--multinomial model for the four joint outcomes at each dose and selects the admissible dose of
highest posterior mean utility\citep{zhou2019}. BOIN12 and uTPI model a standardised utility through a
quasi-binomial likelihood\citep{lin2020boin12,shi2021}, and later designs extend the idea to immune
response\citep{qiu2025}, to PK\citep{sun2025,andrillon2025} and to randomized comparison of two doses by
the posterior probability that one utility exceeds the other\citep{dangelo2024}. Randomized-stage designs
that do not use a utility encode a related preference, chooses the lower dose unless the higher one is better by a
margin\citep{wang2025rose}, or the lowest dose that retains most of the efficacy of the
highest dose\citep{chen2026bop}.

Our proposal is motivated by several utility centred works. The utility table for the four joint outcomes and its two
elicited entries come from U-BOIN and BOIN12\citep{zhou2019,lin2020boin12}. For admissibility limits that no utility gain compensates, together with selection among near-optimal doses, we follow Thall and Nguyen\citep{thall2012}, where we replace the role of their utility
increment with our \emph{indifference margin}. The preference for the lowest dose among near-equivalent ones follows the randomized-stage
designs\citep{wang2025rose,chen2026bop}. The saturated Dirichlet--multinomial analysis of each arm is kept
as a model-free reference beside the model-based estimate (Section~\ref{sec:sim}). Given above, we add utility to potential outcomes, so it has a value in every principal stratum, and that its
expected-utility form is justified from first principles\citep{vnm1944} (Section~\ref{sec:obd}).

\section{The exposure vector modelled jointly: general $\rS$}\label{app:rs}
This appendix is written for a pair of doses $\aL<\aH$. The extension to $K$ doses uses one occasion-specific
term per dose.

The exposure stratum is the pair $(S_i(\aL),S_i(\aH))$, and a model for strata has to give the joint
distribution of the pair (Section~\ref{sec:po}). Equation~\eqref{eq:mS} does so in a degenerate way because it uses one deviation $\eta_i$ at both doses, which is the case $\rS=1$. This appendix writes the model for
general $\rS$, and states what the special case assumes and why it is used.

\paragraph{An example, and the status of the assumption.} If the mean log exposure is $4.0$ at $\aL$ and $4.7$ at $\aH$ with $\sS=0.4$, a patient assigned
$\aH$ with $S_i=5.1$ has $\eta_i=1$ and would have had $S_i(\aL)=4.4$. The exposure stratum is thus not
observed. It is determined under \Arank, with $\muS$ and $\sS$ estimated from the trial.

Exposure is the dose divided by the patient's clearance, and clearance is a trait of the
patient, so under dose-proportional kinetics $S_i(a)=\log a-\log(\text{clearance}_i)$ and \Arank\ holds.
The data cannot distinguish $\rS=1$ from any other value. With $\rST$, $\rSR$ and $\rTR$ the
correlations of Section~\ref{sec:model}, the observed-data distribution under $(\rS,\rST,\rSR,\rTR)$ is
the same as under $(1,\sqrt{\rS}\,\rST,\sqrt{\rS}\,\rSR,\rTR)$. We therefore fix $\rS=1$, the one value for which no potential
exposure has to be imputed and the stratum is a single number. The assumption can be examined outside the
trial, in crossover PK studies and in patients who receive more than one dose level. It fails when
clearance changes with dose or from one occasion to the next. The rest of this appendix gives the model for
$\rS<1$ and what changes under it.

\paragraph{The general model.} Split the deviation at dose $a$ into a part that belongs to the patient and
a part that belongs to the occasion:
\begin{equation}\label{eq:general}
S_i(a)=\muS(a,X_i)+\sS\,\eta_i(a),\qquad \eta_i(a)=\sqrt{\rS}\,\eta_i+\sqrt{1-\rS}\,\nu_i(a),\qquad
0\le\rS\le1,
\end{equation}
where $\eta_i$ is the first component of the latent type $U_i$, as before, and $\nu_i(\aL)$ and $\nu_i(\aH)$ are
independent standard normal variables, independent of $U_i$ and $X_i$. The pair of deviations is then
bivariate normal,
\begin{equation}\label{eq:pair}
\begin{pmatrix}\eta_i(\aL)\\ \eta_i(\aH)\end{pmatrix}\Bigm|X_i\ \sim\
N_2\!\left\{\begin{pmatrix}0\\0\end{pmatrix},\begin{pmatrix}1&\rS\\ \rS&1\end{pmatrix}\right\},
\end{equation}
and the exposure stratum is a point of a plane, not of a line. $\rS$ is the share of the variance of log
exposure that is a stable trait of the patient. In population-PK terms it is the between-subject variance
divided by the sum of the between-subject and the between-occasion variances. Equations \eqref{eq:mT} and
\eqref{eq:mR} are unchanged, so toxicity and response depend on the exposure $S_i(a)$ that is reached. With
$\rS=1$, \eqref{eq:general} is \eqref{eq:mS}.

\paragraph{What the data say about $\rS$.} Data cannot say anything about it. Each patient shows one coordinate of the pair, so the
exposures give the two margins of \eqref{eq:pair} and not the correlation. Toxicity and response data do not help either. For a patient assigned dose $a$, the outcomes are functions of $(\eta_i(a),\xi_{Ti},\xi_{Ri})$, and
under \eqref{eq:general} these three are jointly normal with correlations
$(\sqrt{\rS}\,\rST,\ \sqrt{\rS}\,\rSR,\ \rTR)$. The observed data therefore have exactly the same
distribution under $(\rS,\rST,\rSR,\rTR)$ as under $(1,\sqrt{\rS}\,\rST,\sqrt{\rS}\,\rSR,\rTR)$. Two consequences follow from this equivalence.
\begin{itemize}
\item A model with $\rS=1$ fits the data exactly as well as a model with any other value.
\item The correlations estimated under $\rS=1$ are those of the two propensities with the deviation at the
assigned dose. If $\rS<1$, the correlations with the patient's stable trait are larger, by the factor
$1/\sqrt{\rS}$.
\end{itemize}
The exposure data alone say nothing about the dependence whatever model is used for the pair, because the
two potential exposures are never seen together. A parametric model for a pair of potential intermediate
values is used in\citep{jin2008}, a copula in\citep{bartolucci2011}, and a Dirichlet process mixture for their joint distribution
in\citep{schwartz2011}. Flexibility helps with the shape of the margins. If the outcome at one dose is allowed to depend
on the potential intermediate value at the other dose, the outcome data can carry some information on the
dependence, but only through the form assumed for that relation. Otherwise the dependence has to come from
an assumption, a prior distribution, or data from outside the trial.

\paragraph{What changes when $\rS<1$.}
\begin{itemize}
\item \emph{The phenotype of a patient is not known.} A patient assigned $\aH$ shows $\eta_i(\aH)=e$. The
other deviation is not $e$ because, by \eqref{eq:pair}, $\eta_i(\aL)\mid\{\eta_i(\aH)=e\}\sim N(\rS e,\,1-\rS^2)$. The
unseen potential exposure is no longer given by \eqref{eq:eta}, and has to be imputed vai model implied dependence.
\item \emph{Decision step~2 of Section~\ref{sec:dosesel} loses its identification.} The phenotype-specific contrast of Proposition~\ref{prop:ps} compares patients of the
higher-dose arm whose deviation at $\aH$ is $e$ with patients of the lower-dose arm whose deviation at $\aL$
is $e$. When $\rS<1$ this is not the effect of the dose in either group. A patient whose deviation at $\aH$
is $e$ would have, at $\aL$, a deviation that is $\rS e$ on average, not $e$. The effect of the dose in an
exposure stratum is then a function of the pair, $\E\{R(\aH)-R(\aL)\mid\eta(\aL)=e_L,\eta(\aH)=e_H\}$, and it
can be computed from the model only for a stated $\rS$. The same holds for the PCEs in toxicity strata
(Decision step~3), because stratum membership involves both doses.
\item \Amono\ \emph{is no longer implied.} With one threshold $\thr_i$, a patient has toxicity at $\aL$ only
if $S_i(\aL)>\thr_i\ge S_i(\aH)$, which requires $S_i(\aL)>S_i(\aH)$. That event has probability
$\Phi[-\{\muS(\aH,x)-\muS(\aL,x)\}/\{\sS\sqrt{2(1-\rS)}\}]$. It is small when the doses are well separated
relative to the variation within a patient. With a doubling of the dose under dose-proportional kinetics,
$\sS=0.4$ and $\rS=0.8$, it is $0.003$. The stratum $\soz$ is then nearly empty, not empty, and the
difference between the arm toxicity rates is $\om_{\szo}-\om_{\soz}$.
\item \emph{Decision step~1 does not change.} $\Delta(\aH,\aL)$ and the arm toxicity rates do not involve $\rS$.
\end{itemize}

\paragraph{Why $\rS=1$ is used.}
\begin{itemize}
\item \emph{Pharmacology.} Exposure is the dose divided by clearance, and clearance is a trait of the
patient. The variation of exposure from one occasion to the next in the same patient is usually smaller
than the variation between patients, so $\rS$ is usually close to one.
\item \emph{It can be checked outside the trial.} Unlike most intermediate variables, the exposure pair can be seen in the same patient, in crossover PK studies and in patients who receive more than one dose level. Such data estimate $\rS$ directly.
\item \emph{Simplicity.} It is the one value for which no potential exposure has to be imputed and the
stratum is a single number.
\end{itemize}
A flexible model for the pair, such as the Dirichlet process mixture of\citep{schwartz2011}, is not used here. With
30 to 40 patients per dose it is more flexible than the data can support, and it would not identify $\rS$.

\paragraph{$\rS$ as a second sensitivity parameter.} $\rS$ joins $\rTRS$ as a parameter that the trial does
not identify and on which Decision steps~2 and~3 depend. The analysis is made at $\rS=1$ and repeated at lower values,
chosen from what is known of the between-occasion variability of the drug's pharmacokinetics.

\paragraph{The other strata variables.} The same question arises for every variable that defines strata,
and the answer has the same form. The pair of potential values is modelled jointly, and its cross-dose
dependence is fixed by an assumption, because the data cannot estimate it.
\begin{itemize}
\item \emph{Toxicity.} The joint distribution of $(T_i(\aL),T_i(\aH))$ is the set of four proportions
$\om_g$. The two arm toxicity rates give its margins, which leaves one free number, $\om_{\soz}$. \Amono\
sets it to zero, and the joint distribution is then fully determined by the margins
(Table~\ref{tab:strata}). In the structural model this comes from using one threshold $\thr_i$ at both
doses, which plays for toxicity the role that $\rS=1$ plays for exposure.
\item \emph{Response.} The pair $(R_i(\aL),R_i(\aH))$ shares one propensity $\xi_{Ri}$. Its joint
distribution is not needed, because every quantity in this paper depends on the two margins only
(Section~\ref{sec:model}).
\end{itemize}
\paragraph{Consequence for the dose decision.} Decision step~1 does not depend on how the pair is modelled, whereas Decision steps~2 and~3 do. They compare the same patients
at two doses, and the cross-dose dependence is what says who the same patients are.

\section{Alternative specifications}\label{app:alt}
The model of Section~\ref{sec:model} leaves two choices open, namely how the patient-level dependence is modelled and which paths the dose is allowed. This appendix weighs the alternatives against the constraint of 30 to 40
patients per dose (Table~\ref{tab:options}).

\paragraph{Residual dependence, $\rTRS\ne0$.} Without \Api\ the two standardised propensities given the
phenotype are bivariate normal with correlation $\rTRS$, and the contribution of patient $i$ to the
likelihood becomes
\begin{equation}\label{eq:lik3}
L_i(\tht,\rTRS)=\frac{1}{\sS}\,\phi(e_i)\;\Phi_2\bigl(\sg_{Ti}h_{Ti},\ \sg_{Ri}h_{Ri};\ \sg_{Ti}\sg_{Ri}\,\rTRS\bigr),
\end{equation}
with $h_{Ti}$ and $h_{Ri}$ as in Section~\ref{sec:lik}. The cell probabilities for phenotype $e$ at dose
$a_k$ become $\pi_{tr}(a_k\mid x,e)=\Phi_2(\sg_th_T,\sg_rh_R;\sg_t\sg_r\rTRS)$, with $h_T$ and $h_R$ the indices
of \eqref{eq:pT} and \eqref{eq:pR} at toxicity value $t$ and $\sg_t=2t-1$, and the response probability in a
toxicity stratum depends on which interval of the toxicity propensity defines the stratum, and no longer
only on the toxicity value at the dose. The resulting model is a recursive bivariate probit model. With the path $\bRT$
present, $\rTRS$ is separated from $\bRT$ only by the functional form. It should therefore be fixed at a range of values or given an informative prior, and not estimated freely.

\paragraph{No confounding, $\rST=\rSR=0$.} The three margins are then independent given exposure, and
within-arm variation in exposure is used in full. This is the most precise analysis when exposure is
unconfounded and is biased otherwise. Section~\ref{sec:sim} reports both cases, and it is a useful reference analysis.

\paragraph{No toxicity-to-response path, $\bRT=0$.} Response then depends on the dose only through
exposure, and the PCE in $\szo$ equals that in $\szz$ for a given phenotype. The model can no longer
represent an efficacy gain offset by toxicity-driven dose modification.

\paragraph{Other options.} \emph{Discrete principal strata}, with a small number of latent classes in
place of the continuous type, are easier to communicate and weakly identified at these sample sizes.
\emph{Mechanistic longitudinal models} of drug concentration, tumour size and toxicity share patient-level
parameters and are the natural choice when rich longitudinal data exist. \emph{A non-parametric type
distribution}, such as a Dirichlet process mixture\citep{schwartz2011}, removes the Gaussian assumption at
a cost in parameters that small trials cannot support. \emph{Two-stage control-function
estimators}\citep{terza2008,wang2012,wang2025a,karlsson2026} need no joint distribution for a single
endpoint. They do not provide the joint law of toxicity and response, and are a useful frequentist check on
the fitted exposure effects. \emph{Other copulas} allow tail dependence, but with binary margins a copula is
not unique and its parameter is weakly identified\citep{genest2007}. \emph{Other endpoints} can be handled because the latent
Gaussian construction accommodates ordinal toxicity grades, a continuous efficacy biomarker or a
time-to-event endpoint\citep{dunson2000,song2009}.

\begin{table}[ht]
\centering\small\setlength{\tabcolsep}{4pt}
\caption{Candidate specifications. ``Dependence parameters'' counts patient-level correlations
only.}\label{tab:options}
\begin{tabularx}{\textwidth}{@{}L{3.9cm}>{\centering\arraybackslash}p{2.0cm}YL{4.2cm}@{}}
\toprule
Specification & Dependence parameters & Main strength & Main weakness at 30--40 per dose\\
\midrule
No confounding ($\rST=\rSR=0$) & 0 & most precise when correct & biased when exposure is confounded\\
Proposed ($\rTRS=0$) & 2 & corrects confounding with a univariate likelihood. All dependence through the
phenotype & stratum-specific effects rely on \Api\\
Three-parameter copula ($\rTRS$ free) & 3 & represents residual dependence & $\rTRS$ identified by
functional form only\\
Without $\bRT$ & 2 & one parameter fewer & cannot represent an offset\\
Discrete strata & classes & easy to communicate & class membership weakly identified\\
Non-parametric type distribution & many & no Gaussian assumption & parameter count\\
Mechanistic longitudinal & many & uses all longitudinal data & parameter count\\
\bottomrule
\end{tabularx}
\end{table}

\paragraph{Recommendation.} The model of Section~\ref{sec:model} is the primary analysis, with the analysis
without confounding as a reference and \eqref{eq:lik3} at fixed values of $\rTRS$ as a sensitivity
analysis when the sample allows.

\section{The missing potential outcomes, and when to augment}\label{app:da}
Bayesian analyses of principal strata in partial-compliance
trials treat the unobserved member of each pair of potential intermediate values as missing data and impute
it, by data augmentation or multiple imputation, together with the
parameters\citep{jin2008,bartolucci2011,schwartz2011}. The present model does not, for two reasons.
Under \Arank\ the exposure stratum of a patient is a known function of the observed exposure and the PK
parameters, by \eqref{eq:eta}, so there is nothing to impute for exposure. Moreover, the unobserved toxicity and response values are integrated out analytically, because every estimand of this paper is an average over a population or a stratum and is a closed-form function of $\tht$ through
\eqref{eq:pT}--\eqref{eq:cells}. Evaluating those functions at each posterior draw is exact, where
augmentation followed by averaging would approximate the same quantity by Monte Carlo. Estimands of this
kind are population-average effects, and do not depend on the association between a patient's outcomes at
different doses, which no parallel-group trial can inform. Augmentation becomes necessary when exposure is
measured with error, when rank preservation is relaxed, or when patient-level quantities are wanted.
The details follow.

Each patient has $K$ potential triples $\{S_i(a_k),T_i(a_k),R_i(a_k)\}$, and only the one at the assigned
dose is observed. Table~\ref{tab:missing} lists the missing entries and how each is handled. In words, under the model of Section~\ref{sec:model} the exposure row of a patient's table is filled without error by
\eqref{eq:eta} once the PK parameters are given, and uncertainty about those parameters is propagated
because $e_i$ is a function of $\tht$ inside the likelihood. The toxicity and response rows are never filled because every estimand is an average that is available in closed form. Two things are therefore
assumed and not learned: \Arank, which fills the exposure row, and the use of the same propensities
$(\xi_{Ti},\xi_{Ri})$ at every dose, which makes a patient's potential outcomes across doses perfectly
dependent. The estimands of this paper do not depend on the second.

\begin{table}[ht]
\centering\small\renewcommand{\arraystretch}{1.2}
\caption{The missing entries of a patient's table of potential outcomes, and how each is
handled.}\label{tab:missing}
\begin{tabularx}{\textwidth}{@{}L{3.3cm}L{2.2cm}YL{4.2cm}@{}}
\toprule
Quantity & Status & Model of Section~\ref{sec:model} & Augmentation needed when\\
\midrule
Exposure phenotype $\eta_i$ & determined from $S_i$ & a known function of the data and the PK parameters,
by \eqref{eq:eta} & exposure is measured with error (case A)\\
Potential exposure at unassigned doses & never observed & determined by $\eta_i$ under \Arank, so nothing to impute & rank preservation is relaxed (case B)\\
Potential toxicity and response at unassigned doses & never observed & integrated out analytically. Estimands need only \eqref{eq:pT}--\eqref{eq:cells} & patient-level or finite-sample quantities are wanted
(case C)\\
Latent propensities $\xi_{Ti},\xi_{Ri}$ & never observed & integrated out through $\Phi$ in
\eqref{eq:lik} & case C\\
Outcomes of patients still in follow-up & pending & not covered & interim analyses (case D)\\
\bottomrule
\end{tabularx}
\end{table}

\paragraph{Case A: exposure measured with error.} If the recorded value is $S_i$ plus an independent
$N(0,\sigma_\kappa^2)$ error with $\sigma_\kappa$ known, the phenotype is latent. Given the recorded
exposure alone it is normal with mean $\varpi$ times the recorded standardised residual and variance
$1-\varpi$, where $\varpi=\sS^2/(\sS^2+\sigma_\kappa^2)$ is the reliability of the measurement. Each
$\eta_i$ then joins the state of the sampler and is updated by a Metropolis step with this distribution as
proposal and the outcome factors of \eqref{eq:lik} in the acceptance ratio. Treating the recorded residual
as the phenotype would in general under-correct for confounding.

\paragraph{Case B: rank preservation relaxed.} With $\rS<1$ (Appendix~\ref{app:rs}) the exposure stratum is
a vector of which one component is observed. The likelihood of a parallel-group trial is unchanged, $\rS$ is
not identified, and the unobserved components are imputed from their conditional normal distribution given
the observed one and the propensities, for a stated value of $\rS$.

\paragraph{Case C: patient-level and finite-sample quantities.} To complete a patient's table, the
propensities are drawn given the data. Conditionally on $\eta_i$ they are independent normal variables with
means $\rST\eta_i$ and $\rSR\eta_i$ and variances $1-\rST^2$ and $1-\rSR^2$, truncated to the half-lines
consistent with the observed $T_i$ and $R_i$\citep{albert1993,chib1998}. The structural equations
\eqref{eq:mT}--\eqref{eq:mR} then give $T_i(a_k)$ and $R_i(a_k)$ at every dose. This yields, for example,
the mean utility the trial's own patients would have had at each dose. Such quantities depend on the
cross-dose assumption stated above.

\paragraph{Case D: pending outcomes.} If the model is used for interim decisions while some patients are in
follow-up, their outcomes are missing data in the ordinary sense and are imputed, or integrated out, under a
model for the time to event.

\section{Notation}\label{app:notation}
{\small\renewcommand{\arraystretch}{1.1}
\begin{longtable}{@{}L{5.2cm}L{10.8cm}@{}}
\caption{Notations for reference.}\label{tab:notation}\\
\toprule
Symbol & Meaning\\
\midrule
\endfirsthead
\multicolumn{2}{@{}l}{\emph{Table~\thetable, continued}}\\
\toprule
Symbol & Meaning\\
\midrule
\endhead
\bottomrule
\endlastfoot
\multicolumn{2}{@{}l}{\emph{Data and potential outcomes}}\\
$i$, $n$; $\cA$, $K$, $a_k$; $a$; $\aL,\aH$ & patient index and number; the set of $K$ doses
$a_1<\dots<a_K$; a generic dose; the lower and higher dose of a pair\\
$X_i$, $P_X$; $A_i$ & baseline covariates and their distribution in the target population; assigned dose\\
$S_i$, $T_i$, $R_i$; $\Dn$ & observed log exposure, toxicity indicator, response indicator; the data\\
$S_i(a)$, $T_i(a)$, $R_i(a)$ & potential values of the same variables if patient $i$ were assigned dose $a$\\[2pt]
\multicolumn{2}{@{}l}{\emph{Strata and effects}}\\
$\GT_i$, $\GS_i$, $G_i$ & principal stratum of patient $i$ with respect to toxicity, exposure, and both\\
$g$: $\szz$, $\szo$, $\soo$, $\soz$ & toxicity strata for a pair of doses, labelled by
$(T_i(\aL),T_i(\aH))$ (Table~\ref{tab:strata})\\
$\om_g$, $\om_g(e)$ & proportion of patients in stratum $g$; the same among patients of phenotype $e$\\
$\eta_i$; $\eta_i(a)$; $\rS$ & exposure phenotype; standardised deviation of log exposure at dose $a$;
cross-dose correlation of these deviations, equal to $1$ under \Arank\\
$\piT(a)$, $\piR(a)$, $\pi_{tr}(a)$ & $\Pr\{T(a)=1\}$, $\Pr\{R(a)=1\}$, $\Pr\{T(a)=t,R(a)=r\}$; with
$\mid x$ or $\mid x,e$ for patients with covariates $x$ or with covariates $x$ and phenotype $e$\\
$\Delta(\aH,\aL)$; $\Delta(\aH,\aL\mid e)$ & effect of $\aH$ against $\aL$ on the response probability, in
the population and for phenotype $e$\\
$\Delta_g(\aH,\aL)$, $\Delta_g(e)$ & principal causal effect in toxicity stratum $g$; the same for
phenotype $e$\\[2pt]
\multicolumn{2}{@{}l}{\emph{Optimal dose}}\\
$u_{tr}$ & utility of the joint outcome $(T,R)=(t,r)$; $u_{01}=100$, $u_{10}=0$, and $u_{00}$, $u_{11}$
elicited\\
$\theta(a)$, $\theta(a\mid x)$, $\theta(a\mid x,e)$ & mean utility of dose $a$ in the population, given
covariates, and given covariates and phenotype\\
$\maxT$, $\minR$; $\varepsilon$ & highest acceptable toxicity probability, lowest acceptable response
probability; indifference margin on the utility scale\\
$\Aadm$, $\Aadm(x,e)$; $\aobd$, $\aobd(x)$, $\aobd(x,e)$ & admissible set; optimal biological dose, at
tiers E1, E2 and E3\\
$\theta^{*}(x,e)$; $\VS$ & best admissible utility in stratum $(x,e)$; its mean, the value of dosing by
phenotype\\
$G_\varepsilon(a)$; $L(a)$ & adequacy and loss of the flat dose $a$, equation~\eqref{eq:adequacy}\\
$d$; $V(d)$ & a dosing rule; its value, equation~\eqref{eq:value}\\[2pt]
\multicolumn{2}{@{}l}{\emph{Model}}\\
$U_i=(\eta_i,\xi_{Ti},\xi_{Ri})^\top$; $\Gamma$ & latent patient type: exposure phenotype, toxicity
propensity, response propensity; its correlation matrix\\
$\rST$, $\rSR$, $\rTR$; $\rTRS$ & correlations in $\Gamma$; partial correlation of the two propensities
given the phenotype, fixed at $0$\\
$\muS(a,x)$, $\sS$; $\alpha_0,\alpha_1,\alpha_X$ & mean and between-patient standard deviation of log
exposure; parameters of the mean\\
$\thr_i$; $\muthr(x)$, $\sthr$ & individual toxic exposure threshold on the log-exposure scale; its mean and
standard deviation\\
$m_T(s,x)$, $m_R(s,x)$; $h(s)$ & probit-scale exposure--toxicity and exposure--response functions; sigmoid
shape of the latter\\
$\beta_{R0},\beta_{R1},\beta_{RX},\gamma,s_{50}$; $\bRT$ & parameters of $m_R$; effect of toxicity on the
response index\\
$\tht$; $\tht^{(m)}$, $M$ & all parameters of the joint model; posterior draws and their number\\
$s_k(e)$; $\pT(k,e)$; $\pR(k,e,t)$ & exposure of phenotype $e$ at dose $a_k$; probability of toxicity
there; probability of response there given toxicity value $t$\\
$e_i$; $h_{Ti}$, $h_{Ri}$; $\sg_{Ti}$, $\sg_{Ri}$ & recovered phenotype of patient $i$; probit indices in
the likelihood; signs $2T_i-1$, $2R_i-1$\\
$\phi$, $\Phi$, $\Phi_2(\cdot,\cdot\,;\rho)$; $\ind\{\cdot\}$; $\expit(v)$ & standard normal density and
distribution function, bivariate distribution function with correlation $\rho$; indicator;
$1/(1+e^{-v})$\\[2pt]
\multicolumn{2}{@{}l}{\emph{Decision and uncertainty}}\\
$c$ & probability cut-off used in every decision\\
$p_k$, $p_\varnothing$ & posterior probability that $a_k$ is the OBD; that no dose is admissible\\
$q_k(\varepsilon)$, $q_k(\varepsilon\mid e)$ & posterior probability that $a_k$ is admissible and
$\varepsilon$-optimal, in the population and for phenotype $e$\\
$\overline{\reg}_k$ & posterior expected regret of $a_k$, equation~\eqref{eq:regret}\\
$\hat a$; $\hat d(e)$ & selected flat dose; selected dose for phenotype $e$\\
$\cA_\varepsilon$ & true set of admissible, $\varepsilon$-optimal doses in a simulation scenario\\
\end{longtable}}

{\small\setstretch{1.0}
}